\documentclass[11pt]{scrarticle}
\usepackage[T1]{fontenc}
\usepackage[UKenglish]{babel}
\usepackage{amsmath, amsfonts, amsthm, amssymb, mathtools, stmaryrd}
\usepackage[shortlabels]{enumitem}

\usepackage[margin=1in,letterpaper]{geometry}

\usepackage[pdfusetitle,hidelinks]{hyperref}
\usepackage[capitalise,noabbrev]{cleveref}
\hypersetup{
    hidelinks,
    colorlinks,
    linkcolor=[rgb]{0.3,0.3,0.6},
    citecolor=[rgb]{0.2,0.6,0.2},
    urlcolor=[rgb]{0.6,0.2,0.2}
}

\usepackage{csquotes}
\usepackage[osf,sc]{mathpazo}
\addtokomafont{disposition}{\normalfont\bfseries} 
\usepackage{relsize}
\usepackage{microtype}
\usepackage{thmtools, thm-restate}
\usepackage{subcaption}
\usepackage{enumitem}
\usepackage{comment}
\usepackage{tcolorbox}
\tcbuselibrary{skins,breakable}

\colorlet{semOuterFrame}{gray!45}       
\colorlet{semOuterBack}{white}          
\colorlet{semTileBack}{gray!12}         
\newlength{\semPad}    
\newlength{\semTilePadH}
\newlength{\semTilePadV}
\newcommand{\semOuterArc}{8pt}
\newcommand{\semTileArc}{6pt}

\makeatletter
\newcounter{sem@index}
\newcommand{\sem@total}{0}
\newif\ifsem@first \newif\ifsem@last
\newlength{\sem@inTop}\newlength{\sem@inBot}

\newlength{\sem@clipT}\newlength{\sem@clipB}\newlength{\sem@outT}
\newlength{\sem@outB}\newlength{\sem@tileT}\newlength{\sem@tileB}
\newcommand{\sem@draw}[4]{%
  \ifnum#1=1 \sem@clipT=1pt \sem@outT=0pt \else \sem@clipT=0.25pt \sem@outT=20pt \fi
  \ifnum#2=1 \sem@clipB=-1pt \sem@outB=0pt \else \sem@clipB=-0.25pt \sem@outB=-20pt \fi
  \ifnum#3=1 \sem@tileT=-\sem@inTop \else \sem@tileT=20pt \fi
  \ifnum#4=1 \sem@tileB=\sem@inBot \else \sem@tileB=-20pt \fi
  \path (frame.north west) coordinate (sem@a) (frame.south east) coordinate (sem@b);
  \begin{scope}
    \path[clip] ([xshift=-1pt,yshift=\sem@clipT]sem@a)
          rectangle ([xshift=1pt,yshift=\sem@clipB]sem@b);
    \path[fill=semOuterBack, draw=semOuterFrame, line width=0.6pt,
          rounded corners=\semOuterArc]
      ([yshift=\sem@outT]sem@a) rectangle ([yshift=\sem@outB]sem@b);
    \fill[semTileBack, rounded corners=\semTileArc]
      ([xshift=\semPad, yshift=\sem@tileT]sem@a)
      rectangle ([xshift=-\semPad, yshift=\sem@tileB]sem@b);
  \end{scope}}

\tcbset{
  sem strip/.style={enhanced, frame hidden, interior hidden,
    boxrule=0pt, arc=0pt, outer arc=0pt, boxsep=0pt,
    left=\semPad+\semTilePadH, right=\semPad+\semTilePadH,
    before={\par\nointerlineskip\noindent}, after={\par}},
}

\newcounter{sem@list}
\newcommand{\sem@settotal}[2]{\expandafter\gdef\csname sem@total@#1\endcsname{#2}}
\AtBeginDocument{\immediate\write\@auxout{\string\providecommand\string\sem@settotal[2]{}}}
\newenvironment{semexamples}{%
  \stepcounter{sem@list}\setcounter{sem@index}{0}%
  \expandafter\ifx\csname sem@total@\the\value{sem@list}\endcsname\relax
    \def\sem@total{-1}%
  \else
    \edef\sem@total{\csname sem@total@\the\value{sem@list}\endcsname}%
  \fi
  \par\addvspace{8pt plus 2pt}\setlength{\parskip}{0pt}}
  {\par
  \immediate\write\@auxout{\string\sem@settotal{\the\value{sem@list}}{\the\value{sem@index}}}%
  \ifnum\sem@total=\value{sem@index}\else
    \@latex@warning@no@line{Rerun LaTeX to close the frame of the examples box}\fi
  \addvspace{10pt plus 2pt}}

\NewDocumentEnvironment{semexample}{m}{%
  \stepcounter{sem@index}%
  \ifnum\value{sem@index}=1 \sem@firsttrue\else\sem@firstfalse\fi
  \ifnum\value{sem@index}=\sem@total\relax\sem@lasttrue\else\sem@lastfalse\fi
  \setlength{\sem@inTop}{\ifsem@first\semPad\else0.5\semPad\fi}%
  \setlength{\sem@inBot}{\ifsem@last\semPad\else0.5\semPad\fi}%
  \edef\sem@F{\ifsem@first1\else0\fi}\edef\sem@L{\ifsem@last1\else0\fi}%
  \tcolorbox[sem strip, breakable, pad at break=\semTilePadV,
    top=\sem@inTop+\semTilePadV, bottom=\sem@inBot+\semTilePadV,
    underlay unbroken={\sem@draw\sem@F\sem@L11},
    underlay first={\sem@draw\sem@F010},
    underlay middle={\sem@draw0000},
    underlay last={\sem@draw0\sem@L01}]%
  \noindent{\bfseries #1.}\enspace\ignorespaces}
  {\endtcolorbox}

\makeatother

\usepackage{nicematrix}
\colorlet{tabHead}{gray!20}          
\colorlet{tabFirst}{gray!10}         
\colorlet{tabFrame}{gray!65!black}   
\colorlet{tabRule}{gray!45}
\newlength{\tabGap}
\newcommand{\tabArc}{4pt}                       
\newcommand{\tabTileArc}{3pt}                   
\newcommand{\tabhead}[2]{{\bfseries #1}\newline #2}
\newcommand{\tabrowhead}[1]{{\bfseries #1}}
\newcommand{\tabitem}{\par\noindent\hangindent=1em\hangafter=1\makebox[1em][l]{\textbullet}}
\newcommand{\tabtile}[3]{\fill[#1, rounded corners=\tabTileArc]
  ([xshift=\tabGap,yshift=-\tabGap]#2) rectangle ([xshift=-\tabGap,yshift=\tabGap]#3);}

\usepackage{tabularx}
\usepackage[textsize=footnotesize]{todonotes}

\usepackage[
    backend=biber,
    style=alphabetic,
    url=false,
    doi=false,
    isbn=false,
    sorting=nyt,
    backref=true,
    maxbibnames=10,
    maxcitenames=10,
    mincitenames=1,
]{biblatex}
\DefineBibliographyExtras{UKenglish}{}
\AtEveryBibitem{\clearlist{language}}
\AtEveryBibitem{\clearfield{issn}}

\usepackage{orcidlink}
\usepackage{booktabs}

\usepackage{comment}

\theoremstyle{definition}
\newtheorem{definition}{Definition}[section]

\newtheorem{example}[definition]{Example}

\theoremstyle{plain}
\newtheorem{lemma}[definition]{Lemma}

\newtheorem{theorem}[definition]{Theorem}

\newtheorem{proposition}[definition]{Proposition}

\Crefname{fact}{Fact}{Facts}

\theoremstyle{remark}
\newtheorem{claim}{Claim}[definition]

\Crefname{claim}{Claim}{Claims}
\newenvironment{claimproof}[1][Proof of Claim]{\begin{proof}[#1] }{ \end{proof}}
\setlist[enumerate, 1]{font=\upshape, itemsep=0.05em}
\setlist[enumerate, 2]{font=\upshape, itemsep=0.05em, nolistsep}
\setlist[itemize, 1]{noitemsep, nolistsep,font=\upshape}
\setlist[itemize, 2]{noitemsep, nolistsep,font=\upshape}

\usepackage{abstract}

\tikzset{
	vertex/.style={draw,circle,fill=gray},
	every node/.style={anchor=center},
	lbl/.style={color=lightgray}
}
 
\usepackage{orcidlink}
\title{Weighted Homomorphism Counts and Semiring Semantics: What Makes a Count Count?}

\author{Sophie Brinke \orcidlink{https://orcid.org/0009-0005-2865-0069}  \\ RWTH Aachen University \and Anuj Dawar \orcidlink{https://orcid.org/0000-0003-4014-8248} \\ University of Cambridge  \and Benedikt Pago \orcidlink{0000-0001-6377-1230} \\University of Cambridge}
\date{18.12.2026}

\usepackage{csquotes}
\usepackage{mathtools}
\usepackage{stmaryrd}
\usepackage{tikz}
\usepackage{pifont}
\usepackage{colortbl}
\usepackage{hyperref}

\usetikzlibrary{arrows, arrows.meta}
\usetikzlibrary{backgrounds}
\usetikzlibrary{calc}
\usetikzlibrary{decorations.markings}
\usetikzlibrary{decorations.pathmorphing}
\usetikzlibrary{decorations.pathreplacing}
\usetikzlibrary{fadings}
\usetikzlibrary{fit}
\usetikzlibrary{matrix}
\usetikzlibrary{patterns}
\usetikzlibrary{positioning}
\usetikzlibrary{shapes}
\usetikzlibrary{tikzmark}

\theoremstyle{definition}
\newtheorem{Definition}[theorem]{Definition}

\numberwithin{definition}{section}

\tikzset{
	graph edge/.style = {draw, thick},
}

\newcommand{\cutout}[1]{} 

\newcommand{\homind}[1]{\equiv^{#1}}

\newcommand{\tup}[1]{\bar{#1}}

\newcommand{\Trop}{\mathbb{T}}
\newcommand{\Vit}{\mathbb{V}}
\newcommand{\Nat}{\mathbb{N}}

\newcommand{\Bool}{\mathbb{B}}
\newcommand{\Fuzzy}{\mathbb{F}}

\newcommand{\Trio}{\textrm{Trio}}

\newcommand{\PosBool}{\textrm{PosBool}}
\newcommand{\Sorb}{\mathbb{S}}

\newcommand{\Tt}{\ensuremath{\mathcal{T}}}
\newcommand{\calS}{\mathcal{S}}
\newcommand{\Semiring}{\ensuremath{\calS}}
\newcommand{\Semi}{\Semiring}
\newcommand{\calL}{\mathcal{L}}
\newcommand{\calT}{\mathcal{T}}
\newcommand{\calF}{\mathcal{F}}
\newcommand{\calR}{\mathcal{R}}
\newcommand{\calC}{\mathcal{C}}
\newcommand{\calA}{\mathcal{A}}

\renewcommand{\phi}{\varphi}
\renewcommand{\theta}{\vartheta}
\renewcommand{\epsilon}{\varepsilon}
\renewcommand{\emptyset}{\varnothing}

\newcommand*{\bbQ}{\ensuremath{\mathbb{Q}}}

\newcommand*{\Gg}{\ensuremath{\mathcal{G}}}

\newcommand*{\calH}{\ensuremath{\mathcal{H}}}

\newcommand*{\Ff}{\ensuremath{\mathcal{F}}}

\newcommand*{\llb}{\ensuremath{\llbracket}}
\newcommand*{\rrb}{\ensuremath{\rrbracket}}
\newcommand*{\lms}{\{\!\{}
\newcommand*{\rms}{\}\!\}}

\newcommand{\Lovasz}{Lov\'asz}
\newcommand{\Dvorak}{Dvo\v{r}\'ak}

\DeclareMathOperator{\qr}{qr}
\DeclareMathOperator{\Lit}{Lit}
\DeclareMathOperator{\img}{\mathsf{img}}
\DeclareMathOperator{\Hom}{Hom}
\DeclareMathOperator{\tw}{tw}
\DeclareMathOperator{\Sym}{\mathbf{Sym}}
\newcommand{\realFO}{\operatorname{FO}}
\newcommand{\FO}{\operatorname{FO}^+(\neq)}
\newcommand{\posprimFO}[1][]{\operatorname{FO}_{\operatorname{pp}}^{#1}}
\newcommand{\exFO}{\exists{\operatorname{FO}^+(\neq)}}
\newcommand{\exposFO}{\exists{\operatorname{FO}^+}}

\DeclareMathOperator{\ml}{ml}

\newcommand{\bbN}{\mathbb{N}}
\newcommand{\bbZ}{\mathbb{Z}}

\DeclareMathOperator{\Aut}{Aut}
\DeclareMathOperator{\td}{td}

\DeclareMathOperator{\id}{id}

\newcommand*{\ext}[1]{\llbracket #1 \rrbracket}

\newcommand{\leanbaseurlOne}{https://laxarchive.org/lax-382186/Lax382186.} 
\newcommand{\leanbaseurlTwo}{https://laxarchive.org/lax-190964/Lax190964.}%
\definecolor{leangreen}{rgb}{0.0,0.4,0.1}

\newcommand{\leanOne}[1]{%
  \marginpar{\raggedright\footnotesize\href{\leanbaseurlOne #1.html}{Lean formalisation on \textsc{LaxLeanArchive}}}%
}

\newcommand{\leanTwo}[1]{%
  \marginpar{\raggedright\footnotesize\href{\leanbaseurlTwo #1.html}{Lean formalisation on \textsc{LaxLeanArchive}}}%
}

\title{Weighted Homomorphism Counts and Semiring Semantics: What Makes a Count Count?}

\begin{document}

\maketitle

    \begin{abstract}
        We develop the theory of graph homomorphism counting and homomorphism indistinguishability over arbitrary commutative semirings. 
        Up to now, most of the work connecting logic and homomorphism counting has focused on unweighted graphs and evaluation of homomorphism counts in either the Boolean semiring or in the natural numbers. Generalisations of this framework to other semirings and to weighted graphs have been called for several times, for instance by (Grohe, LICS 2020), (Atserias, Kolaitis \& Wu, LICS 2021), and (ten Cate, Dalmau, Kolaitis \& Wu, ICDT 2024). 

        We investigate in which semirings, apart from the natural numbers, homomorphism indistinguishability over graphs of bounded treedepth, or treewidth, captures equivalence in first-order logic with semiring semantics of bounded quantifier rank, or bounded variable number, respectively. This yields generalisations of results by Grohe (2020) and \Dvorak{} (2010). 
        Secondly, we study in which semirings it is possible to distinguish all graphs up to isomorphism by homomorphism counts, generalising a classic result of \Lovasz{} (1967). In all these cases, we determine the exact algebraic properties of semirings that are necessary and sufficient for the results to hold -- and hence measure a semiring's capacity to count. 

        Finally, we establish a general preservation theorem for homomorphism query algorithms, showing that query algorithms over
        ``strong'' semirings, which can count, can be reduced to query algorithms over weaker non-counting semirings, whenever the recognised graph class satisfies suitable closure properties. 
        This generalises the main result of (ten Cate, Dalmau, Kolaitis \& Wu, ICDT 2024) beyond the semirings $\bbN$ and $\Bool$.
    \end{abstract}

\section{Introduction}

There is by now a rich body of work on graph homomorphism counts as a means to distinguish non-isomorphic graphs, to characterise the expressive power of different logic fragments, or to recognise graph classes via so-called homomorphism query algorithms (see \cite{lovasz, Lovasz12, dvorak, Grohe20, MancinskaRoberson2020, DawarJakReg21, AtseriasKW21, tenCateDalKolWu24}, for example).
The foundation for all of this lies in the seminal result by \Lovasz\ from 1967, which identifies isomorphism of undirected graphs with their \emph{homomorphism indistinguishability}. More precisely, \Lovasz ' theorem establishes that two graphs $G$ and $H$ are isomorphic if, and only if, $G$ and $H$ admit the same number of homomorphisms from every finite graph~$F$~\cite{lovasz}.
Since then, extensive research has focused on relaxations of graph isomorphism based on homomorphism counts from restricted classes of graphs, opening up connections to a wide range of areas such as logic, quantum information \cite{MancinskaRoberson2020}, and machine learning \cite{xu_how_2019, morris_weisfeiler_2019}.
Most prominently, \Dvorak 's theorem\footnote{Later, this was independently proved by Dell, Grohe, and Rattan \cite{dell_et_al}.} states that two graphs $G$ and $H$ agree on all homomorphism counts from graphs of treewidth at most $k$ if, and only if, $G$ and $H$ are indistinguishable in the $(k+1)$-variable fragment of first-order logic with counting \cite{dvorak}.
In a similar vein, Grohe established a characterisation of homomorphism counts from patterns of bounded treedepth in terms of counting logic of bounded quantifier rank~\cite{Grohe20}.
It turns out that \emph{counting} plays a fundamental role in all these results: 
Merely knowing from which graphs $F$ there \emph{exists} a homomorphism into $G$ and $H$, respectively, is insufficient to determine whether or not $G$ and $H$ are isomorphic, and also \Dvorak 's and Grohe's theorems break if one considers equivalence with respect to classical first-order logic, without counting, and evaluates homomorphism counts in the Boolean semiring $\Bool = (\{0,1\}, \vee, \wedge, 0, 1)$ rather than in the natural numbers. 
This naturally raises the questions: \emph{What distinguishes the natural semiring $(\Nat, +, \cdot, 0,1)$ algebraically from the Boolean semiring $\Bool$ such that 
foundational results known for homomorphism indistinguishability over $\Nat$ hold? Do they generalise beyond $\Nat$, and to weighted graphs?
}

Characterisations of homomorphism indistinguishability relations on \emph{weighted} graph classes and over semirings beyond $\Bool$ and $\Nat$ have already been asked for at LICS 2021 by Atserias, Kolaitis and Wu \cite{AtseriasKW21}. 
Before that, at LICS 2020, Grohe posed the more specific question whether his logical characterisation of homomorphism indistinguishability over graphs of bounded treedepth can be extended to weighted graphs using a suitable weighted logic \cite{Grohe20}. We argue that first-order logic with \emph{semiring semantics} is the appropriate framework for this, and we are able to determine precisely which algebraic criteria of the semiring are necessary and sufficient for \Lovasz{}', \Dvorak{}'s and Grohe's theorems to generalise to \emph{semiring-weighted homomorphism counts} (see \cref{thm:main1Informal}). Notably, it turns out that \Lovasz ' theorem requires strictly stronger properties of the semiring than the other two, so our question for the precise algebraic meaning of ``counting'' has in fact a spectrum of answers.
On top of that, in the second part of the paper, we compare different semirings with respect to their power to recognise classes of weighted graphs by means of so-called \emph{homomorphism query algorithms}. In particular we study the eponymous question of \cite{tenCateDalKolWu24}, \emph{When Do Homomorphism Counts Help in Query Algorithms?}, in the more general set-up of semiring-weighted homomorphism counts, and provide a fairly detailed answer as to when a counting semiring can be replaced with a non-counting one in a query algorithm. 

\medskip

{\noindent\bfseries Semiring-weighted homomorphism counts.}
Previous work on homomorphism indistinguishability has focused on evaluating graph homomorphism counts in one of the two semirings $\Bool = (\{0,1\}, \vee, \wedge, 0, 1)$ and $\bbN = (\Nat, +, \cdot, 0,1)$. For finite graphs $F,G$, the $\Bool$-homomorphism count\footnote{Due to its established status, we retain the term \enquote{homomorphism count}; however, in the case of $\Bool$ this is not to be thought of as a count in the strict sense.}
$\hom_{\Bool}(F,G) \in \{0,1\}$ just expresses whether there exists a homomorphism from the \emph{pattern} $F$ to $G$ or not, and the $\bbN$-count $\hom_{\bbN}(F,G) \in \bbN$  evaluates to the number of different homomorphisms from $F$ to $G$. 
However, the notion is more flexible and generalises to arbitrary commutative semirings in a natural way, then expressing \emph{weighted} homomorphism counts into graphs with edge annotations from the semiring. 
More precisely, if $\Semi$ is a semiring, $G$ a graph with edge annotations $\pi \colon V(G) \times V(G) \to \Semi$, where non-edges are modelled by $0$-annotations, and $F$ a graph (without edge annotations but possibly with multiedges), then $\hom_{\Semi}(F,G) := \sum_{h \colon V(F) \to V(G)} \prod_{uv \in E(F)} \pi(h(u)h(v))$, where sum and product are taken in the semiring $\Semi$. This is the standard definition of homomorphism counts on weighted graphs \cite{Lovasz12}, which Atserias, Kolaitis, and Wu also suggested for the semiring-generalisation \cite{AtseriasKW21}. On $\{0,1\}$-annotated graphs $G$, for $\Semi \in \{\Bool, \bbN\}$, it is easy to see that $\hom_{\Semi}(F,G)$ has the semantics described above. 
Beyond that, residue-class rings or truncated variants of $\Nat$ may be used to perform modular counting \cite{BulatovKazeminia, LichterPS24} or counting up to a certain threshold, while evaluations in semirings of polynomials keep track of the edges lying in the image of a homomorphism and the number of edges mapped onto them. 
The latter also coincides with the so-called \emph{homomorphism polynomials} that are central objects in counting complexity and algebraic complexity (see e.g.\ \cite{KomarathPR23}). 
In the setting where the left-hand side pattern graphs are viewed as conjunctive queries, homomorphism counts in application semirings such as the tropical semiring $\Trop = (\mathbb{R}_{\geq 0}^\infty, \min, +, \infty, 0)$ or Viterbi semiring $\Vit=([0,1], \max, \cdot, 0, 1)$ may further provide practical information about their evaluation such as costs or reliability (see \cite{GreenTan17}, for example).

In all these cases, $\Semi$-homomorphism counts naturally induce a homomorphism indistinguishability relation $\equiv^\Semi$ on $\Semi$-graphs, where $G \equiv^\Semi H$, in this more general context, means that $\hom_\Semi (F, G) = \hom_\Semi(F,H)$ for all pattern graphs $F$. 
In just the same way as in the classical setting, relaxations of this relation are obtained by restricting the class of pattern graphs we require the $\Semi$-homomorphism counts to agree on, for example based on graph parameters such as treewidth or treedepth. We write $G \equiv^\Semi_{\tw k} H$ and $G \equiv^\Semi_{\td k} H$ if $\hom_\Semi (F, G) = \hom_\Semi(F,H)$ for all pattern graphs $F$ of treewidth or treedepth, respectively, at most $k$.

\medskip
{\noindent\bfseries \textbf{Semiring semantics}.} Originally introduced for the provenance analysis of database queries, semiring semantics has been extended into a systematic framework for evaluating logical statements, such as first-order formulas, over values in a fixed commutative semiring $\Semi=(S, +, \cdot, 0, 1)$.
The main idea is to evaluate formulas on $\Semi$-annotated structures, say graphs in which every edge carries some weight, and to interpret $\lor, \land, \exists, \forall$ by sums and products as specified by~$\Semi$. In semiring semantics, it is standard to allow negation only on atoms or not at all. Hence, throughout this paper, we will be working in positive FO, except that we often do allow negated equality atoms, i.e., $x \neq y$. This syntactic fragment of FO is denoted $\FO$. 
In \cref{subsec:SemSem}, we discuss in more detail why the absence of negation does not change the logical equivalence relations that we are interested in.
The beauty of semiring semantics in this context is that it allows us to unite several logics in a single syntactical framework, e.g., elementary equivalence with respect to \emph{counting logic} is just the same as indistinguishability in $\FO$ evaluated in the semiring $\bbN$ (see \cref{lem:countingLogicEquivalentToNLogic}).
A central research direction in the area of semiring semantics is to classify the status of classical model-theoretic results in different semirings and to isolate the algebraic properties of the semiring that are responsible for a model-theoretic property to hold or fail. Examples include the study of elementary equivalence and
the axiomatisability of finite semiring interpretations \cite{GraedelMrk21}, 0--1 laws \cite{GraedelHelNaaWil22}, Ehrenfeucht–Fraïssé games \cite{BrinkeGraMrk24}, compactness \cite{BrinkeDawGraMrkNaa26}, preservation theorems \cite{BrinkeDawGraPag26}, and the interplay
between local consistency and global consistency for relations over semirings \cite{AtseriasKol23, AtseriasKol24}.
Here, we complement these previous investigations: Instead of asking how far properties known from classical model theory generalise beyond the Boolean semiring, we now examine to which extent the Boolean semantics must be \emph{enriched} in order to exhibit behaviour similar to counting logic.

\ \\

{\noindent\bfseries Our contributions.} 
We study for which semirings $\Semi$, beyond $\Nat$, the distinguishing power of $\Semi$-homomorphism counts can be captured in terms of first-order logic with $\Semi$-semantics in the sense that the theorems by Dvořák and Grohe generalise. 
Unlike for the special case of $\Nat$, in this more general semiring setting, \Lovasz' theorem cannot be inferred from Dvořák's and Grohe's results, as elementary equivalence and isomorphism need not coincide on finite $\Semi$-graphs \cite{GraedelMrk21}. 
This is why we independently study in which cases $\Semi$-homomorphism counts from unrestricted patterns are expressive enough to distinguish $\Semi$-graphs up to isomorphism.
In fact, it is a consequence of our following main result that there are cases in which $\Semi$-homomorphism counts are too weak to distinguish all $\Semi$-annotated graphs up to isomorphism, even though they do capture their $\FO$-equivalence over $\Semi$ with a tight correspondence between the number of variables/quantifier rank and the treewidth/treedepth of the pattern graphs.

\begin{theorem}
\label{thm:main1Informal}
\leanOne{MainTheorem}
Let $\Semi$ be a commutative semiring. We have the following relationships between equivalence relations on $\Semi$-weighted finite graphs.
\begin{enumerate}[(1)]
\item\label{thm:main1Informal:first} For all $k \in \bbN$, logical equivalence in the $(k+1)$-variable fragment of \emph{existential positive} {\upshape FO} with $\Semi$-semantics coincides with $\equiv^{\Semi}_{\tw k}$. Similarly, logical equivalence in the quantifier-rank-$k$ fragment of \emph{existential positive} {\upshape FO} coincides with $\equiv^{\Semi}_{\td k}$.
\item\label{thm:main1Informal:second} \begin{tabular}[t]{@{}ll@{}}
&Logical equivalence in \emph{full} $(k+1)$-variable $\FO$ with $\Semi$-semantics coincides with $\equiv^{\Semi}_{\tw k}$\\ &for every $k \in \bbN$;\\
$\iff$ &the additive monoid of $\Semi$ is \emph{cancellative} and \emph{torsion-free};\\
$\iff$ &$\Semi$ embeds into a $\bbQ$-algebra.
\end{tabular}
\item\label{thm:main1Informal:third} \begin{tabular}[t]{@{}ll@{}}
&Logical equivalence in \emph{full} quantifier-rank-$k$ $\FO$ with $\Semi$-semantics coincides with $\equiv^{\Semi}_{\td k}$\\ &for every $k \in \bbN$;\\
$\iff$ &the additive monoid of $\Semi$ is \emph{cancellative} and \emph{torsion-free};\\
$\iff$ &$\Semi$ embeds into a $\bbQ$-algebra.
\end{tabular}
\item\label{thm:main1Informal:fourth} \begin{tabular}[t]{@{}ll@{}}
&The equivalence relation $\equiv^{\Semi}$ coincides with \emph{isomorphism}; \\
$\iff$ &$\Semi$ has the \emph{multiset power sum property};\\
$\iff$ &$\Semi$ embeds into a field of characteristic $0$.
\end{tabular}
\end{enumerate}
\end{theorem}
The theorems of \Dvorak{}~\cite{dvorak}, Grohe~\cite{Grohe20} and Lovász~\cite{lovasz} can then be obtained as special cases of~\ref{thm:main1Informal:second},~\ref{thm:main1Informal:third} and~\ref{thm:main1Informal:fourth}, respectively.  Assertion \ref{thm:main1Informal:first} is a generalisation of the well-known correspondence between homomorphic equivalence and equivalence in existential positive FO.

In \ref{thm:main1Informal:fourth}, the \emph{multiset power sum property (MPSP)} says that for any two non-identical finite multisets $A,B \subseteq \Semi$, there exists an exponent $k \in \bbN$ such that $\sum_{a \in A} a^k \neq \sum_{b \in B} b^k$. This property implies cancellativity and torsion-freeness of the additive monoid, but not vice versa; see \cref{sec:SemiringProperties} for more details. In \cref{sec:dvorakStyleResults}, we actually prove a more fine-grained version of \cref{thm:main1Informal}, showing that cancellativity alone, which is equivalent to the embeddability of $\Semi$ into a ring, suffices to capture logical equivalence in existential $\FO$ -- this case sits between \ref{thm:main1Informal:first} and \ref{thm:main1Informal:second} in \cref{thm:main1Informal}. Thus, the ``strongest'' algebraic structure that a semiring embeds into turns out to be the correct measure for its ability to count.

Apart from the study of weighted homomorphisms itself, \cref{thm:main1Informal} sheds light on the expressive power of first-order logic with semiring semantics and answers questions that have remained open in the literature. 
Grädel and Mrkonji\'{c}~\cite{GraedelMrk21} studied the question for which semirings $\Semi$, FO with $\Semi$-semantics can define $\Semi$-annotated graphs up to isomorphism, and identified both positive and negative examples.
As a consequence of \cref{thm:main1Informal},
on the class of cancellative and torsion-free semirings, we now obtain a complete picture.\footnote{The setting studied in \cite{GraedelMrk21} differs from ours in the treatment of negation. However, the statement remains valid in the setting of \cite{GraedelMrk21}, and we explain in \cref{sec:IsoVersusEqui} how our arguments carry over.}
\begin{restatable}{corollary}{IsoEquiMPSP}
\label{cor:isomorphismVsEquivalence}
\leanOne{IsomorphismVsEquivalence}
Let $\Semi$ be a commutative semiring whose additive monoid is cancellative and torsion-free. On the class of all $\Semi$-graphs, equivalence in $\FO$ with $\Semi$-semantics is the same as isomorphism if, and only if, $\Semi$ also has the multiset power sum property. Without any restriction on the additive monoid of $\Semi$, equivalence in \emph{existential positive} {\upshape FO} with $\Semi$-semantics coincides with isomorphism if, and only if, $\Semi$ has the multiset power sum property. 
\end{restatable}
\begin{proof} 
For the first statement, assume that the additive monoid of $\Semi$ is cancellative and torsion-free. If $\Semi$ also has the MPSP, then by \cref{thm:main1Informal} \ref{thm:main1Informal:fourth}, $\equiv^{\Semi}$ distinguishes all $\Semi$-graphs up to isomorphism. Hence, by \cref{thm:main1Informal} \ref{thm:main1Informal:second}, all non-isomorphic graphs are separable by a sentence in $\FO$ (in fact already an existential positive one by \cref{thm:main1Informal} \ref{thm:main1Informal:first}). Conversely, if all pairs of non-isomorphic graphs can be distinguished in $\FO$, then by \cref{thm:main1Informal} \ref{thm:main1Informal:second}, they are also distinguished by $\equiv^{\Semi}$. Thus, by \cref{thm:main1Informal} \ref{thm:main1Informal:fourth}, $\Semi$ has the MPSP. The second claim is proved analogously using \cref{thm:main1Informal} \ref{thm:main1Informal:first} instead of \cref{thm:main1Informal} \ref{thm:main1Informal:second}.
\end{proof}

Using the same arguments as in the above proof, we can read \cref{thm:main1Informal} and its more fine-grained version \cref{thm:mainResultDvorakSection} as telling us something about collapses between different FO-fragments with $\Semi$-semantics, depending on the strength of $\Semi$: For example, \cref{thm:main1Informal} \ref{thm:main1Informal:first} and \ref{thm:main1Informal:second} combined entail that whenever $\Semi$ embeds into a $\bbQ$-algebra, then the graph distinguishing power of $k$-variable $\FO$ collapses to $k$-variable \emph{existential positive} FO. Intuitively, in this case, the ``algebraic power'' of $\Semi$ already gives us the power of universal quantification without needing it explicitly as part of the syntax. Analogously, \cref{thm:mainResultDvorakSection} entails that in cancellative semirings, disequality atoms $x \neq y$ do not add extra power to existential positive FO.

\medskip

Moving away from characterisations of the homomorphism indistinguishability relations for \emph{fixed} semirings, in \cref{sec:QueryAlgos} we compare the distinguishing power of homomorphism counts \emph{across different} semirings in the framework of \emph{homomorphism query algorithms}. This is a formalism for defining or recognising graph classes via their left homomorphism profile from a fixed tuple of pattern graphs. 
Ten Cate, Dalmau, Kolaitis and Wu \cite{tenCateDalKolWu24} considered such query algorithms over $\Semi \in \{\Bool, \bbN \}$ in order to identify cases in which counting homomorphisms is not more powerful than merely checking existence.
The study of such query algorithms over semirings other than $\Bool$ and $\Nat$ has been identified as a direction for future research and is addressed in the second part of this paper.

Formally, a \emph{(homomorphism) query algorithm} over a semiring $\Semi$ consists of a tuple $\Ff = (F_1, \dots, F_k)$ of connected pattern graphs and a set $X \subseteq \Semi^k$. The algorithm recognises a class $\calC$ of $\Semi$-annotated graphs according to $G \in \calC \Longleftrightarrow (\hom_{\Semi}(F_1,G), \dots, \hom_{\Semi}(F_k,G)) \in X$. Query algorithms can be assumed to be \emph{reduced}, by which we mean that every tuple in $X$ is indeed realised as the homomorphism count of a graph in $\calC$.

One of the main results of \cite{tenCateDalKolWu24} (Theorem 5.2), shows that for graph classes closed under homomorphic equivalence, query algorithms over $\bbN$ collapse to query algorithms over $\Bool$.
Their proof shows even more, namely: If $(\calF,X)$ is the $\bbN$-query algorithm for the graph class, then an equivalent $\Bool$-query algorithm is simply $(\calF, h(X))$, where $h \colon \bbN \to \Bool$ is the unique semiring homomorphism from $\bbN$ to $\Bool$. 
Based on \cref{thm:main1Informal}, this can also be seen as a logical preservation theorem, in fact, in a very strong sense: 
In the proof of \cref{thm:main1Informal} \ref{thm:main1Informal:first}, we show that $\Semi$-homomorphism counts can be translated into equivalent existential positive sentences, so a query algorithm can be viewed as a tuple of existential positive sentences with accepting values given by $X$. Preservation of query algorithms under a semiring homomorphism $h \colon \Semi \to \Semi'$ then means that, up to applying $h$ to the edge annotations and the accepted valuations $X$, the query algorithm recognises the same graph class, regardless whether the semantics is evaluated in $\Semi$ or in $\Semi'$; in particular, it is not even necessary to change the query algorithm syntactically.

We generalise the result by ten Cate, Dalmau, Kolaitis and Wu to other semirings $\Semi, \Semi'$ and semiring homomorphisms $h \colon \Semi \to \Semi'$ and study in which cases query algorithms over ``algebraically stronger'' semirings $\Semi$, for example those that satisfy the MPSP and admit expressive homomorphism counts in the sense of \cref{thm:main1Informal} \ref{thm:main1Informal:fourth}, collapse to ``algebraically weaker'' semirings $\Semi'$ such as lattice semirings, which are not sensitive to multiplicities in any way because their sums and products are idempotent.
In \cite{tenCateDalKolWu24}, the closure condition on the graph class that enables such a preservation theorem is homomorphic equivalence, which is the same as $\equiv^{\Bool}$, i.e., homomorphism indistinguishability in the weaker semiring $\Semi' = \Bool$.
Here, this generalises to closure of $\calC$ under the relation $\sim_h$ defined by $G \sim_h H \iff h(G) \equiv^{\Semi'} h(H)$.
\begin{theorem}
\label{thm:main2informal}
\leanTwo{QueryAlgorithmPreservation}
Let $\Semi$ be an arbitrary commutative semiring, $\Semi'$ be a lattice semiring, and $h \colon \Semi \to \Semi'$ a surjective semiring homomorphism.
Let $(\calF, X)$ be a reduced $\Semi$-query algorithm that recognises a class $\calC$ of $\Semi$-graphs. If $\calC$ is $\sim_{h}$-closed, then $h$ preserves the query algorithm, that is, $(\calF, h(X))$ recognises the class $h(\calC)$.   
\end{theorem}

In \cref{sec:QueryAlgos}, we actually establish a more fine-grained version of this result, showing that if also the ``stronger'' left-hand side semiring $\Semi$ is a lattice, then a strictly weaker closure condition, namely closure of $h(\calC)$ under $\equiv^{\Semi'}$, is sufficient for the preservation of the query algorithm. We also show that this weaker closure is insufficient in general, and we prove that if $\Semi'$ is sufficiently strong, then \cref{thm:main2informal} can fail. Intuitively, this failure of query algorithm preservation is expected in light of \cref{thm:main1Informal}: If $\Semi'$ is so strong that $\equiv^{\Semi'}$ is just isomorphism, then $\sim_h$ is simply not a very restrictive closure condition on $\calC$.

\paragraph*{Related work}
Weighted graph homomorphism counting connects to a variety of topics in theoretical computer science. \Lovasz{} discusses weighted graph homomorphism counts in detail in his 2012 book \cite{Lovasz12},
showing how they can be used to naturally express various graph polynomials such as the Tutte polynomial, the chromatic polynomial, and others. Moreover, concepts from statistical physics can be modelled in this way, see also \cite{FreedmanLovSch04}. 
Weighted graph homomorphism counts and homomorphism polynomials also appear in machine learning, in particular they have been used to study the expressive power of graph neural networks, see e.g.~\cite{PunyLKML23}.

Notably, indistinguishability by weighted homomorphism counts has already appeared implicitly in database theory, albeit in a form dual to ours.
Via canonical structures, $\hom_\Semi(F,G)$ is precisely the value of the Boolean conjunctive query of~$F$ on the $\Semi$-annotated database~$G$ under semiring semantics~\cite{GreenKarTan07}.
Hence, $\hom_\Semi(F,G) = \hom_\Semi(F',G)$ holds for all $\Semi$-graphs~$G$ if, and only if, the conjunctive queries of $F$ and $F'$ are equivalent over $\Semi$-annotated graphs, a notion of query equivalence studied systematically by Green~\cite{Green11}.
This relation thus compares the pattern graphs by their right $\Semi$-valued profiles, whereas we compare the target $\Semi$-graphs by their left profiles.

Another interesting parallel that we would like to highlight are \emph{constraint satisfaction problems} (CSP). A CSP is a computational problem that asks whether a given relational structure, the instance, has a homomorphism into a fixed right-hand side structure, the template. Thus, it asks to evaluate $\hom_{\Bool}(-,B)$, for fixed $B$. 
The natural generalisation of CSP to the weighted setting is known as \emph{valued} CSP (VCSP). Here, the tuples in the relations of $B$ are usually annotated with weights in $\bbQ$, and the problem asks to evaluate whether there is a homomorphism from the instance into $B$ whose evaluation is at most a given threshold. This can be seen as evaluating $\hom_{\bbQ}(-,B)$, where $\bbQ$ is taken as the semiring with $\min$ and multiplication. VCSPs can model a variety of other problems, e.g., directed max-cut or resilience problems from database theory \cite{BodirskySL26}, and generalisations to other semirings are conceivable. 
Finally, a different semiring perspective on graph homomorphism counting has been used recently in \cite{topologicalPerspectiveHomCounts} as a means to characterise which equivalence relations on unweighted graphs are homomorphism indistinguishability relations (over $\bbN$). In that work, rather than counting the homomorphisms in varying semirings, the authors consider the semiring that is formed by the graphs themselves, with disjoint union and categorical product as addition and multiplication. Possibly, their characterisation can be extended to our framework of semiring homomorphism counts, too.

\subsection{AI Statement}
\begin{figure}[t]
  \centering
  \resizebox{\textwidth}{!}{
\begin{tikzpicture}[
    region/.style   = {rounded corners=10pt, draw=gray!65!black, line width=0.8pt},
    inner/.style    = {rounded corners=8pt, draw=gray!65!black, line width=0.8pt, fill=gray!28},
    idem/.style     = {rounded corners=8pt, draw=gray!55, dashed, line width=0.6pt},
    title/.style    = {font=\sffamily\bfseries\small, inner sep=0pt}, 
    sub/.style      = {font=\scriptsize, text=gray!45!black, inner sep=0pt},
    sr/.style       = {inner sep=1pt},
  ]

  \draw[rounded corners=10pt, draw=gray!45, line width=0.6pt]
        (-0.4,-1.5) rectangle (16.6,8.6);

  \begin{scope}
    \clip[rounded corners=8pt] (0.2,0.5) rectangle (10.0,7.5);
    \fill[gray!12, rounded corners=8pt] (4.8,-0.3) rectangle (16.2,8.0);
  \end{scope}

  \draw[region] (0.2,0.5)  rectangle (10.0,7.5);
  \draw[region] (4.8,-0.3) rectangle (16.2,8.0);

  \draw[inner] (5.25,3.9) rectangle (9.55,6.65);

  \draw[idem] (10.4,0.4) rectangle (15.8,6.0);

  \node[title, anchor=north west] at (0.55,7.15) {Cancellative};
  \node[sub,   anchor=north west] at (0.55,6.72) {embeds into a ring};

  \node[title, anchor=north east] at (15.85,7.65) {Torsion-free};

  \node[title, anchor=north, align=center] at (7.4,7.15) {Cancellative \& torsion-free};
  \node[sub,   anchor=south] at (7.4,0.65) {embeds into a $\mathbb{Q}$-algebra};

  \node[title, anchor=north, align=center] at (7.4,6.42) {Multiset power\\[1pt] sum property};
  \node[sub,   anchor=south] at (7.4,4.1) {embeds into a field of char.~$0$};

  \node[sub, anchor=north] at (13.1,5.8) {additively idempotent};

  \node[title, anchor=south west] at (-0.05,-1.3) {Commutative semirings};

  \node[sr] at (6.15,5.0) {$\Nat$};
  \node[sr] at (7.4,5.0)  {$\bbZ$};
  \node[sr] at (8.65,5.0) {$\Nat[X]$};

  \node[sr] at (6.15,3.0) {$\Nat \times \Nat$};
  \node[sr] at (8.65,3.0) {$\Nat[\bbZ_2]$};
  \node[sr] at (6.15,1.75) {$\Nat[\epsilon]$};
  \node[sr] at (8.65,1.75) {$\Trio(X)$};

  \node[sr] at (2.5,4.0) {$\bbZ_n$};

  \node[sr] at (11.4,4.7)  {$\Bool$};
  \node[sr] at (13.1,4.7)  {$\Bool[X]$};
  \node[sr] at (14.8,4.7)  {$\mathbb{W}(X)$};
  \node[sr] at (12.0,3.35) {$\Sorb(X)$};
  \node[sr] at (14.1,3.35) {$\PosBool(X)$};
  \node[sr] at (11.2,1.9)  {$\Fuzzy$};
  \node[sr] at (12.4,1.9)  {$\calL$};
  \node[sr] at (13.6,1.9)  {$\Vit$};
  \node[sr] at (14.8,1.9)  {$\Trop$};

  \node[sr] at (2.5,-0.55) {$\Nat_{\leq n}$};
\end{tikzpicture}}
  \caption{A landscape of semirings, classified by cancellativity, torsion-freeness and the multiset power sum property. For $\bbZ_n$ and $\Nat_{\leq n}$, we assume $n\geq 2$.}
  \label{fig:landscape}
\end{figure}
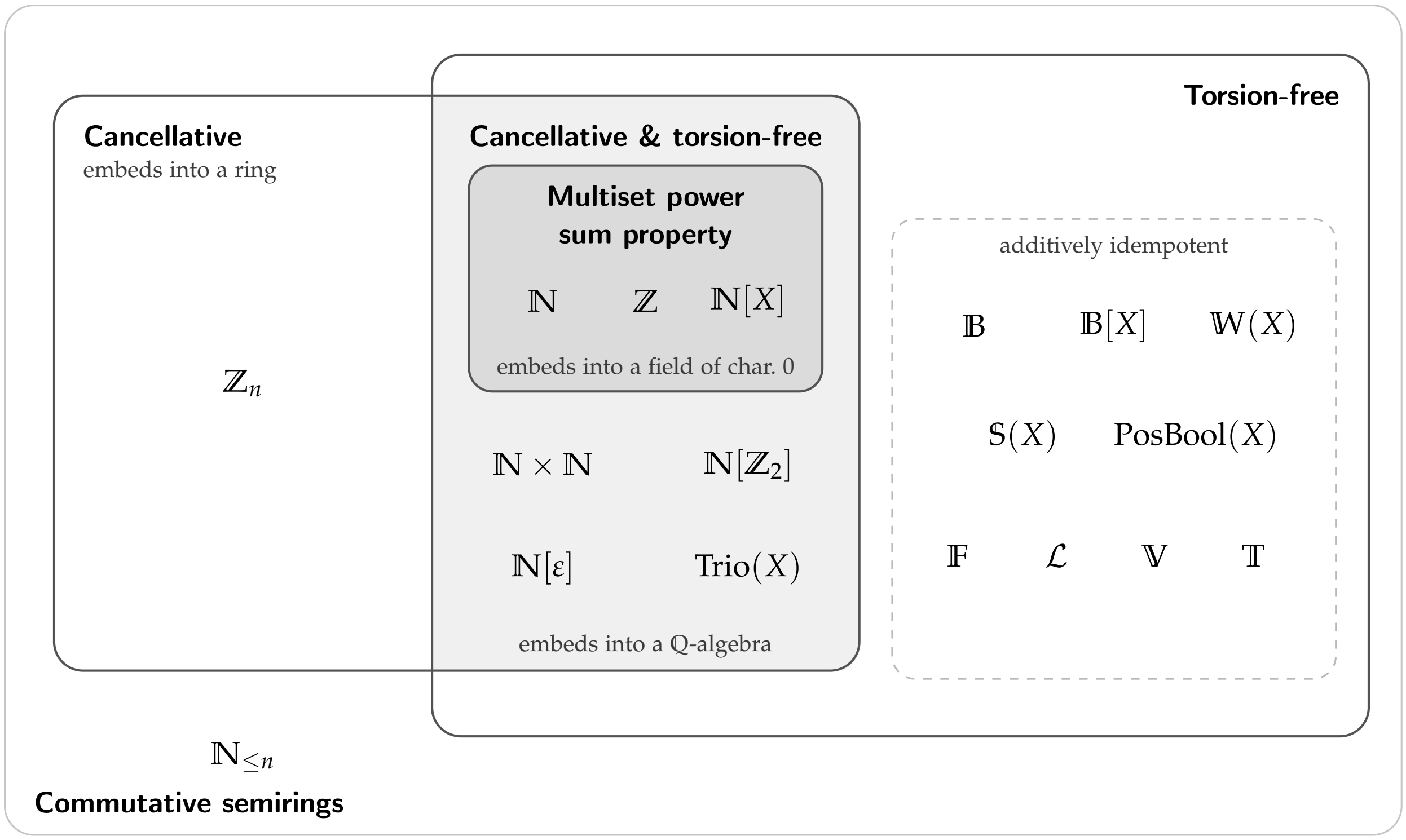

Almost all ideas in this paper were found by the human authors. The only exceptions are the following.
Gemini 3.1 Pro was used to come up with example semirings with the properties of interest, such as the ones depicted in \cref{fig:landscape}. 
Specifically it gave us an example of a semiring homomorphism that is not right-invertible between two semirings with the MPSP, namely $h \colon \bbZ[x] \to \bbZ[i]$. This is what we needed in \cref{prop:counterexampleStrongSemirings}.
The proof of that proposition is however human-made, except that Gemini helped us to find the invariant we used in Claim \ref{claim:invariant_for_X}.
Claude Opus 5.5 suggested and proved \cref{lem:characterisationsOfEmbeddability} \ref{lem:characterisationsOfEmbeddability:third} (initially we were not aware that also the MPSP has a characterisation in terms of embeddability). 
\cref{lem:twoElementWitness} is due to Claude; this is only needed in the formal justification that \cref{cor:isomorphismVsEquivalence} carries over to the more general setting studied by \cite{GraedelMrk21}.  
Apart from that, we used Claude to identify related literature and applications of weighted homomorphism counting. It also helped with the generation of \cref{fig:landscape}.

\section{Preliminaries}

All graphs in this paper are finite. By $[n]$, we mean the set $\{1, \dots, n\}$. Throughout the paper, whenever we write \emph{semiring}, we mean \emph{commutative semiring}. A commutative semiring $\Semi = (S,+, \cdot, 0, 1)$ is an algebraic structure with addition and multiplication such that both operations are commutative, associative, and have identity elements $0$ and $1$, respectively, with $0 \neq 1$. Moreover, for every $a \in \Semi$ it holds that $0 \cdot a = a \cdot 0 = 0$, and multiplication distributes over addition.
The two fundamental semirings in this paper are $\Bool = (\{0,1\}, \lor, \land, 0,1)$ and $\bbN = (\bbN, +, \cdot,0,1)$, where $+$ and $\cdot$ are the usual addition and multiplication of natural numbers. For an extensive list of examples, we refer to \cref{subsec:DefHomcounts}.

Even in semirings $\Semi$ different from $\bbN$, we will often talk about multiplication of semiring elements with natural numbers $n \in \bbN$, in the sense of $n$-fold addition of an element with itself. To distinguish this from semiring multiplication, we will write $n * s \coloneqq \sum_{i \in [n]} s$, for $s \in \Semi$, $n \in \bbN$.

\subsection{Semiring Semantics for First-order Logic} \label{subsec:SemSem}

First-order logic with semiring semantics is evaluated in annotated, or weighted, first-order structures. In this paper, we are only interested in semiring-annotated (undirected) graphs, which we call \emph{$\Semi$-graphs} for a semiring $\Semi$. 

\begin{Definition}
    Let $\Semi$ be a semiring. An \emph{$\Semi$-graph} is a pair $G = (V,\pi_G)$ where $V$ is a non-empty finite set of vertices and $\pi_G \colon V^2 \to \Semi$ is a semiring valuation for the edges which is symmetric in the sense that $\pi_G(u,v) = \pi_G(v,u)$ for every pair $(u,v) \in V^2$. 
\end{Definition}

Generally, a non-zero semiring valuation is to be understood as additional information about the presence of an edge, while a valuation of $0$ means an edge is not present. Note that, in this sense, we allow self-loops in $\Semi$-graphs. The signature of $G$ consists of a single binary relation symbol~$E$, and we denote the vertex set of an $\Semi$-graph $G$ by $V(G)$.

Semiring semantics for first-order logic lifts the edge annotations in $\Semi$-graphs from the atomic level to the evaluation of more complex formulas. This is  based on the idea that addition models the \emph{alternative} use of information, namely in disjunctions and existential quantification, and multiplication represents the \emph{joint} use of information, as in conjunction and universal quantification. 
Compared to other algebraic structures such as residuated lattices, which are commonly studied in the context of substructural logics (see \cite{GalatosJipKowHir07}, for example), semirings encompass a broad spectrum of algebraic structures, thus accommodating a wide range of applications, which we discuss in \cref{subsec:DefHomcounts}.
One natural consequence of this versatility is that, unlike the other connectives, negation cannot be modelled by an algebraic operation.
It is thus customary in semiring semantics to syntactically restrict the use of negation in formulas:
Typically, negation is only allowed in front of the atoms or not at all. In this paper, we allow the negation of equality atoms, denoted $x \neq y$, since this predicate is purely Boolean. However, we disallow negated relational atoms such as $\neg Exy$.  
The literature often circumvents the absence of a well-defined notion of negation of semiring values by effectively introducing a new annotated relation for the negated edges and demanding some duality between the annotations of edges and non-edges 
\cite{GraedelTan24}.
While this provides a meaningful semantics for applications such as the provenance analysis of database queries (see e.g. \cite{GraedelTan24, XuZhaAlaTan18}), it does not fit very cleanly to the standard framework of graph homomorphism counting, where 
it would be unnatural 
to track the absence of edges.

Therefore, throughout this paper, $\FO$ denotes the set of all \emph{negation-free} first-order formulas in the signature $\{E\}$ with \emph{equality} and \emph{disequality} atoms. 
We will also consider the fragments
\[
\posprimFO \subseteq \exposFO \subseteq \exFO \subseteq \FO,
\]
where $\exFO$ is the \emph{existential} fragment, i.e., without universal quantifiers, $\exposFO$ is the \emph{existential positive} fragment, where additionally, the disequality atom $x \neq y$ is forbidden (recall that any other form of negation is anyway forbidden in our definition of $\FO$), and $\posprimFO$ is the set of \emph{primitive positive} sentences.
A primitive positive sentence is one that only uses relational atoms, equality atoms, conjunction and existential quantification \footnote{Some authors additionally require prenex form, but insisting on this would increase the number of variables and quantifier rank.}.

For $k,q \in \bbN$, $\FO^k_q$ denotes the fragment where the \emph{number of variables} is bounded by $k$ and the \emph{quantifier rank} is bounded by $q$. The quantifier rank $\qr(\phi) \in \bbN$ is defined as the largest number of nested quantifiers appearing in any subformula of $\phi$.

\begin{Definition}[Semiring Semantics] \label{def:SemSem}
    Let $G=(V, \pi_G)$ be an $\Semi$-graph, $\phi(\bar x) \in \FO$, and $\bar v \subseteq V$ be an instantiation of the free variables in $\phi (\bar x)$.
	The semiring valuation $\pi_G\ext\phi$ is inductively defined by $\pi_G \llb E v_i v_j \rrb \coloneqq \pi_G (v_i,v_j)$ for relational atoms, $\pi \llb v_i = v_i \rrb \coloneqq 1 $ and $\pi \llb v_i = v_j \rrb \coloneqq 0$ for $v_i \neq v_j$ (and analogously for disequalities), and
	\begin{alignat*}{3}
		\pi \llb \psi \vee \theta \rrb &\coloneqq \pi \llb \psi \rrb +  \pi \llb  \theta \rrb, \hspace*{1cm} &  \pi \llb \forall x \psi (x) \rrb &\coloneqq \prod_{a \in V} \pi \llb \psi (a) \rrb, \\
		\pi \llb \psi  \wedge \theta \rrb &\coloneqq \pi \llb \psi  \rrb \cdot  \pi \llb  \theta \rrb, \hspace*{1cm}  & \pi \llb \exists x \psi (x) \rrb &\coloneqq \sum_{a \in V} \pi \llb \psi (a) \rrb.
	\end{alignat*}
\end{Definition}

For each semiring $\Semi$, this semantics of $\FO$ and its fragments naturally induces an equivalence relation on the class of all $\Semi$-graphs: We write $G \equiv_{\FO}^{\Semi} H$ to denote that $\pi_G \llb \phi  \rrb =\pi_H \llb \phi  \rrb$ for all sentences $\phi \in \FO$, and analogously $G \equiv_{L}^{\Semi} H$ for the fragments $L$ of $\FO$ introduced above. 

Based on this definition, we can formally state our claim from the introduction that counting logic can be recovered as a special case of $\FO$ evaluated in the natural numbers -- and, hence, that \Dvorak{}'s and Grohe's theorem can be recovered from our main result \cref{thm:main1Informal}.
To this end, we let $\calC$ denote first-order logic \emph{with unrestricted negation} and counting quantifiers of the form $\exists^{\geq i}$, one for each $i \in \bbN$, with the obvious semantics, and $\calC^k$ and $\calC_q$ its $k$-variable and quantifier-rank-$q$ fragment. 
In the special case where a pair of $\Nat$-graphs only carries annotations in $\{0,1\}$, we can likewise view them as classical graphs without annotations and query their equivalence not just in terms of $\FO$ with $\Nat$-semantics, but also in terms of classical Boolean logics such as $\calC$. 
Due to the fact that both equivalence relations are captured by bijection games,
we can establish the following relationship between counting logic and first-order logic with $\Nat$-semantics (see \cite[Proposition 4.12]{Brinke23}\footnote{Strictly speaking,~\cite{Brinke23} studies a more general setting than ours: it allows annotations of both positive and negative relational literals, subject to the condition that exactly one literal of each complementary pair has annotation~$0$.
For interpretations with all annotations in $\{0,1\}$, however, the annotations of negative literals are determined by those of the positive ones, so negative literals can simply be omitted from the characteristic sentences in \cite[Theorem 3.47]{Brinke23}. Moreover, the construction, which is stated for quantifier rank, extends to the $k$-pebble bijection game and the $k$-variable fragment by requantifying variables.}). 

\begin{proposition}
\label{lem:countingLogicEquivalentToNLogic}
\leanOne{CountingLogicComparison}
Let $G,H$ be two $\bbN$-graphs whose edge annotations are all in $\{0,1\}$.
For all $k,q \in \bbN$, it holds that
\[
G \equiv_{\calC^k} H \iff G \equiv_{\FO^k}^\bbN H \hspace{5mm} \text{ and }\hspace{5mm}  G \equiv_{\calC_q} H \iff G \equiv_{\FO_q}^\bbN H.
\]
\end{proposition}

Note that, in particular, the absence of negation in $\FO^k$ with $\bbN$-semantics does not diminish its graph distinguishing power compared to $\calC^k$, where negation is explicitly allowed. This also justifies our design choice of forbidding negated relational atoms in our semiring logics.

\subsection{Counting Homomorphisms into $\Semi$-graphs} \label{subsec:DefHomcounts}

When we count homomorphisms from a graph $F$ to a graph $G$, $G$ will always be an $\Semi$-graph, and $F$ a \emph{pattern graph}; in this paper, by a pattern graph we always mean a standard non-empty finite undirected multigraph, without edge annotations, but possibly with loops. Assuming that the right-hand side graphs carry semiring annotations while the left-hand side graphs do not is the standard setting for evaluating homomorphism counts in general semirings and appears already in \cite{Lovasz12, AtseriasKW21, FreedmanLovSch04}, for example.
Note that there is no asymmetry in assuming that the pattern $F$ may contain multiedges while the $\Semi$-graph $G$ does not. In $\Semi$-graphs, edge multiplicities can be modelled implicitly through their annotation. $\Nat$-graphs, for example, can be understood as multigraphs in the classical, unweighted sense (see \cite[Section 5.2.1]{Lovasz12}).
Sometimes we will also need to consider \emph{labelled $\Semi$-homomorphism counts}\footnote{Here, labels refer to vertex labels and are not to be confused with semiring annotations.}. They 
play the role of evaluations of formulas with free variables, while homomorphism counts of unlabelled graphs correspond to sentences. 
For $k \in \bbN$, a \emph{$k$-labelled} pattern graph or $\Semi$-graph is a graph with up to $k$ distinguished vertices. When we want to emphasise the fact that a graph is labelled, we also write $F[\bar a]$, where $\bar a \in V(F)^k$ is the tuple of labelled vertices. 

\begin{Definition}[Semiring-weighted homomorphism counts]
Let $\Semi$ be a semiring and $F$ be a pattern graph. Then $\hom_{\Semi}(F, -)$ is the function that takes as input an $\Semi$-graph $G$ and maps it to the \emph{$\Semi$-homomorphism count} from $F$ to $G$
\[
\hom_{\Semi}(F, G) \coloneqq \sum_{f \colon V(F) \to V(G)} \prod_{uv \in E(F)} \pi_G(f(u)f(v)). 
\]
Here, the sum and product are taken in $\Semi$. If $F$ has $k$ labels $a_1, \dots, a_k$ and $G$ has $k$ labels $b_1, \dots, b_k$, then the \emph{labelled} $\Semi$-homomorphism count is
\[
\hom_{\Semi}(F[\bar{a}], G[\bar{b}]) \coloneqq \sum_{\stackrel{f \colon V(F) \to V(G),}{f(\bar{a}) = \bar{b}}} \prod_{uv \in E(F)} \pi_G(f(u)f(v)). 
\]
\end{Definition}

As an immediate consequence of this definition, semiring-weighted homomorphism counts commute with semiring homomorphisms.

\begin{proposition} \label{prop:HomcountsCommuteWithHoms}
    Let $\Semi, \Semi'$ be semirings and $h \colon \Semi \to \Semi'$ be a semiring homomorphism. Let further $G=(V, \pi_G)$ be an $\Semi$-graph. For the $\Semi'$-graph $h(G)\coloneqq (V, h \circ \pi_G)$ and any pattern $F$, it holds that $\hom_{\Semi'} (F,h (G)) = h(\hom_{\Semi} (F, G))$.
\end{proposition}

\begin{proof}
    Because $h$ is a semiring homomorphism $(*)$, we have
    \begin{align*}
        \hom_{\Semi'} (F, h(G)) &= \sum_{f \colon V(F) \to V(G)} \prod_{uv \in E(F)} h(\pi_G(f(u)f(v))) \\
        &\overset{*}= h \Bigl( \sum_{f \colon V(F) \to V(G)} \prod_{uv \in E(F)} \pi_G(f(u)f(v)) \Bigr) = h(\hom_\Semi(F, G)). \qedhere
    \end{align*}
\end{proof}

Analogously to the classical unweighted setting, every class of pattern graphs induces a \emph{homomorphism indistinguishability relation} on $\Semi$-graphs. The following relations will be relevant in this paper. We write $G \equiv^{\Semi} H$ if $\hom_{\Semi}(F,G) = \hom_{\Semi}(F,H)$ for \emph{all} pattern graphs~$F$. 
For $k \in \bbN$, we write $G \equiv^{\Semi}_{\tw k} H$ if $\hom_{\Semi}(F,G) = \hom_{\Semi}(F,H)$ for all pattern graphs $F$ of \emph{treewidth} at most $k$, and $G \equiv^{\Semi}_{\td k} H$ if $\hom_{\Semi}(F,G) = \hom_{\Semi}(F,H)$ for all pattern graphs $F$ of \emph{treedepth} at most $k$.
We will write $\tw(F), \td(F)$ for the treewidth and treedepth of a pattern graph $F$. These graph parameters are fairly standard, and we refer to \cite{AdlerFSS26} for definitions and a discussion of their relationship.

\paragraph*{Gluing products and homomorphism counts}
A central concept in the theory of homomorphism counting is the compositionality of pattern graphs and their homomorphism counts with respect to products:
If $F_1[\bar a], F_2[\bar a]$ are labelled graphs with the same labels, then their \emph{product} $F_1[\bar{a}] \cdot F_2[\bar{a}]$ is defined as the $\bar{a}$-labelled graph that is obtained by taking the disjoint union of the two graphs and identifying, for each $i \in [k]$, the two vertices carrying the label $a_i$.  
This is also often referred to as ``gluing'' the graphs together at the labels. It is a standard fact that products of labelled homomorphism counts correspond precisely to the gluing operation; it is easy to check that this is also true for our semiring homomorphism counts.

\begin{lemma}
\label{lem:graphProducts}
Let $F_1[\bar a], F_2[\bar a]$ be $k$-labelled graphs, and $G$ an arbitrary $\Semi$-graph. For every $\bar{b} \in V(G)^k$,
\[
\hom_{\Semi}(F_1[\bar{a}], G[\bar{b}]) \cdot \hom_{\Semi}(F_2[\bar{a}], G[\bar{b}]) = \hom_{\Semi}((F_1\cdot F_2)[\bar{a}], G[\bar{b}]).
\]
\end{lemma}
\begin{proof}
Let $F \coloneqq F_1 \cdot F_2$.
By definition, $\hom_{\Semi}(F[\bar{a}], G[\bar{b}]) = \sum_{\stackrel{h \colon V(F) \to V(G),}{h(\bar{a}) = \bar{b}}} \prod_{uv \in E(F)} \pi(h(u)h(v))$.
Every $h \colon V(F) \to V(G)$ in the sum can be decomposed into two maps $h_1 \colon V(F_1) \to V(G)$ and $h_2 \colon V(F_2) \to V(G)$ that agree on the labels, that is, map $\bar a$ to $\bar{b}$. Thus,
\begin{align*}
&\sum_{\stackrel{h \colon V(F) \to V(G),}{h(\bar{a}) = \bar{b}}} \prod_{uv \in E(F)} \pi_G(h(u)h(v))\\ 
&= \Big(\sum_{\stackrel{h_1 \colon V(F_1) \to V(G),}{h_1(\bar{a}) = \bar{b}}} \prod_{uv \in E(F_1)} \pi_G(h(u)h(v)) \Big) \cdot \Big(\sum_{\stackrel{h_2 \colon V(F_2) \to V(G),}{h_2(\bar{a}) = \bar{b}}} \prod_{uv \in E(F_2)} \pi_G(h(u)h(v)) \Big)\\
&= \hom_{\Semi}(F_1[\bar{a}], G[\bar{b}]) \cdot \hom_{\Semi}(F_2[\bar{a}], G[\bar{b}]).
\end{align*}
\end{proof}

As a consequence of this, we can restrict our attention to connected patterns without losing any graph distinguishing power.
\begin{lemma}
\label{lem:connectedPatternsSuffice}
Let $G,H$ be two $\Semi$-graphs, for a semiring $\Semi$. 
If $G \not\equiv^{\Semi} H$, then there exists a \emph{connected} pattern $F$ such that 
$\hom_{\Semi}(F,G) \neq \hom_{\Semi}(F,H)$.
If $G \not\equiv^{\Semi}_{\tw k} H$ or $G \not\equiv^{\Semi}_{\td k} H$, respectively, then $F$ can be assumed to have treewidth/treedepth at most $k$. 
\end{lemma}
\begin{proof}
Assuming $G \not\equiv^{\Semi} H$, there exists some pattern $F'$ such that $\hom_{\Semi}(F',G) \neq \hom_{\Semi}(F',H)$. This $F'$ can be written as the (unlabelled) product of its connected components. By \cref{lem:graphProducts}, there exists a component $F$ of $F'$ whose $\Semi$-homomorphism count distinguishes $G$ and $H$. Moreover, $\tw(F) \leq \tw(F')$ and $\td(F) \leq \td(F')$. 
\end{proof}

\paragraph*{From counting to costs: Semiring homomorphism counts in action}
Depending on the chosen semiring, weighted homomorphism counts can provide all sorts of information that is relevant in various application contexts. A list of examples is given below. Viewing pattern graphs as conjunctive queries, also applications from the study of annotated databases, such as costs or confidence, carry over (see \cite{GreenKarTan07}, for example).

\begin{semexamples}
    \begin{semexample}{Counting in multigraphs}
    The edge annotations in an $\Nat$-graph $G$ can be understood as multiplicities.
    Then, $\hom_\Nat(F,G)$ is the number of homomorphisms from $F$ into the multigraph $G$ in the node-and-edge sense~\cite{Lovasz12}.
    Classical unweighted homomorphism counts are recovered as the special case where all annotations in $G$ are $0$ or $1$.
    \end{semexample}
 
    \begin{semexample}{Threshold counting}
    Truncated variants $\Nat_{\leq n}=(\{0, \dots, n\}, +_{\leq n}, \cdot_{\leq n}, 0, 1)$ of $\Nat$, where $a +_{\leq n} b \coloneqq \min (a+b,n)$ and analogously for $\cdot_{\leq n}$, count homomorphisms into simple graphs or multigraphs up to a threshold~$n$.
    That is, $\hom_{\Nat_{\leq n}}(F,G)$ records whether there are exactly $0, 1, \dots, n-1$ or at least $n$ homomorphisms.
    \end{semexample}
    
    \begin{semexample}{Modular counting}
    Residue class rings $\bbZ_n$, for $n \in \Nat_{>0}$, count homomorphisms modulo~$n$.
    \end{semexample}
    
    \begin{semexample}{Simultaneous counting}
    An annotation $(a,b) \in \Nat \times \Nat$ can be read as the multiplicities of an edge in two multigraphs $G_1$ and $G_2$ on the same vertex set, for instance two edge relations or two snapshots of an evolving network.
    Then $\hom_{\Nat\times\Nat}(F,G) = (\hom_\Nat(F,G_1), \hom_\Nat(F,G_2))$, and $\Nat^k$ handles $k$ such layers at once.
    Restricting to pairs with $a \leq b$ yields interval annotations, i.e.\ multiplicities known only up to lower and upper bounds, and the homomorphism count is then an interval bounding the true count.
    \end{semexample}
    
    \begin{semexample}{Counting with parity}
    In a signed graph, whose edges are annotated with $1$ (positive) or $g$ (negative) in the group semiring $\Nat[\bbZ_2] = \{a + bg \mid a,b \in \Nat\}$ with $g^2 = 1$, the value $\hom_{\Nat[\bbZ_2]}(F,G) = a + bg$ separates the homomorphisms using an even number of negative edges ($a$) from those using an odd number ($b$).
    In signed social networks, positive and negative edges model relations such as friendship and enmity or trust and distrust.
    For triangle patterns, $a$ and $b$ count, up to a factor of $6$ (the number of triangle automorphisms), the balanced and unbalanced triangles of \emph{structural balance theory} from psychology \cite{CartwrightHar56}: a triangle is \emph{balanced} if it has an even number of negative edges, as in ``the friend of my friend is my friend'' and ``the enemy of my enemy is my friend''.
    The proportion $a/(a+b)$ of balanced triangles is a standard measure of how balanced a network is.
    Annotating with $\pm 1 \in \bbZ$ instead yields only the signed count $a - b$.
    \end{semexample}
    
    \begin{semexample}{Homomorphism polynomials}
    If every edge $e$ of $G$ is annotated with its own variable $x_e$, then $\hom_{\Nat[X]}(F,G) = \sum_{h} \prod_{uv \in E(F)} x_{h(u)h(v)}$ lists every homomorphism together with the multiset of edges of $G$ it uses.
    Since $\Nat[X]$ is the free commutative semiring, the homomorphism count in any other semiring $K$ is obtained from this polynomial by substituting the actual annotations for the variables.
    Quotients of $\Nat[X]$ forget parts of this information: $\Trio(X)$ ignores how often an edge is used, $\Bool[X]$ ignores how many homomorphisms use the same edges, $\mathbb{W}(X)$ ignores both, and $\Sorb(X)$ and $\PosBool(X)$ keep only the minimal edge multisets and edge sets, respectively, that support a homomorphism.
    \end{semexample}
    
    \begin{semexample}{Sensitivity of counts}
    Over the dual numbers $\Nat[\epsilon]$ with $\epsilon^2 = 0$, annotating a set of marked edges with $1 + \epsilon$ and all other edges with $1$ gives $\hom_{\Nat[\epsilon]}(F,G) = \hom(F,G) + d\,\epsilon$, where $d$ is the total number of times the homomorphisms use a marked edge.
    Equivalently, $d$ is the derivative of the homomorphism count with respect to the multiplicities of the marked edges; it measures how sensitive the count is to these edges.
    \end{semexample}
    
    \begin{semexample}{Existence}
    Over the Boolean semiring $\Bool$, $\hom_\Bool(F,G) = 1$ if, and only if, there is a homomorphism from $F$ to $G$.
    This is the classical setting of constraint satisfaction problems and of conjunctive query evaluation under set semantics.
    \end{semexample}
    
    \begin{semexample}{Contexts}
    In a bounded distributive lattice such as $\calL=(\mathcal{P}(\Omega), \cup, \cap, \emptyset, \Omega)$, each edge can be annotated with the set of contexts in which it is present, for instance time points of a temporal network, users allowed to see it, or possible worlds.
    Then $\hom_{\mathcal{P}(\Omega)}(F,G)$ is the set of contexts in which a complete homomorphic image of $F$ exists; for instance, the days on which a network contains a triangle, or the users who can see a copy of~$F$.
    \end{semexample}
    
    \begin{semexample}{Capacity}
    In the fuzzy semiring $\Fuzzy = ([0,1], \max, \min, 0, 1)$, edge annotations can be read as capacities or strengths of links.
    Then $\hom_\Fuzzy(F,G)$ is the largest $c$ such that $F$ still maps into the subgraph of edges with annotation at least~$c$, i.e.\ the bottleneck capacity of the best realisation of $F$ in $G$; for paths, this is the classical widest-path problem.
    \end{semexample}
    
    \begin{semexample}{Reliability}
    In the Viterbi semiring $\Vit = ([0,1], \max, \cdot, 0, 1)$, edge annotations can be read as confidence scores that the edges are present.
    Then $\hom_\Vit(F,G)$ is the reliability of the most reliable realisation of $F$ in $G$, counting each edge as often as it is used.
    \end{semexample}
    
    \begin{semexample}{Costs}
    In the tropical semiring $\Trop = (\mathbb{R}_{\geq 0} \cup \{\infty\}, \min, +, \infty, 0)$, edge annotations are costs or lengths, and $\hom_\Trop(F,G)$ is the minimal total cost of a homomorphic image of $F$, counting each edge as often as it is used; for paths, this is the shortest-path problem.
    \end{semexample}
\end{semexamples}

\subsection{Notions of Depth and Width in Graph Decompositions}
\label{sec:graphDecompositions}

We will be interested in capturing the quantifier rank and number of variables of $\FO$-formulas with structural graph parameters. For this purpose, Adler, Fluck, Seppelt and Spitzer \cite{AdlerFSS26} defined, for every $k,q \in \bbN$, the graph class $\calT^k_q$.
A graph $F$ is in $\calT^k_q$ if it admits a \emph{$k$-pebble forest cover} of depth $\leq q$ \cite[Definition 3.1]{AdlerFSS26}. We are not going to need the definition of this, but note that every graph $F \in \calT^k_q$ has \emph{treewidth} at most $k-1$ and \emph{treedepth} at most $q$. 
We are going to need the following standard characterisation of graphs of very low treewidth/treedepth, respectively.
\begin{lemma}
\label{lem:lowTreedepthGraphs}
Let $F$ be a pattern graph such that $\tw(F) \leq 1$ or $\td(F) \leq 2$. Then the underlying simple graph of~$F$, without loops and multiedges, is a forest, i.e., a disjoint union of trees.
\end{lemma}
\begin{proof}
Loops and multiedges do not affect treewidth or treedepth, so we may assume without loss of generality that $F$ is simple.
In case that $\tw(F) \leq 1$, it is well-known that $F$ is a forest, and in fact, this is ensured by the definition of treewidth. If $\td(F) \leq 2$, it follows for example from \cite[Lemma 2.1]{NesetrilM08b} that $F$ is a forest whose connected components are star graphs.
\end{proof}

We will use the following characterisation of the class $\calT^k_q$ in terms of \emph{$k$-construction trees}:
\begin{Definition}[{\cite[Definition 3.3]{AdlerFSS26}}]
\label{def:kqConstructionTree}
Let $F$ be a (possibly labelled) pattern graph. A $k$-construction tree for $F$ is a tuple $(T,\lambda,r)$, where $T$ is a tree rooted at $r$, and $\lambda$ is a function assigning $k$-labelled pattern 
graphs to the nodes of $T$ such that:
\begin{enumerate}[(1)]
\item $\lambda(r) = F$,
\item for every leaf $\ell \in V(T)$, $\lambda(\ell)$ is a pattern graph with a label on each vertex,
\item all internal nodes $t \in V(T)$ with exactly one child $t'$ are elimination nodes, that is, $\lambda(t)$ can be obtained from $\lambda(t')$ by removing one label, and
\item all internal nodes $t \in V(T)$ with more than one child $u_1, \dots, u_m$ are product nodes, that is $\lambda(t) = \prod_{i \in [m]} \lambda(u_i)$.
\end{enumerate}
The elimination depth of a construction tree is the maximum number of elimination nodes on any path from the root $r$ to a leaf.
A graph is called \emph{$(k,q)$-constructible} if it admits a $k$-construction tree of elimination depth at most $q$.
\end{Definition}

By \cite[Theorem 3.4]{AdlerFSS26}, a graph $F$ is $(k,q)$-constructible if, and only if, $F \in \calT^k_q$.

\section{Key Semiring Properties and their Relationships} \label{sec:SemiringProperties}

We introduce the properties of semirings that will be relevant for capturing the expressive power of $\Semi$-homomorphism counts in terms of $\FO$-fragments and isomorphism.

\begin{Definition}[Cancellativity and torsion]
\label{def:cancellative}
We call a semiring $\Semi$ \emph{cancellative} if its additive monoid is.
That is, if for all $a,b,c \in \Semi$ $a+c = b+c$ implies $a=b$.
We call $\Semi$ \emph{torsion-free} if its additive monoid is, meaning that for all $a,b \in \Semi$, all $n \in \bbN_{>0}$, $n * a = n * b$ implies $a = b$.
\end{Definition}

As shown below, being cancellative and torsion-free are independent semiring properties that do not mutually imply each other. 
An even stronger property, which implies both cancellativity and torsion-freeness, but is not implied by them, is what we call the \emph{multiset power sum property}.

\begin{Definition}[Multiset power sum property]
\label{def:MPP}
Let $A$ and $B$ be finite multisets in $\Semi$. We say that a natural number $k \geq 0$ \emph{distinguishes $A$ from $B$} if  
\[
\sum_{a \in A} a^k \neq \sum_{b \in B} b^k.
\]
We say that $\Semi$ has the \emph{multiset power sum property (MPSP)} if for every two distinct finite multisets $A, B$, there is a natural number $k\geq 0$ that distinguishes $A$ from $B$.
\end{Definition}
In this definition, by convention, $0^0 = 1$.

We observe that cancellativity, torsion-freeness, and the multiset power sum property are indeed independent of each other, except that the latter implies the two former properties.

\begin{proposition}
\label{lem:cancellativityNotImplies}
    There is a semiring that is torsion-free, but is not cancellative. Also, there is a semiring that is cancellative but not torsion-free.
\end{proposition}
\begin{proof}
    For the first part, let $\Semi_3 = (\{0,\varepsilon, 1\}, \max, \min, 0, 1)$ and consider the semiring $\Semi$ which we obtain from the product semiring $\Nat \times \Semi_3$ by removing the elements $(0,\varepsilon)$ and $(0,1)$. $\Semi$ is torsion-free: Let $(s,t) \neq (s',t') \in \Semi$. We have $n * (s,t) = (n \cdot s, t)$ and $n * (s',t') = (n \cdot s', t')$.
    So if $t \neq t'$ we already have $n * (s,t) \neq n * (s',t')$. 
    Otherwise, $s \neq s'$, implying $n \cdot s \neq n \cdot s'$ and hence also $n * (s,t) \neq n * (s',t')$.
    However, $\Semi$ is not cancellative. For instance, $(1, 0) + (1,1) = (2,1) = (1,\varepsilon) + (1,1)$.

    As an example of a semiring that is cancellative but not torsion-free, we can take any field of finite characteristic, say $\bbZ_3$. 
\end{proof}

To establish that the multiset power sum property implies cancellativity and torsion-freeness, we need the following lemma, which essentially states that torsions and counterexamples to cancellativity propagate to powers. It is not difficult to verify, and we defer its proof to Appendix \ref{app:embeddability}.

    \begin{restatable}{lemma}{TorsionAndCancCounterexPropToPowers}
    \label{lem:TorsionAndCancCounterexPropToPowers}
        Let $\Semi$ be a semiring, $s,t,u \in \Semi$, and $n,k \in \Nat$.
        \begin{enumerate}[(1)]
            \item If $n*s = n*t$, then $n* s^k = n*t^k$.\label{lem:TorsionAndCancCounterexPropToPowers:first}
            \item If $s+u=t+u$, then $s^k+(t+u)^k= t^k + (t+u)^k$.\label{lem:TorsionAndCancCounterexPropToPowers:second}
        \end{enumerate}
    \end{restatable}

\begin{proposition}
\label{lem:distinguishingImpliesCancellativityAndUnqiueInverses}
    Every semiring that has the multiset power sum property is cancellative and torsion-free. 
\end{proposition}
\begin{proof}
We prove the result by contraposition.
Suppose $\Semi$ is not cancellative. Then there are $s,t,u \in \Semi$ such that $s+u = t+u$ but $s \neq t$.
By Lemma \ref{lem:TorsionAndCancCounterexPropToPowers} \ref{lem:TorsionAndCancCounterexPropToPowers:second}, we have for all $k \in \bbN$ that $s^k + (t+u)^k = t^k + (t+u)^k$. Hence, the multisets $\{ \{ s,(t+u) \}\}$ and $\{ \{ t,(t+u) \}\}$ are not distinguished by any $k$, even though they are not equal. Hence, $\Semi$ violates the MPSP.

Suppose now that $\Semi$ is not torsion-free. Then there exist $s,t \in \Semi$ and $n \geq 1$ such that $n * s = n * t$, but $s \neq t$. Then also for every $k \in \bbN$, we have 
$n * s^k = n * t^k$ by \cref{lem:TorsionAndCancCounterexPropToPowers} \ref{lem:TorsionAndCancCounterexPropToPowers:first}.
Thus, the multiset that contains $n$ copies of $s$, and the multiset that contains $n$ copies of $t$ are a counterexample to the MPSP.
\end{proof}

\begin{proposition}
There exists a semiring that is cancellative, torsion-free, but does not have the multiset power sum property.
\end{proposition}
\begin{proof}
We take the so-called Trio semiring as an example: 
Let $\Semi$ be the semiring of all multilinear polynomials in $\bbN[x,y]$. Multiplication in $\Semi$ is defined such that $p \cdot_{\Semi} q = \ml(p \cdot q)$, where $\ml$ is the multilinearisation operator that removes the exponents $>1$ from every monomial.

To see that $\Semi$ does not have the MPSP, consider the sets $A = \{xy, y+xy\}, B = \{2xy, y\}$. These are not equal, but:
\begin{claim}
For every $k \in \bbN$, $\sum_{a \in A} a^k = \sum_{b \in B} b^k$.
\end{claim}
\begin{claimproof}
If $k= 0$, then both sides are equal to $2$.
For every $k \geq 1$, we have 
\begin{align*}
\sum_{a \in A} a^k &= (xy)^k +(y+xy)^k = xy+y+(2^{k}-1)xy = 2^kxy + y\\
&= (2xy)^k + y^k = \sum_{b \in B} b^k.
\end{align*}
\end{claimproof}
However, it is easy to check that $\Semi$ is cancellative because $\bbN[x,y]$ is, and the restriction to multilinear polynomials does not change the behaviour of addition. 
Similarly, $\Semi$ is torsion-free because this is again just a property of addition and this is also satisfied in $\bbN[x,y]$.
\end{proof}

As we prove in \cref{app:embeddability}, these properties nicely characterise the embeddability of $\Semi$ into more specific algebraic structures.

\begin{restatable}{proposition}{embeddability}
\label{lem:characterisationsOfEmbeddability}
\leanOne{EmbeddingCharacterisations}
Let $\Semi$ be a semiring. 
\begin{enumerate}[(1)]
\item\label{lem:characterisationsOfEmbeddability:first} $\Semi$ is cancellative if, and only if, it embeds into a ring.
\item\label{lem:characterisationsOfEmbeddability:second} $\Semi$ is cancellative and torsion-free if, and only if, it embeds into a $\bbQ$-algebra.
\item\label{lem:characterisationsOfEmbeddability:third} $\Semi$ has the multiset power sum property if, and only if, it embeds into a field of characteristic~$0$.
\end{enumerate}
\end{restatable}

\section{Translating between Logic and Homomorphism Counts }
\label{sec:dvorakStyleResults}
In the theory of homomorphism indistinguishability, it is by now well-known that homomorphism counts are definable in counting logic, and conversely, the evaluation of first-order formulas with counting quantifiers can be simulated with linear combinations of homomorphism counts from appropriate pattern graphs.
In both directions, the treedepth and treewidth, respectively, of the pattern graphs capture the quantifier rank and number of variables of the formula \cite{dvorak, Grohe20}. 
In this section, we generalise these results from the case of counting logic, whose distinguishing power is the same as that of $\FO$ with $\bbN$-semantics by \cref{lem:countingLogicEquivalentToNLogic}, to $\FO$ over arbitrary semirings~$\Semi$.

\begin{theorem}
\label{thm:mainResultDvorakSection}
\leanOne{LogicHomCountTranslation}
Let $\Semi$ be a semiring. 
\begin{enumerate}[(1)]
\item\label{thm:mainResultDvorakSection:first} For every pattern graph $F$, there exist \emph{primitive positive} sentences $\phi_F \in \posprimFO[\tw(F)+1]$, 
$\psi_F \in \posprimFO$ with $\qr(\psi_F) = \td(F)$, 
such that 
\[
\pi_G \llb \phi_F \rrb = \pi_G \llb \psi_F \rrb = \hom_{\Semi}(F,G)
\]
for every $\Semi$-graph $G$. 
\item\label{thm:mainResultDvorakSection:second} Let $k, q \in \bbN$, and $\phi \in {\exposFO}^{k+1}$ be a sentence of quantifier rank $q$. There exists a finite set $\mathcal{F}_{\phi}$ of pattern graphs of treewidth at most $k$ and treedepth at most $q$, along with coefficients $\alpha_F \in \bbN$ for each $F \in \mathcal{F}_{\phi}$ such that, for every $\Semi$-graph $G$,
\[
\sum_{F \in \Ff_\phi} \alpha_F * \hom_{\Semi}(F,G)= \pi_G \llb \phi \rrb. 
\]
\item\label{thm:mainResultDvorakSection:third} Assume that $\Semi$ is cancellative and let $\iota \colon \Semi \to \calR(\Semi)$ be the embedding of $\Semi$ into its Grothendieck ring, see \cref{lem:characterisationsOfEmbeddability}. Then \ref{thm:mainResultDvorakSection:second} is also true for $\phi \in \exFO^{k+1}$, that is, for $\phi$ that may also contain negated equality atoms. The coefficients $\alpha_F$ are then in $\bbZ$, and we have
\[
\sum_{F \in \Ff_\phi} \alpha_F * \iota(\hom_{\Semi}(F,G)) = \iota(\pi_G \llb \phi \rrb). 
\]
\item\label{thm:mainResultDvorakSection:fourth} Assume now that $\Semi$ is cancellative and torsion-free and let $\iota \colon \Semi \to \calA(\Semi)$ denote the embedding into its $\bbQ$-algebra from \cref{lem:characterisationsOfEmbeddability}. Let $k,q \in \bbN$ and let $\phi \in \FO^{k+1}$ be a sentence of quantifier rank $q$. Then for every $n \in \bbN$, there exists a finite set $\mathcal{F}_{\phi,n}$ of pattern graphs of treewidth at most $k$ and treedepth at most $q$, along with coefficients $\alpha_F \in \bbQ$ for each $F \in \mathcal{F}_{\phi,n}$, such that, for every $\Semi$-graph $G$ with $n$ vertices,
\[
\sum_{F \in \Ff_{\phi,n}} \alpha_F \cdot \iota(\hom_{\Semi}(F,G))= \iota(\pi_G \llb \phi \rrb). 
\]
\end{enumerate}
\end{theorem}

We prove \cref{thm:mainResultDvorakSection} in the remainder of this section. The first assertion follows with a standard method that computes $\hom_{\bbN}(F,G)$ along a tree decomposition or elimination tree of~$F$. This generalises directly to $\hom_{\Semi}(F,G)$ and can be carried out in $\posprimFO[\tw(F)+1]$ with $\Semi$-semantics. 
The main difference to the proofs of classical results arises in Item \ref{thm:mainResultDvorakSection:fourth} of the theorem, the translation from general $\FO$-sentences to $\Semi$-homomorphism counts. The problem that does not arise in the case of standard counting logic is having to deal with the large products corresponding to universal quantifiers.
For this, we import machinery developed in \cite{DawarPagSep25} that lets us express such large products as an operation on the pattern graphs that does not blow up the treewidth. This technique, and the handling of negated equalities are the only parts of the proof where we need the assumption that $\Semi$ is cancellative and torsion-free. 
Translating between homomorphism counts and existential positive sentences can actually be done in all semirings $\Semi$.

\subsection{Expressing $\Semi$-homomorphism Counts in Logic with Semiring Semantics}

For any fixed pattern $F$, the $\Semi$-homomorphism counts from $F$ can be expressed as a primitive positive FO-sentence that is evaluated in $\Semi$.
One can do this via different decompositions of $F$ -- here, we are interested in tree decompositions and elimination trees.

\begin{restatable}{lemma}{expressingHomCountsAsExistentialQuerys}
\label{lem:expressingHomCountsAsExistentialQuerys}
Let $\Semi$ be a semiring, let $F$ be a pattern graph and $k \coloneqq \tw(F)$. There is a primitive positive formula $\phi_F \in \posprimFO[k+1]$, such that, for every $\Semi$-graph $G$, $\pi_G\llb \phi_F \rrb = \hom_{\Semi}(F,G).$
\end{restatable}
The lemma is shown by computing $\hom_{\Semi}(F[\bar{a}],G[\bar{b}])$ inductively via a tree decomposition of $F[\bar{a}]$. This approach is essentially folklore, for a reference see for example the algorithm in \cite[Figure 4]{DiazST02}. The computation can naturally be expressed in semiring semantics using conjunctions and existential quantification, corresponding to binary products and big sums.
We provide an explicit proof in Appendix \ref{sec:appendixComputeHomCounts}.

\begin{restatable}{lemma}{expressingHomCountsAsExistentialQuerysTreedepth}
\label{lem:expressingHomCountsAsExistentialQuerysTD}
Let $\Semi$ be a semiring, let $F$ be a pattern graph and $q \coloneqq \td(F)$. There is a primitive positive formula $\phi_F \in \posprimFO$ of quantifier rank at most $q$, such that, for every $\Semi$-graph $G$, $\pi_G\llb \phi_F \rrb = \hom_{\Semi}(F,G).$
\end{restatable}

In this lemma, the $\Semi$-homomorphism count is computed inductively via an \emph{elimination tree} of $F$ that witnesses its treedepth. The computation appears explicitly in the literature for example in the proof of~\cite[Theorem 18]{KomarathPR23}.
Again we refer to Appendix \ref{sec:appendixComputeHomCounts} for the full proof. 

These two lemmas prove Assertion \ref{thm:mainResultDvorakSection:first} in \cref{thm:mainResultDvorakSection}.

\subsection{Translating Sentences into Linear Combinations of Patterns}

We proceed to show how to simulate the evaluation of sentences in different fragments of $\FO$ on $\Semi$-graphs via $\Semi$-homomorphism counts. Recall from Section \ref{sec:graphDecompositions} that $\calT^k_q$ denotes the class of graphs that admit a $k$-pebble forest cover of depth at most $q$ -- this is a subclass of all graphs that simultaneously have treewidth at most $k-1$ and treedepth at most $q$.

\begin{lemma}
\label{lem:expressingExistentialQuerysAsHomCounts}
Let $\Semi$ be a semiring. 
Let $k, q \in \bbN$, and $\phi \in \exposFO^{k}$ be a sentence of quantifier rank $q$. There exists a finite set $\mathcal{F}_{\phi} \subseteq \calT^{k}_q$ of pattern graphs, along with coefficients $\alpha_F \in \bbN$ for each $F \in \mathcal{F}_{\phi}$ such that, for every $\Semi$-graph $G$,
\[
\sum_{F \in \Ff_\phi} \alpha_F * \hom_{\Semi}(F,G)= \pi_G \llb \phi \rrb. 
\]
\end{lemma}
\begin{proof}
By induction on the structure of $\phi$, we define for every subformula $\psi(x_1, \dots, x_\ell)$ a finite set $\Ff_\psi$ of pattern graphs with $\ell$ labels $a_1, \dots, a_\ell$ each, and coefficients $\alpha_F \neq 0$ for each $F \in \Ff_{\psi}$, such that for every $\Semi$-graph $G$, and every $\bar{b} \in V(G)^\ell$,
\[
\sum_{F \in \Ff_\psi} \alpha_F \cdot \hom_{\Semi}(F[\bar{a}],G[\bar{b}]) = \pi_G\llb \psi(\bar{b}) \rrb . 
\]
Moreover, we will maintain the invariant that every pattern graph in $\calF_{\psi}$ is $(k,\qr(\psi))$-constructible, see Definition \ref{def:kqConstructionTree}. 
We go through all cases of the structural induction.
\begin{description}
\item[Base case $\psi = (x_i = x_j):$] Let $\Ff_{\psi} \coloneqq \{J[a_i,a_j]\}$ where $J_{i,j}$ is the graph consisting of one vertex that has both labels $a_i$ and $a_j$. Let $\alpha_{J_{i,j}} \coloneqq 1$.
Then $\hom_{\Semi}(J_{i,j}[a_i,a_j],G[b_i, b_j])= 0$ if $b_i \neq b_j$, and if $b_i = b_j$, then $\hom_{\Semi}(J_{i,j}[a_i,a_j],G[b_i, b_j])= \prod_{\emptyset} =1$, as desired.
\item[Base case $\psi(\bar{x}) = Ex_ix_j$:] Let $\Ff_{\psi} \coloneqq \{E_{i,j}\}$, where $E_{i,j}$ denotes the graph consisting of an edge whose endpoints are labelled with $a_i, a_j$, respectively. Let $\alpha_{E_{i,j}} \coloneqq 1$. Then $\hom_{\Semi}(F[a_i,a_j],G[b_i, b_j])= \pi_G \llb Eb_ib_j \rrb$, as desired.
\item[Inductive case $\psi = \psi_1 \lor \psi_2$:] For $i \in \{1,2\}$, let $\Ff_{i}$ denote the collection of patterns inductively constructed for $\psi_i$, and for $F \in \Ff_i$, let $\alpha_{F,i} \in \bbN$ denote its respective coefficient. 
Set $\Ff_{\psi} \coloneqq \Ff_{1} \cup \Ff_2$, and for each $F \in \Ff_{1} \cup \Ff_2$, let $\alpha_F \coloneqq \alpha_{F,1} + \alpha_{F,2}$.
By induction we know that 
for every assignment $\bar{b} \in V(G)$, every $i \in \{1,2\}$, 
$\sum_{F \in \Ff_i} \alpha_{F,i} \cdot \iota(\hom_{\Semi}(F[\bar{a}],G[\bar{b}])) = \iota(\pi_G \llb \psi_i(\bar{b}) \rrb).$
Therefore, 
\begin{align*}
\sum_{F \in \Ff_\psi} \alpha_{F} \cdot \hom_{\Semi}(F[\bar{a}],G[\bar{b}]) &= \sum_{F \in \Ff_\psi} (\alpha_{F,1}+\alpha_{F,2}) \cdot \hom_{\Semi}(F[\bar{a}],G[\bar{b}])\\
&= \sum_{F \in \Ff_1} \alpha_{F,1} \cdot \hom_{\Semi}(F[\bar{a}],G[\bar{b}]) + \sum_{F \in \Ff_2} \alpha_{F,2} \cdot \hom_{\Semi}(F[\bar{a}],G[\bar{b}])\\
&= \pi_G \llb \psi_1(\bar{b}) \rrb + \pi_G \llb \psi_2(\bar{b}) \rrb \\
&= \pi_G \llb \psi_1(\bar{b}) \rrb + \pi_G \llb \psi_2(\bar{b}) \rrb \\
&= \pi_G \llb \psi_1(\bar{b}) \lor \psi_2(\bar{b}) \rrb. 
\end{align*}
\item[Inductive case $\psi = \psi_1 \land \psi_2$:] Let $\Ff_{\psi} \coloneqq \{ F_1[\bar{a}] \cdot F_2[\bar{a}] \mid F_1[\bar{a}]  \in \Ff_1, F_2[\bar{a}]  \in \Ff_2  \}$. For each $F[\bar{a}] = F_1[\bar{a}]\cdot F_2[\bar{a}] \in \Ff_{\phi}$, we set the coefficient $\alpha_F \coloneqq \alpha_{F_1,1} \cdot \alpha_{F_2,2}$. Then, applying \cref{lem:graphProducts}, we have for every assignment $\bar{b} \in V(G)^{\ell}$,
\begin{align*}
\sum_{F \in \Ff_\psi} \alpha_{F} \cdot \hom_{\Semi}(F[\bar{a}],G[\bar{b}]) &= 
\sum_{F_1 \in \Ff_2} \sum_{F_2 \in \Ff_2} \alpha_{F_1,1} \alpha_{F_2,2} \cdot \hom_{\Semi}(F_1[\bar{a}],G[\bar{b}]) \cdot  \hom_{\Semi}(F_2[\bar{a}],G[\bar{b}])\\
&= \Big(\sum_{F \in \Ff_1} \alpha_{F,1}\cdot \hom_{\Semi}(F[\bar{a}],G[\bar{b}])\Big) \cdot \Big(\sum_{F \in \Ff_2} \alpha_{F,2}\cdot \hom_{\Semi}(F[\bar{a}],G[\bar{b}])\Big)\\
&=  \pi_G \llb \psi_1(\bar{b}) \rrb \cdot \pi_G \llb \psi_2(\bar{b}) \rrb = \pi_G \llb \psi_1(\bar{b}) \land \psi_2(\bar{b}) \rrb.
\end{align*}
\item[Inductive case $\psi = \exists x_{\ell+1} \psi'(x_1, \dots, x_{\ell+1})$:] Let $\Ff_{\psi} \coloneqq \{ F[\bar a] \mid F[\bar a  a_{\ell+1}] \in \Ff_{\psi'}\}$. For each $F[\bar a] \in \Ff_{\psi}$, let $\alpha_F$ be equal to the coefficient of $F[\bar a a_{\ell+1}] \in \Ff_{\psi'}$ in the linear combination that we get by induction for $\psi'$.  
Then for every $\bar{b} \in V(G)^\ell$, we have:
\begin{align*}
\sum_{F \in \Ff_{\psi}} \alpha_F \cdot \hom_{\Semi}(F[\bar{a}],G[\bar{b}]) &= \sum_{F \in \Ff_{\psi'}} \sum_{b_{\ell+1} \in V(G)} \alpha_F \cdot \hom_{\Semi}(F[\bar{a}a_{\ell+1}],G[\bar{b}b_{\ell+1}])\\
&= \sum_{b_{\ell+1} \in V(G)} \sum_{F \in \Ff_{\psi'}} \alpha_F \cdot \hom_{\Semi}(F[\bar{a}a_{\ell+1}],G[\bar{b}b_{\ell+1}])\\
&=\pi_G \llb \exists x_{\ell+1}\psi'(\bar{b}, x_{\ell+1}) \rrb.
\end{align*}
\end{description}
Since $\phi$ is assumed to be existential positive, no other cases need to be considered in the induction. 
It is not hard to check that all the above induction steps preserve the invariant that every labelled pattern graph in $\calF_{\psi}$ is $(k, \qr(\psi))$-constructible: In the base cases, the pattern graphs are fully labelled. In the inductive cases, the patterns are either not changed (if $\psi = \psi_1 \lor \psi_2$), products of patterns are taken (if $\psi = \psi_1 \land \psi_2$), or a label is eliminated (if $\psi$ begins with an existential quantifier). The latter two cases correspond to product and elimination nodes in $k$-construction trees of the patterns that are being created inductively. In the end, the elimination depth of the resulting trees for the patterns in $\calF_{\phi}$ is at most $\qr(\phi)$. Thus, $\calF_{\phi} \subseteq \calT^k_q$. 
\end{proof}

Assertion \ref{thm:mainResultDvorakSection:second} of \cref{thm:mainResultDvorakSection} is an immediate consequence of \cref{lem:expressingExistentialQuerysAsHomCounts} and the fact that all graphs in $\calT^k_q$ have treewidth at most $k-1$ and treedepth at most $q$.

\paragraph*{Translating disequality atoms}

If $\Semi$ is additionally cancellative, then \cref{lem:expressingExistentialQuerysAsHomCounts} extends to sentences that may involve disequality atoms.
 
\begin{lemma}
\label{lem:expressingExistentialQuerysAsHomCountsDisequality}
Let $\Semi$ be a cancellative semiring and $\iota \colon \Semi \to \calR(\Semi)$ be the embedding into its Grothendieck ring from \cref{lem:characterisationsOfEmbeddability}.
Let $k, q \in \bbN$, and $\phi \in \exFO^{k}_q$. There exists a finite set $\mathcal{F}_{\phi} \subseteq \calT^{k}_q$ of pattern graphs, along with coefficients $\alpha_F \in \bbZ$ for each $F \in \mathcal{F}_{\phi}$, such that, for every $\Semi$-graph $G$,
\[
\sum_{F \in \Ff_\phi} \alpha_F * \iota(\hom_{\Semi}(F,G)) = \iota(\pi_G \llb \phi \rrb). 
\]
\end{lemma}
\begin{proof}
The proof is conducted by the same induction as the proof of \cref{lem:expressingExistentialQuerysAsHomCounts}, except that we have the following additional base case:
\begin{description}
\item[Base case $\psi = (x_i \neq x_j):$] Let $\Ff_{\psi} \coloneqq \{J[a_i,a_j], J_{\neq}[a_i,a_j] \}$ where $J[a_i,a_j]$ is the graph consisting of one vertex that has both labels $a_i$ and $a_j$, and $J_{\neq}[a_i,a_j]$ is the edgeless graph with two distinct vertices, one labelled $a_i$, the other $a_j$. Let $\alpha_{J} \coloneqq -1$, $\alpha_{J_{\neq}} \coloneqq 1$.
Then 
\begin{align*}
(-1) &* \iota(\hom_{\Semi}(J[a_i,a_j],G[b_i, b_j])) + \iota(\hom_{\Semi}(J_{\neq}[a_i,a_j],G[b_i, b_j]))\\
&= (-1) * \iota(\hom_{\Semi}(J[a_i,a_j],G[b_i, b_j])) +  1,
\end{align*}
which evaluates to $1$ if $b_i \neq b_j$, and to $0$ otherwise.
\end{description}
\end{proof}

This proves Assertion \ref{thm:mainResultDvorakSection:third} of \cref{thm:mainResultDvorakSection}.

\paragraph*{Translating Universal Quantifiers}

It remains to prove Assertion \ref{thm:mainResultDvorakSection:fourth}, which amounts to adding universal quantifiers to the inductive proof of \cref{lem:expressingExistentialQuerysAsHomCounts}. 
For this, we will use the following lemma. It is based on the proof of \cite[Theorem 4.13]{DawarPagSep25}. 

\begin{restatable}{lemma}{productLemmaTreewidth}
\label{lem:productLemmaTreewidth}
  Let $\Semi$ be a cancellative torsion-free semiring and let $\iota \colon \Semi \to A(\Semi)$ be the embedding into a $\bbQ$-algebra from \cref{lem:characterisationsOfEmbeddability}. Fix $\ell,k,q,n \in \bbN$. Let $\calF \subseteq \calT^k_q$ be a finite set of pattern graphs with labels $a_1, \dots, a_{\ell+1}$, and associated coefficients $\alpha_F \in \bbQ$ for each $F \in \calF$. Then there exists a finite set $\calF' \subseteq \calT^k_{q+1}$ of $\ell$-labelled pattern graphs, along with coefficients $\alpha'_{F} \in \bbQ$, for each $F \in \calF'$, such that, for every $\Semi$-graph $G$ with $|V(G)| = n$, 
    \[
   \prod_{b_{\ell+1} \in V(G)} \Big(\sum_{F \in \calF} \alpha_{F} \cdot \iota(\hom_{\Semi}(F[\bar{a}a_{\ell+1}], G[\bar{b}b_{\ell+1}])) \Big) = \sum_{F \in \calF'} \alpha'_{F} \cdot \iota(\hom_{\Semi}(F[\bar{a}], G[\bar{b}])).
    \]
\end{restatable} 
Since the proof of this lemma requires introducing some additional context on Möbius inversion over lattices, we defer it to Appendix \ref{sec:appendixMöbius}.

With this technical lemma, we can finally extend \cref{lem:expressingExistentialQuerysAsHomCounts} to full $\FO^k$, provided that $\Semi$ is cancellative and torsion-free. Now we additionally have to restrict the lemma to target $\Semi$-graphs of a fixed size~$n$.

\begin{lemma}
\label{lem:expressingGeneralQuerysAsHomCounts}
Let $\Semi$ be a cancellative and torsion-free semiring and $\iota \colon \Semi \to \calA(\Semi)$ be the embedding into a $\bbQ$-algebra from \cref{lem:characterisationsOfEmbeddability}.
Fix $k, q, n \in \bbN$. Let $\phi \in \FO^{k}_q$. There exists a finite set $\mathcal{F}_{\phi} \subseteq \calT^{k}_q$ of pattern graphs, along with coefficients $\alpha_F \in \bbQ$ for each $F \in \mathcal{F}_{\phi}$, such that, for every $n$-vertex $\Semi$-graph $G$, we have
\[
\sum_{F \in \Ff_\phi} \alpha_F \cdot \iota(\hom_{\Semi}(F,G)) = \iota(\pi_G \llb \phi \rrb). 
\]
\end{lemma}
\begin{proof}
The proofs of \cref{lem:expressingExistentialQuerysAsHomCounts} and \cref{lem:expressingExistentialQuerysAsHomCountsDisequality} cover nearly all cases of the induction over the structure of $\phi$. It remains to deal with universal quantifiers.
\begin{description}
\item[Inductive case $\psi = \forall x_{\ell+1} \psi'(x_1, \dots, x_{\ell+1})$]: Apply \cref{lem:productLemmaTreewidth} for our fixed $n \in \bbN$ to the set of patterns $\calF \coloneqq \calF_{\psi'} \subseteq \Tt^k_{\qr(\psi')}$, and to their respective coefficients $\alpha_F \in \bbQ$ that we get from the induction hypothesis. The lemma yields a finite set of patterns $\calF' \subseteq \Tt^k_{\qr(\psi')+1}  = \Tt^k_{\qr(\psi)}$ and associated coefficients $\alpha'_F \in \bbQ$. Let $\calF_{\psi} \coloneqq \calF'$, and let the $\alpha'_F$ be their coefficients in the linear combination that expresses $\psi$.
By \cref{lem:productLemmaTreewidth}, for every $\bar{b} \in V(G)^\ell$, we have:
\begin{align*}
\sum_{F \in \Ff_{\psi}} \alpha'_F \cdot \iota(\hom_{\Semi}(F[\bar{a}],G[\bar{b}])) &= \prod_{b_{\ell+1} \in V(G)} \sum_{F \in \Ff_{\psi'}} \alpha_F \cdot \iota(\hom_{\Semi}(F[\bar{a}a_{\ell+1}],G[\bar{b}b_{\ell+1}]))\\
&=  \prod_{b_{\ell+1} \in V(G)} \iota(\pi_G \llb \psi'(\bar{b}, b_{\ell+1}) \rrb)\\
&=\iota(\pi_G \llb \forall x_{\ell+1}\psi'(\bar{b}, x_{\ell+1}) \rrb). \qedhere
\end{align*}
\end{description}
\end{proof}

This completes the proof of \cref{thm:mainResultDvorakSection}.

\subsection{Torsion-freeness and Cancellativity are Necessary}

\cref{thm:mainResultDvorakSection} establishes that $\Semi$ being cancellative and torsion-free is sufficient for the translation of logical sentences to linear combinations of homomorphism counts. Now we proceed to show that these properties are also necessary.

\begin{theorem}
    \label{thm:counterexample-Dvorak-no-unique-inverses}
    \leanOne{TorsionFreenessNecessary} 
    Let $\Semi$ be a semiring. If the relations $\equiv^\Semi_{\tw 1}$ and $\equiv_{\FO^2}^\Semi$ coincide, or if $\equiv^\Semi_{\td 2}$ and $\equiv_{\FO_2}^\Semi$ coincide, then $\Semi$ is torsion-free.
\end{theorem} 

\begin{proof}
    We prove the contraposition. So let $s\neq t \in \Semi$ and $n >1 $ be such that $n*s = n*t$. First consider the semiring $\mathbb{Z}_n [\{x\}]$ of polynomials over $\{x\}$ where we take all coefficients modulo $n$. We construct a $\mathbb{Z}_n [\{x\}]$-graph $G$ as follows. Let $C_{n}[v]$ be a clique of size $n$ (with loops), including a distinguished vertex $v$, in which every loop is annotated with $x$ and all remaining edges are labelled~$1$.
    Now $G$ arises from the gluing product of $n+1$ copies of $C_{n}[v]$, all of which carry the same label $v$ (see \cref{fig:torsion-counterexample}), by relabelling the resulting multiedge at $v$ with a single self-loop labelled~$x$.

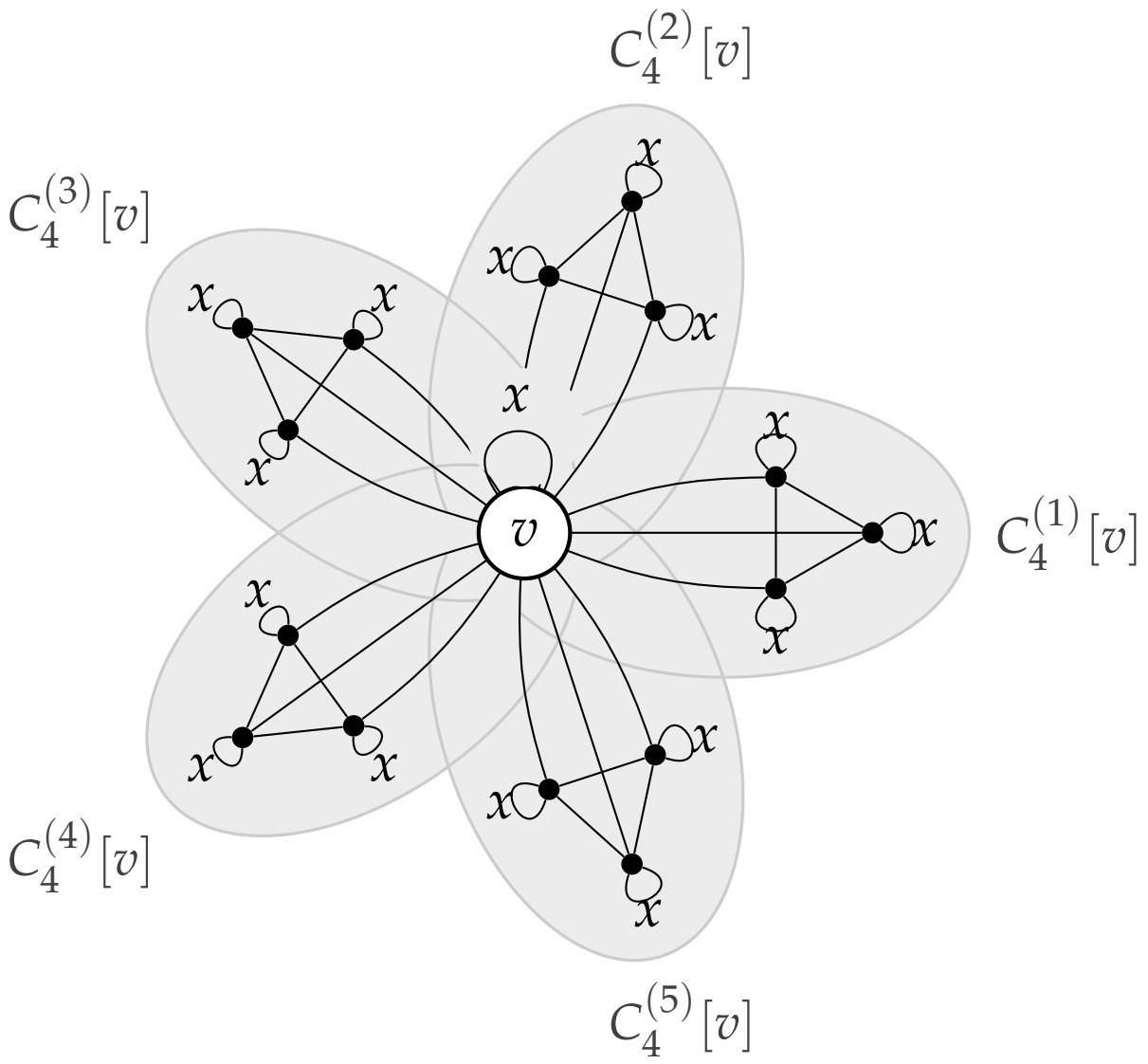
\begin{figure}[t]
  \centering
  \begin{tikzpicture}[
    scale=0.9,
    vert/.style={circle,fill,inner sep=1.5pt},
    every path/.append style={line cap=round, line join=round},
    petal/.style={fill=gray!15},
    petal outline/.style={draw=gray!40, line width=0.6pt},
    petal label/.style={text=gray!50!black, font=\small}
]

\node[circle, draw, fill=white, line width=0.8pt] (v) at (0,0) {$v$};
\foreach \i in {0,...,4} {
    \begin{scope}[shift={(72*\i:2.2)}, rotate=72*\i]

        \node[vert] (A\i) at (0:0.5) {};
        \node[vert] (B\i) at (120:0.5) {};
        \node[vert] (C\i) at (240:0.5) {};

        \draw (A\i) -- (B\i) -- (C\i) -- (A\i);

        \draw (v) -- (A\i);
        \draw (v) edge[bend left=10] (B\i);
        \draw (v) edge[bend right=10] (C\i);

        \draw (A\i) edge[loop, in=-45, out=45, looseness=10] node {}(A\i);
        \draw (B\i) edge[loop, in=45, out=135, looseness=10]  node {} (B\i);
        \draw (C\i) edge[loop, in=-135, out=-45, looseness=10] node {} (C\i);

        \node at ($(A\i)+(4mm,0mm)$) {$x$};
        \node at ($(B\i)+(0mm,4mm)$) {$x$};
        \node at ($(C\i)+(0mm,-4mm)$) {$x$};

    \end{scope}
}

\begin{scope}[on background layer]
    \foreach \i in {0,...,4} {
        \fill[petal, rotate=72*\i] (1.55,0) ellipse [x radius=1.9, y radius=1.12];
    }
    \foreach \i in {0,...,4} {
        \draw[petal outline, rotate=72*\i] (1.55,0) ellipse [x radius=1.9, y radius=1.12];
    }
    \fill[petal] (0,0) circle [radius=0.62];
\end{scope}
\foreach \i in {0,...,4} {
    \pgfmathtruncatemacro{\j}{\i+1}
    \node[petal label, anchor=72*\i+180] at (72*\i:3.5) {$C_4^{(\j)}[v]$};
}

\node[ellipse, yscale=0.8mm, xscale=0.8mm, fill=gray!15, anchor=south] at ($(v.north)+(0mm,-0.3mm)$) {};
\draw (v) edge[loop, in=65, out=125, looseness=5] node[above] {$x$} (v);

\end{tikzpicture}
  \caption{Construction of the graph $G$ in the proof of \cref{thm:counterexample-Dvorak-no-unique-inverses} for the case $n=4$. Annotations equal to~$1$ are omitted.}
  \label{fig:torsion-counterexample}
\end{figure}

    \begin{claim} \label{claim:same-labelled-counts}
        For all labelled trees $F[r]$ (without loops) and all $w,w' \in V(G)$ it holds that 
        \[
               \hom_{\mathbb{Z}_n [\{x\}]} (F[r], G[w]) = \hom_{\mathbb{Z}_n [\{x\}]} (F[r], G[w']). 
        \]
    \end{claim}

    \begin{claimproof}
        We proceed by induction on the depth of $F[r]$. Let $w,w' \in V(G)$. If $F[r]$ only consists of a single vertex $r$, then $\hom_{\mathbb{Z}_n [\{x\}]} (F[r], G[w]) = 1 = \hom_{\mathbb{Z}_n [\{x\}]} (F[r], G[w'])$. 
        Note that, in $\mathbb{Z}_n [\{x\}]$, for any $v \neq w$ and any $m \in \Nat_{>0}$, we have
        \begin{align*}
            \sum_{u \in V(G)} \pi_G (v, u)^m = x^m+(n+1)(n-1) &=x^m-1 \\
            &= x^m + (n-1) = \sum_{u \in V(G)} \pi_G (w, u)^m. \tag{$\star$}\label{eq:star}
        \end{align*}
        Note that by transitivity of $=$, $(\star)$ also entails that $\sum_{u \in V(G)} \pi_G (w, u)^m = \sum_{u \in V(G)} \pi_G (w', u)^m$ for any $w,w' \in V(G) \setminus \{v\}$.
        Let $v_1, \dots, v_k$ be the children of $r$ in $F$, $F_1, \dots F_k$ be the subtrees rooted at $v_1, \dots, v_k$, and let further $m_1, \dots, m_k$ be the multiplicities of the edges connecting $r$ with the subtrees $F_1, \dots F_k$.
        Because $F$ is a tree, we have 
        \begin{align*}
            \hom_{\mathbb{Z}_n [\{x\}]} (F[r], G[w]) &= \prod_{i \in [k]} \sum_{u \in V(G)} \pi_G (w, u)^{m_i} \cdot \hom_{\mathbb{Z}_n [\{x\}]} (F_i[v_i], G[u]) \\
            &\overset{\text{(IH)}}= \prod_{i \in [k]} \hom_{\mathbb{Z}_n [\{x\}]} (F_i[v_i], G[w]) \cdot \sum_{u \in V(G)} \pi_G (w, u)^{m_i} \\
            &\overset{\eqref{eq:star}}= \prod_{i \in [k]} \hom_{\mathbb{Z}_n [\{x\}]} (F_i[v_i], G[w]) \cdot \sum_{u \in V(G)} \pi_G (w', u)^{m_i} \\
            &\overset{\text{(IH)}}= \prod_{i \in [k]} \sum_{u \in V(G)} \hom_{\mathbb{Z}_n [\{x\}]} (F_i[v_i], G[u]) \cdot \pi_G (w', u)^{m_i} \\
            &= \hom_{\mathbb{Z}_n [\{x\}]} (F[r], G[w']).
        \end{align*}
    \end{claimproof}
    By \cref{claim:same-labelled-counts}, for every tree $F$ (again, without loops) and $r\in V(F)$ we have
    \begin{align*}
        \hom_{\mathbb{Z}_n [\{x\}]} (F, G) &= \sum_{w \in V(G)} \hom_{\mathbb{Z}_n [\{x\}]} (F[r], G[w]) \\
        &= \underbrace{((n+1)(n-1)+1)}_{|V(G)|} \cdot \hom_{\mathbb{Z}_n [\{x\}]} (F[r], G[v]) = 0.
    \end{align*}
    Now let $F$ be a tree that contains $\ell$ loops and let $F'$ be a tree without loops that coincides with $F$ otherwise. Then we have
    $
        \hom_{\mathbb{Z}_n [\{x\}]} (F,G) = x^\ell \cdot \hom_{\mathbb{Z}_n [\{x\}]} (F',G)
    $
    because every vertex in $G$ has an $x$-loop. So there is a one-to-one correspondence between homomorphisms from $F$ and from $F'$ and their evaluation will only differ in the additional factor of $x^\ell$ caused by the loops in $F$. Hence, $\hom_{\mathbb{Z}_n [\{x\}]} (F, G) = 0$ holds in fact for all trees $F$, also for those that do contain loops. 
    
    This is what we want to use to construct $\Semi$-graphs that cannot be distinguished by an $\Semi$-homomorphism count from a tree (in particular, from any connected graph of treewidth~$1$ or treedepth~$2$), but which can be separated using an $\FO$-sentence of quantifier rank $2$ containing $2$ variables.
    To this end, view $G$ not as a $\mathbb{Z}_n [\{x\}]$-graph, but as a $\Nat [\{x\}]$-graph. Because homomorphism counts commute with semiring homomorphisms, for any tree $F$, $\hom_{\Nat[\{x\}]} (F, G)$ must be in the kernel of the unique homomorphism $h \colon \Nat [\{x\}] \to \mathbb{Z}_n [\{x\}]$ mapping $x$ onto $x$. In other words, $\hom_{\Nat[\{x\}]} (F, G)$ is a polynomial in which every coefficient is a multiple of~$n$.
    Together with the assumption that $n*s=n*t$ and \cref{lem:TorsionAndCancCounterexPropToPowers} \ref{lem:TorsionAndCancCounterexPropToPowers:first}, this implies for the semiring homomorphisms $h_s, h_t \colon \Nat [\{x\}] \to \Semi$ where we put $h_s (x) = s$ and $h_t(x) =t$ that also $h_s (\hom_{\Nat[\{x\}]} (F, G))=h_t(\hom_{\Nat[\{x\}]} (F, G))$.
    Again, because semiring homomorphisms commute with homomorphism counts, for the
    $\Semi$-graphs $G_s \coloneqq h_s(G), G_t \coloneqq h_t(G)$ (i.e. the $\Semi$-graphs that arise from $G$ by substituting $x$ with $s$ and $t$, respectively), this yields
    \[
        \hom_\Semi (F, G_s) = h_s (\hom_{\Nat[\{x\}]} (F, G)) = h_t (\hom_{\Nat[\{x\}]} (F, G)) = \hom_\Semi (F, G_t),
    \]
    which means that $G_s$ and $G_t$ are not separable by a homomorphism count from a tree. However, we can separate $G_s$ from $G_t$ in $\FO^2_2$. In both $G_s$ and $G_t$ there is exactly one vertex (the centre node $v$) which is adjacent to all vertices in $G_s$ and $G_t$, respectively. It has exactly one incident edge labelled $s$/$t$, while all other edges have a $1$-annotation. Hence,
    \[
        \pi_{G_s} \llb \exists x \forall y Exy \rrb = s \neq t = \pi_{G_t} \llb \exists x \forall y Exy \rrb,
    \]
    which means that $\equiv^\Semi_{\tw 1}$ is strictly coarser than $\equiv_{\FO^2}^\Semi$, and $\equiv^\Semi_{\td 2}$ is strictly coarser than $\equiv_{\FO_2}^\Semi$.
 \end{proof}

In a similar way, we establish the necessity of cancellativity for the distinguishing power of $\FO$-equivalence to be captured by $\Semi$-homomorphism counts.

 \begin{theorem}
 \label{thm:cancellativityCounterexample}
 \leanOne{CancellativityNecessary}
    Let $\Semi$ be a semiring. If the relations $\equiv^\Semi_{\tw 1}$ and $\equiv_{\FO^2}^\Semi$ coincide, or if $\equiv^\Semi_{\td 2}$ and $\equiv_{\FO_2}^\Semi$ coincide, then $\Semi$ has to be cancellative.
\end{theorem}

\begin{proof}
    Towards a contradiction, suppose that either of the relations above coincide in a semiring $\Semi$ where cancellativity is violated. Let $s \neq t,u \in \Semi$ be such that $s+u=t+u$.
    Let $G$ and $H$ be $\Semi$-graphs as shown below.
\begin{center}    
\begin{tikzpicture}[
    vertex/.style={circle, draw, minimum size=7mm, inner sep=0pt},
    every loop/.style={min distance=9mm, looseness=6, out=125, in=55},
    weight/.style={font=\small}
  ]
  \begin{scope}
    \node[vertex] (g0) at (0,0)   {$w_0$};
    \node[vertex] (g1) at (2.6,0) {$w_1$};
    \path (g0) edge[loop] node[weight, above] {$t+u$} (g0);
    \path (g1) edge[loop] node[weight, above] {$t+u$} (g1);
    \draw (g0) -- node[weight, above] {$s$} (g1);
    \node at (1.3,-1.1) {$G$};
  \end{scope}
 
  \begin{scope}[xshift=5.2cm]
    \node[vertex] (h0) at (0,0)   {$w_0$};
    \node[vertex] (h1) at (2.6,0) {$w_1$};
    \path (h0) edge[loop] node[weight, above] {$t+u$} (h0);
    \path (h1) edge[loop] node[weight, above] {$t+u$} (h1);
    \draw (h0) -- node[weight, above] {$t$} (h1);
    \node at (1.3,-1.1) {$H$};
  \end{scope}
\end{tikzpicture}
\end{center}

    By \cref{thm:counterexample-Dvorak-no-unique-inverses}, we already know that $\Semi$ is torsion-free, which means that $s+s\neq t+t$.
    Hence, we can separate $G$ from $H$ using the sentence $\exists x \exists y (x \neq y \wedge Exy)$, which evaluates to $s+s$ in $G$ and to $t+t$ in $H$. 
    In order to argue that $G$ and $H$ can neither be distinguished by an $\Semi$-homomorphism count from a pattern of treewidth $1$ nor from a pattern of treedepth at most $2$ and infer the desired contradiction, we show that $G$ and $H$ agree in all $\Semi$-homomorphism counts from trees (possibly containing loops and multiedges).

    \begin{claim} \label{claim:tree-indist}
        For every $m$, every tree $F[r]$ with a labelled root of depth at most $m$, and every $i \in \{0,1\}$, we have $\hom_\Semi (F[r], G[w_i]) = \hom_\Semi (F[r], H[w_i])$.
    \end{claim}

    \begin{claimproof}
        Let $r \in V(F)$ and $i \in \{0,1\}$. Further, let $\ell \in \bbN$ denote the multiplicity of the possible self-loop at $r$ in $F$, where $\ell = 0$ if there is no such loop.
        If $F[r]$ consists just of the single node $r$, we have $\hom_\Semi (F[r], G[b]) = (t+u)^\ell = \hom_\Semi (F[r], H[b])$ for every $b \in \{w_0, w_1\}$.
        So consider $F[r]$ of depth $m+1$. Let $v_1, \dots, v_n \in V(F)$ be the direct successors of $r$ in $F$, $m_1, \dots, m_n$ the multiplicities of the edges connecting $r$ with $v_1, \dots, v_n$, and $F_1, \dots, F_n$ be the subtrees of $F$ rooted at $v_1, \dots, v_n$. 
        Because $F$ is a tree,
        \begin{align*}
            \hom_\Semi (F[r], G [w_i] ) = (t+u)^\ell \cdot \prod_{j \in [n]}  \Big( & (t+u)^{m_j} \cdot \hom_\Semi (F_j[v_j], G [w_i]) 
            &  \\ & +  s^{m_j} \cdot \hom_\Semi (F_j[v_j], G [w_{1-i}])\Big).
        \end{align*}
        For $j \in [n]$ we must have $\hom_\Semi (F_j[v_j], G [w_0]) = \hom_\Semi (F_j[v_j], G [w_1])$ because there is an automorphism (respecting all edge weights) on $G$ that swaps $w_0$ and $w_1$. Hence, the above reduces to
        \begin{alignat*}{2}
            \hom_\Semi (F[r], G [w_i] ) &=\;\;\, && (t+u)^\ell \cdot \prod_{j \in [n]} \Bigl((t+u)^{m_j} + s^{m_j})) \cdot \hom_\Semi (F_j[v_j], G [w_i]\Bigr)   \\
            &\overset{\mathclap{\substack{\text{Lem. } \\\ref{lem:TorsionAndCancCounterexPropToPowers}\text{(2)}}}}=&& (t+u)^\ell \cdot \prod_{j \in [n]} \Bigl( (t+u)^{m_j} + t^{m_j})) \cdot \hom_\Semi (F_j[v_j], G [w_i])   \\
            &\overset{\mathclap{(\text{IH})}}=&& (t+u)^\ell \cdot  \prod_{j \in [n]} \Bigl( (t+u)^{m_j} + t^{m_j})) \cdot \hom_\Semi (F_j[v_j], H [w_i] \Bigr) \\
            &\overset{\mathclap{(*)}}=&& \hom_\Semi (F[r], H [w_i]),
        \end{alignat*}
        where for $(*)$, apply just the same argument from before to $H$ rather than to $G$.
    \end{claimproof}
    Because every (unlabelled) $\Semi$-homomorphism count can be written as a sum over all labelled $\Semi$-homomorphism counts, \cref{claim:tree-indist} implies that $G$ and $H$ cannot be $\Semi$-homomorphism distinguished by a pattern graph that is a tree. This contradicts our assumptions, so cancellativity cannot be violated in $\Semi$.
\end{proof}

Our results up to this point suffice to establish Items \ref{thm:main1Informal:first} - \ref{thm:main1Informal:third} in \cref{thm:main1Informal} from the introduction. The translations between homomorphism counts and logical sentences given in \cref{thm:mainResultDvorakSection} prove \cref{thm:main1Informal} \ref{thm:main1Informal:first} and one direction of \cref{thm:main1Informal} \ref{thm:main1Informal:second} - \ref{thm:main1Informal:third}. Theorems \ref{thm:counterexample-Dvorak-no-unique-inverses} and \ref{thm:cancellativityCounterexample} show that $\Semi$ being cancellative and torsion-free is not only sufficient, but necessary in \cref{thm:main1Informal} \ref{thm:main1Informal:second} - \ref{thm:main1Informal:third}. We provide the full proof of \cref{thm:main1Informal} at the end of the next section.

\section{Lovász' Theorem: When Is Homomorphism Indistinguishability the Same as Isomorphism?}

We now move away from logic and consider a question that is purely about the graph distinguishing power of homomorphism counts. 
The study of homomorphism counts originates in a seminal result of Lovász, who showed that two graphs are isomorphic if, and only if, they admit the same number of homomorphisms from every graph \cite{lovasz}.
Notably, Lovász' theorem, though proved much earlier, can also be derived from \Dvorak{}'s theorem \cite{dvorak} (or, in the same way, from Grohe's theorem \cite{Grohe20}): Any pair of non-isomorphic graphs can be separated by a formula of counting logic (in fact, even by a first-order formula), which can then be turned into a distinguishing pattern graph.
In semiring semantics, this is different. As studied in \cite{GraedelMrk21}, there are semirings $\Semi$ such that FO-equivalence with respect to $\Semi$-semantics is strictly coarser than isomorphism. 
Hence, even for semirings for which homomorphism indistinguishability is captured in terms of $\FO$-equivalence, it is a non-trivial question if Lovász' theorem generalises to $\Semi$-graphs in the same way.
As claimed in \cref{thm:main1Informal} \ref{thm:main1Informal:fourth}, we show that these semirings are precisely characterised by the \emph{multiset power sum property} (\cref{def:MPP}), or equivalently, embeddability in a field of characteristic $0$.
This is a strictly stronger assumption than in the previous section, so there do indeed exist semirings to which \Dvorak{}'s and Grohe's theorems generalise but Lovász' does not.
While necessity (\cref{lem:LovaszRequiresDistinguishing}) is readily established, the proof of sufficiency (\cref{thm:mainLovaszSection}) proceeds by extending the approach of encoding semiring annotations in a number system, originally used in \cite{GraedelMrk21} to show that, over the natural numbers, FO-equivalence does coincide with isomorphism.
\begin{proposition}
\label{lem:LovaszRequiresDistinguishing}
If $\equiv^{\Semi}$ coincides with isomorphism on the class of all $\Semi$-graphs, then $\Semi$ has the multiset power sum property.
\end{proposition}
\begin{proof}
Suppose $\Semi$ does not have the multiset power sum property. Let $A,B \subseteq \Semi$ be two distinct multisets that are a counterexample for the property.
Let $G_A, G_B$ be two $\Semi$-graphs, with $|A|$ and $|B|$ many vertices, respectively. Without loss of generality, we may assume that $A$ and $B$ are non-empty; otherwise, we add a~$0$ to both multisets, which keeps them distinct and still violates the multiset power sum property (recall $0^0=1$).
In $G_A$, the loops are labelled with the elements of $A$, one for each loop, and in $G_B$ the loops are labelled with the elements of $B$.
Then for every connected pattern graph $F$, we have, for $k \coloneqq |E(F)|$:
\[
\hom_{\Semi}(F,G_A) = \sum_{a \in A} a^k \stackrel{(\star)}{=} \sum_{b \in B} b^k = \hom_{\Semi}(F,G_B),
\]
where $(\star)$ is due to the fact that $A,B$ witness the failure of the multiset power sum property in $\Semi$.
By \cref{lem:connectedPatternsSuffice}, the relation $\equiv^{\Semi}$ does not change when only $\Semi$-homomorphism counts from connected patterns are considered. Hence, $G_A \equiv^{\Semi} G_B$, but $G_A \not\cong G_B$ because $A \neq B$ as multisets.
\end{proof}

Note that \cref{lem:LovaszRequiresDistinguishing} in particular shows that \Lovasz{}' theorem fails for the Boolean semiring; this is the well-known fact that homomorphic equivalence is strictly coarser than isomorphism. 
On the other hand, the multiset power sum property implies both cancellativity and torsion-freeness, so in order to finally prove that \Lovasz{}' theorem generalises to all semirings with the multiset power sum property, we can exploit the correspondence between homomorphism indistinguishability and $\FO$-equivalence we have established in~\cref{thm:mainResultDvorakSection}: For a pair of non-isomorphic $\Semi$-graphs, it suffices to prove the existence of a separating formula rather than a distinguishing pattern graph.

\begin{theorem}
\label{thm:mainLovaszSection}
\leanOne{LovaszTheorem}
Let $\Semi$ be a semiring.
Then $\equiv^{\Semi}$ coincides with isomorphism on the class of all $\Semi$-graphs if, and only if, $\Semi$ has the multiset power sum property. 
\end{theorem}
\begin{proof}
\cref{lem:LovaszRequiresDistinguishing} shows that the multiset power sum property is necessary in order to have $\equiv^{\Semi}$ coincide with isomorphism. 
We now prove the other direction. Assume that $\Semi$ has the multiset power sum property. Let $G$ and $H$ be two $\Semi$-graphs such that $\hom_\Semi(F,G)= \hom_\Semi(F,H)$ for all pattern graphs $F$. 
We can assume that $G$ and $H$ are of the same order $n$; otherwise, the $\Semi$-homomorphism count from the single-vertex graph would already distinguish them.
We need to show that $G \cong H$.
Observe that $\Semi$ is cancellative and torsion-free by \cref{lem:distinguishingImpliesCancellativityAndUnqiueInverses}, and hence, \cref{thm:mainResultDvorakSection} \ref{thm:mainResultDvorakSection:fourth} holds. That is, the $\Semi$-evaluation of any sentence of $\FO^k_q$ can be simulated by a $\bbQ$-linear combination of $\Semi$-homomorphism counts of patterns of correspondingly bounded treewidth and treedepth. 

Now fix an enumeration $\alpha_1, \dots, \alpha_k$ of all relational atoms $Ex_i x_j$ where $i,j \in [n]$.
For $e,b \in \Nat$, consider the sentence 
    \begin{align*}
        \psi_{e,b} &\coloneqq \exists x_1 \dots \exists x_n \Bigl(\bigwedge_{1 \leq i < j \leq n} x_i \neq x_j \wedge \bigwedge_{e' \in [e]} \theta_b (\bar x) \Bigr), \text{ where} \\
        \theta_b (\bar x)  &\coloneqq \bigvee_{i \in [k]} \bigvee_{j \in [b^{i-1}]} \alpha_i (\bar x)
    \end{align*}
    encodes the annotations of the atoms in a number system of radix $b$.
    Let $\text{Enum}(V(G)),\text{Enum}(V(H))$ be the set of enumerations of all vertices of $G$ and $H$, respectively. Formally, $\text{Enum}(V(G))$ is the set of all $n$-tuples in $V(G)$ with pairwise distinct entries, and likewise for $V(H)$.
    Because $\Semi$ has the multiset power sum property, the fact that $\pi_G \llb \psi_{e,b} \rrb = \pi_H \llb \psi_{e,b} \rrb$ for all $e \in \bbN$ implies that, for each fixed $b \in \bbN$,
    \[
        \lms \pi_G \llb \theta_b (\bar v) \rrb \mid \bar v \in \text{Enum}(V(G))  \rms = \lms \pi_H \llb \theta_b (\bar w) \rrb \mid \bar w \in \text{Enum}(V(H))  \rms.
    \]
    Hence, for every $b \in \Nat$, there must be a bijection $g_b \colon \text{Enum}(V(G)) \to \text{Enum}(V(H))$ such that 
    $\pi_G \llb \theta_b (\bar v) \rrb = \pi_H \llb \theta_b (g_b(\bar v)) \rrb$ 
    for all $\bar v \in \text{Enum}(V(G))$.
    As there are only finitely many bijections from $\text{Enum}(V(G)) \to \text{Enum}(V(H))$, there must be one such bijection $g$ such that 
    \begin{align*} 
        \pi_G \llb \theta_b (\bar v) \rrb = \sum_{i \in [k]} \sum_{j \in [b^{i-1}]} \pi_G (\alpha_i (\bar v) ) = \sum_{i \in [k]} \sum_{j \in [b^{i-1}]} \pi_H (\alpha_i (g(\bar v)) = \pi_H \llb \theta_b (g(\bar v)) \rrb
    \end{align*}
    for all $\bar v \in \text{Enum} (V(G))$ and infinitely many $b \in \Nat$. Fix one such bijection $g$ and some arbitrary $\bar v \in \text{Enum} (V(G))$. Note that $g$ and $\bar v$ induce a bijection $v_i \mapsto g(\bar v)_i$ from $V(G)$ to $V(H)$. We claim that this is an isomorphism from $G$ to $H$, i.e. that $\pi_G (\alpha_i (\bar v)) = \pi_H (\alpha_i (g (\bar v)))$ for each $i \in [k]$.
    
    To prove this, let $\iota$ embed $\Semi$ into a $\bbQ$-algebra $\calA(\Semi)$ via \cref{lem:characterisationsOfEmbeddability} (note that $\Semi$ satisfies the prerequisites for that proposition by \cref{lem:distinguishingImpliesCancellativityAndUnqiueInverses}).
    As a $\bbQ$-algebra, $\calA$ is in particular a $\bbQ$-vectorspace. Let $\Semi'$ be the set of annotations occurring in $G$ and $H$, and $w_1, \dots, w_\ell$ be a basis of the subspace of $\calA(\Semi)$ spanned by $\{\iota(s) \mid s \in \Semi'\}$. For every $i \in [k]$, there exist unique coefficients $q^i_1, \dots, q^i_\ell \in \bbQ$ such that $\sum_{j \in [\ell]} q_j^i w_j = \iota (\pi_G (\alpha_i (\bar v))) - \iota (\pi_H (\alpha_i (g(\bar v))))$. We know that $\iota (\pi_G \llb \theta_b (\bar v)) \rrb-  \iota (\pi_H \llb \theta_b (g(\bar v)) \rrb) = 0$ for infinitely many $b \in \Nat$. In other words,
    \[
        \sum_{i \in [k]} b^{i-1} * \sum_{j \in [\ell]} q_j^i w_j =  \sum_{j \in [\ell]} \Big( \sum_{i \in [k]} b^{i-1} * q_j^i\Big) w_j = \sum_{j \in [\ell]} \Big(\sum_{i \in [k]} b^{i-1} q_j^i\Big) w_j= 0
    \]
    for infinitely many $b \in \Nat$. For $j \in [\ell]$, let $f_j \colon \Nat \to \bbQ$ be such that $f_j (b) = \sum_{i \in [k]} q_j^i b^{i-1}$. Note that this is a polynomial in $b$.
    As a basis, the vectors $w_1, \dots, w_\ell$ are linearly independent, which means that whenever $\sum_{j \in [\ell]} f_j (b) \cdot w_j = 0$, we must have $f_j (b)=0$ for all $j \in [\ell]$. Since $\sum_{j \in {[\ell]}} f_j (b) \cdot w_j = 0$ for infinitely many $b \in \Nat$, each polynomial $f_j$ has infinitely many roots and must thus be the zero polynomial, i.e. $q_j^i =0$ for all $i \in [k], j \in [\ell]$. In particular, for each $i \in [k]$, we have $\sum_{j \in [\ell]} q^i_j w_j = 0$, i.e. by definition of $q^i_1, \dots, q^i_\ell$, $\iota (\pi_G (\alpha_i (\bar v))) = \iota (\pi_H (\alpha_i (g (\bar v))))$. Since $\iota$, as an embedding, is injective, this implies $\pi_G (\alpha_i (\bar v)) = \pi_H (\alpha_i (g (\bar v)))$, so $g$ and $\bar v$ indeed induce an isomorphism from $G$ to~$H$.
\end{proof}

\subsection{Proof of Theorem \ref{thm:main1Informal}}

Putting together the above theorem and the results from Section \ref{sec:dvorakStyleResults} \cref{thm:mainResultDvorakSection}, we can finally summarise the proof of \cref{thm:main1Informal} from the introduction.

\begin{proof}[Proof of \cref{thm:main1Informal}.]
The first item of the theorem asserts that $\equiv_{\exposFO^{k+1}}^{\Semi}$ coincides with $\equiv^{\Semi}_{\tw k}$, and similarly for quantifier rank and treedepth $q$. 
Suppose that $G \not\equiv^{\Semi}_{\tw k} H$. Then there is a pattern graph $F$ of treewidth at most $k$ such that $\hom_{\Semi}(F,G) \neq \hom_{\Semi}(F,H)$. By \cref{thm:mainResultDvorakSection} \ref{thm:mainResultDvorakSection:first}, $\hom_{\Semi}(F,-)$ is expressible as a primitive positive sentence in $\posprimFO[k+1]$, so $G \not\equiv_{\exposFO^{k+1}}^{\Semi} H$. Conversely, suppose that $G \not\equiv_{\exposFO^{k+1}}^{\Semi} H$. Then by \cref{thm:mainResultDvorakSection} \ref{thm:mainResultDvorakSection:second}, the separating sentence translates into a separating linear combination of $\Semi$-homomorphism counts of treewidth at most $k$. Hence there also exists a single separating pattern $F$, and we have $G \not\equiv^{\Semi}_{\tw k} H$. In the case of bounded quantifier rank and bounded treedepth, we can argue analogously. 

The second item asserts that $\equiv_{\FO^{k+1}}^{\Semi}$ coincides with $\equiv^{\Semi}_{\tw k}$ for all $k$, if and only if $\Semi$ is cancellative and torsion-free. Assume that $\Semi$ is cancellative and torsion-free. Then we can argue as above to show that $\equiv_{\FO^{k+1}}^{\Semi}$ and $\equiv^{\Semi}_{\tw k}$ are the same equivalence relation, using \cref{thm:mainResultDvorakSection} \ref{thm:mainResultDvorakSection:first} for one direction and \cref{thm:mainResultDvorakSection} \ref{thm:mainResultDvorakSection:fourth} for the other. 
The only difference is that the translation from a separating sentence into a separating linear combination of homomorphism counts in \cref{thm:mainResultDvorakSection} \ref{thm:mainResultDvorakSection:fourth} depends on the number of vertices of the graphs. This is not a problem: In case that $|V(G)| \neq |V(H)|$, we do not need to invoke \cref{thm:mainResultDvorakSection} \ref{thm:mainResultDvorakSection:fourth}, but can already distinguish $G$ and $H$ with the $\Semi$-homomorphism count from the edgeless graph with a single vertex. Indeed, this count is $|V(G)| * 1$ and $|V(H)| * 1$, respectively. Since $\Semi$ is cancellative and torsion-free, $|V(G)| \neq |V(H)|$ implies that $|V(G)| * 1 \neq |V(H)| * 1$ (for a proof, suppose $|V(G)| * 1 = |V(H)| * 1$; with cancellativity, this yields $||V(G)| - |V(H)|| * 1 = 0$, but this is only possible in a torsion-free semiring if $|V(G)| - |V(H)| = 0$). Thus, we only rely on \cref{thm:mainResultDvorakSection} \ref{thm:mainResultDvorakSection:fourth} if $|V(G)| = |V(H)|$ and can obtain a separating homomorphism count in this way.
For the converse direction, suppose that $\equiv_{\FO^{k+1}}^{\Semi}$ and $\equiv^{\Semi}_{\tw k}$ coincide for all $k$. Then by \cref{thm:cancellativityCounterexample}, $\Semi$ is cancellative, and by \cref{thm:counterexample-Dvorak-no-unique-inverses}, it is torsion-free.
Item \ref{thm:main1Informal:third} is proved analogously. 

Item \ref{thm:main1Informal:fourth} asserts that $\equiv^{\Semi}$ coincides with isomorphism if and only if $\Semi$ has the multiset power sum property. This is proved in \cref{thm:mainLovaszSection}.
\end{proof}

\section{Preservation of Homomorphism Query Algorithms} \label{sec:QueryAlgos}

Our main result \cref{thm:main1Informal} from the previous sections shows that it is the embeddability into more powerful algebraic structures which makes a semiring algebraically rich enough such that $\Semi$-homomorphism counts attain the distinguishing power of logic fragments or can even distinguish all $\Semi$-graphs up to isomorphism. 
In this section, our goal is to study the \emph{definability} of classes of $\Semi$-graphs — and to clarify what algebraic power is required for the definability of different graph classes, depending on their closure properties.

In database theory, the definability of graph classes based on homomorphism counting has been studied in the context of \emph{homomorphism query algorithms}, introduced below.
The titular result of \cite{tenCateDalKolWu24} states that for graph classes that are closed under homomorphic equivalence, query algorithms over the natural numbers are equally expressive as query algorithms over the Boolean semiring.
We now want to understand how this collapse of expressive power between two semirings generalises beyond $\Nat$ and $\Bool$, and which closure properties of the defined graph classes are responsible for it.
In the following, if $\calF = (F_1, \dots, F_k)$ is a tuple of several pattern graphs, and $G$ is an $\Semi$-graph, we write $\hom_{\Semi}(\calF,G)$ for the tuple $(\hom_{\Semi}(F_1,G), \dots, \hom_{\Semi}(F_k,G)) \in \Semi^k$ of homomorphism counts from the $F_i$ to $G$.

\begin{Definition}[Query algorithms]
    Let $\Semi$ be a semiring, $\calC$ be a class of $\Semi$-graphs (referred to as $\Semi$-class in the following), and $k>0$.
    An \emph{$\Semi$-query algorithm for $\calC$} is a pair $(\calF,X)$, where $\calF= (F_1, \dots, F_k)$ is a tuple of connected pattern graphs and $X \subseteq \Semi^k$, such that for all $\Semi$-graphs $G$, we have that $G \in \calC$ if, and only if, $\hom_\Semi (\calF, G) \in X$. An $\Semi$-query algorithm $(\calF, X)$ is called \emph{reduced} if for every $\tup{t} \in X$ there is an $\Semi$-graph $G$ such that $\hom_{\Semi} (\calF, G) = \tup{t}$.
\end{Definition}

In order to rule out trivial cases, we further restrict our attention to reduced $\Semi$-query algorithms. However, this is no loss of generality since every $\Semi$-query algorithm can be transformed into a reduced one which defines the same $\Semi$-class: We can simply remove all tuples $\bar t \in X$ for which there is no $\Semi$-graph $G$ such that $\hom_{\Semi} (\calF, G) = \tup{t}$. 

Requiring the pattern graphs to be connected is no restriction either as far as the definability of $\Semi$-graph classes is concerned (cf.\ \cite[Proposition~3.2]{tenCateDalKolWu24} for $\Bool$ and $\Nat$). Indeed, let $(\calF, X)$ be a query algorithm whose patterns may be disconnected, and let $\calF_{\mathrm{c}}$ be the tuple of all connected components of the patterns in $\calF$. By \cref{lem:graphProducts}, we have $\hom_\Semi(F, G) = \prod_{C} \hom_\Semi(C, G)$ for every pattern graph $F$, where $C$
ranges over the connected components of $F$. Hence $\hom_\Semi(\calF, G)$ is determined by
$\hom_\Semi(\calF_{\mathrm{c}}, G)$, and with
\[
  X_{\mathrm{c}} \coloneqq \{\hom_\Semi(\calF_{\mathrm{c}}, G) \mid G \text{ is an $\Semi$-graph with } \hom_\Semi(\calF, G) \in X\},
\]
$(\calF_{\mathrm{c}}, X_{\mathrm{c}})$ is a reduced $\Semi$-query algorithm with connected
patterns that recognises the same $\Semi$-class as $(\calF, X)$.

By the connections between logic and homomorphism counts established in \cref{thm:mainResultDvorakSection}, we may also view a query algorithm as a logical axiom system: A query algorithm can always be seen as a tuple of existential positive sentences with a set of admissible valuations.

\begin{Definition}[Preservation]
\label{def:preservationOfQueryAlgo}
    Let $\Semi, \Semi'$ be semirings, and let $h \colon \Semi \to \Semi'$ be a surjective semiring homomorphism. Let $\calA = (\calF, X)$ be a reduced $\Semi$-query algorithm for an $\Semi$-class $\calC$. We say that $h$ \emph{preserves} $\calA$
    if the $\Semi'$-query algorithm $(\calF, h(X))$ recognises the $\Semi'$-class $h(\calC)$.
\end{Definition}

Note that surjectivity of $h$ is not a restriction because we can always restrict $\Semi'$ to the sub-semiring $h(\Semi)$. 
In this language, \cite{tenCateDalKolWu24} studies the preservation of $\Nat$-query algorithms along the unique surjective semiring homomorphism $h \colon \bbN \to \Bool$. However, their setting differs from ours in that they consider the class of \emph{unannotated} graphs recognised by $\Nat$-query algorithms. In the absence of annotations other than $1$, the classes $\calC$ and $h(\calC)$ are identical. 
Under this notion of definability of unannotated graphs classes, \cite[Theorem 5.2]{tenCateDalKolWu24} says the following: The semiring homomorphism $h \colon \bbN \to \Bool$ preserves all query algorithms that recognise an $\bbN$-class $\calC$ of unannotated graphs such that $h(\calC)= \calC$ is closed under homomorphic equivalence, or, equivalently, homomorphism indistinguishability with respect to the Boolean semiring.
We generalise this result in two directions: to semirings other than $\Nat$ and $\Bool$, and to classes of annotated graphs.
Due to the latter, in our setting, the classes $\calC$ and $h(\calC)$ are not necessarily the same. This is reflected in the closure conditions on $\calC$ and $h(\calC)$ that we need to consider.

\paragraph*{Notions of closure of semiring-annotated graph classes}

\begin{definition}
\label{def:closureProperties}
Let $h \colon \Semi \to \Semi'$ be a surjective semiring homomorphism. Let $\calC$ be a class of $\Semi$-graphs.
\begin{enumerate}[(1)]
\item $(\calC,h)$ satisfies the \emph{weak closure condition} if $h(\calC)$ is closed under the equivalence relation $\homind{\Semi'}$.
\item $(\calC,h)$ satisfies the \emph{strong closure condition} if $\calC$ is closed under the equivalence relation $\sim$ defined via $G \sim H \iff h(G) \homind{\Semi'} h(H)$.
\end{enumerate}
\end{definition}

The weak closure condition just applies to $h(\calC)$ and
thus only implicitly restricts $\calC$,
while the strong closure puts a requirement on $\calC$ itself by essentially translating the closure of $h(\calC)$ back through $h$.
The strong closure condition is indeed strictly stronger than the weak one, and admits the following useful characterisation.
\begin{lemma}
\label{lem:propertiesOfStrongClosure}
Let $h \colon \Semi \to \Semi'$ be a surjective semiring homomorphism and let $\calC$ be a class of $\Semi$-graphs.
Then $(\calC,h)$ satisfies the strong closure condition if, and only if, the following two conditions hold:
\begin{enumerate}[(a)]
\item\label{lem:propertiesOfStrongClosure:first} The weak closure condition is satisfied for $(\calC,h)$.
\item\label{lem:propertiesOfStrongClosure:second} For every $H \in h(\calC)$, $h^{-1}(H) \subseteq \calC$.
\end{enumerate}
Moreover, (a) does not imply (b), or more precisely:
There exist lattice semirings $\Semi, \Semi'$, and a class $\calC$ of $\Semi$-graphs that is recognised by a query algorithm such that for a homomorphism $h \colon \Semi \to \Semi'$, $(\calC,h)$ satisfies the weak closure condition but not the strong one.
\end{lemma}
\begin{proof}
Assume that $(\calC,h)$ satisfies the strong closure condition, that is, closure under the relation $\sim$ from \cref{def:closureProperties}. To see that (b)~holds, let $H \in h(\calC)$ and $G,G' \in h^{-1}(H)$. Then $h(G) = h(G')$, so $G \sim G'$. Since at least one graph in $h^{-1}(H)$ is in $\calC$, we have $h^{-1}(H) \subseteq \calC$ by the $\sim$-closure of $\calC$, as desired.
To see that (a) holds, let $H \homind{\Semi'} H'$ be two $\Semi'$-graphs. Since $h$ is surjective, there exist $\Semi$-graphs $G,G'$ such that $H= h(G)$ and $H' = h(G')$. Then $G \sim G'$ by definition. By (b), if $H \in h(\calC)$, then $G \in \calC$, and by $\sim$-closure of $\calC$, also $G' \in \calC$, and hence, $h(G') = H' \in h(\calC)$. This shows that $h(\calC)$ is closed under $\homind{\Semi'}$, which is the weak closure condition.

To show that (a)+(b) implies the strong closure condition, let $G \sim G'$ be two $\Semi$-graphs. Assume that $G \in \calC$. Since $h(G) \homind{\Semi'} h(G')$ and $h(G) \in h(\calC)$, (a) tells us that also $h(G') \in h(\calC)$. Then by (b), $G' \in h^{-1}(h(G'))$ is also in $\calC$, which is what we had to show.

Finally, here is an example showing that the weak closure condition does not imply the strong one: Let $\Semi_3=(\{0<\epsilon<1\}, \max, \min, 0, 1)$ be the three-element chain. Let $h \colon \Semi_3 \to \Bool$ be the homomorphism with $h(0) = 0$ and $h(\epsilon) = h(1) = 1$. Let $\calC$ be the class that is recognised by the query algorithm $(F,X)$ where $F$ is the graph consisting of a single (non-looping) edge, and $X = \{0, \epsilon\}$.
Then $h(\calC)$ is the class of all Boolean graphs, so $(\calC,h)$ satisfies the weak closure property.
But $\calC$ is not closed under the strong closure property because it contains the edge with $\epsilon$-annotation but not the edge with $1$-annotation, violating condition (b). Similar constructions exist for $\Semi = \bbN[X]$ and $\Semi' = \mathbb{B}$, for example.
\end{proof}

It is worth noting that the weak closure is the least we have to assume in order to hope for $(\calF, h(X))$ to be a query algorithm for $h(\calC)$ since, by definition, no homomorphism count, and hence no query algorithm, sees the difference between $\equiv^{\Semi'}$-equivalent graphs.
At the same time, it is not merely a consequence of the definability of $\calC$ via a query algorithm, not even for very simple semirings such as the three-element chain $\Semi_3=(\{0<\epsilon<1\}, \max, \min, 0, 1)$ and the Boolean semiring.
As the following example shows, there exists an $\Semi$-class $\calC$ that is recognised by a query algorithm but such that $h(\calC)$ is not $\equiv^{\Semi'}$-closed.
\begin{example} \label{exp:WeakClosureLatticesIrredundant}
    Consider the homomorphism $h \colon \Semi_3 \to \Bool$, where $h(\epsilon)=1$. Let $F_1$ be a triangle, $F_2$ be a $5$-cycle, and consider the $\Semi_3$-query algorithm $((F_1, F_2), \{(\epsilon, 1)\})$. Denote the class of $\Semi_3$-graphs defined by this algorithm by $\calC$. We claim that $h(\calC)$ is not closed under homomorphic equivalence. Let $G$ be the disjoint union of a triangle, where all edges have an $\epsilon$-annotation, and a $5$-cycle with only $1$-annotations. We have $G \in \calC$ (this also shows that the algorithm is reduced). Now note that $h(G)$ is homomorphically equivalent to the graph $H$ just consisting of a triangle (because the $5$-cycle maps homomorphically onto the triangle). But it holds that $H \not\in h(\calC)$. This is simply because any homomorphism from the triangle or $5$-cycle into a preimage of $H$ hits all edges and thus yields the same evaluation in $\Semi_3$. In particular, this means that such preimage is not accepted by the $\Semi_3$-query algorithm $((F_1, F_2), \{(\epsilon, 1)\})$ and can thus not be contained in $\calC$.
\end{example}

\paragraph*{Results} 
It turns out that the \emph{strong} closure property enables preservation of query algorithms in a very general sense, that is, whenever $\Semi'$ is a lattice semiring, and $\Semi$ is arbitrary (\cref{thm:mainPreservationResult}).
\emph{Lattice semirings} $\calL=(L, \sqcup, \sqcap, 0,1)$ are those induced by bounded distributive lattices, with addition given by the join (supremum) and multiplication by the meet (infimum). 
As a consequence of idempotence, homomorphism counts in lattice semirings resemble the Boolean setting in their
insensitivity to multiplicities: neither does the number of edges with a certain weight in the image of a homomorphism affect its evaluation, nor does the overall homomorphism count depend on the number of homomorphisms admitting a certain evaluation. At the same time, they are considerably more general: They do not just check for existence of a single homomorphism, but, roughly speaking, maximise over the weight of the minimum edge annotation in the image of all homomorphisms.

As we show in \cref{prop:counterexampleWeakClosure}, the strong closure is indispensable for preservation of query algorithms, which fails in general, if we only assume the weak closure condition. In the special case where both semirings are lattices, however, it continues to hold even under the weak closure (\cref{thm:queryAlgoLattices}). Nonetheless, we conclude that, in general, it is our strong closure condition which enables the preservation of query algorithms.

We also study the setting in which $\Semi'$ is algebraically richer. 
In that case, it is less clear what to expect. On the one hand, the algebraic strength of $\Semi'$ goes hand in hand with more fine-grained homomorphism indistinguishability relations, making $\Semi'$-query algorithms a more powerful tool to define $\Semi'$-classes and the query algorithm preservation seem more likely. 
Yet, at the same time, this comes at the cost of a weaker closure condition: In the worst case, as shown in the previous section, if $\Semi'$ has the MPSP, then $\equiv^{\Semi'}$ is as fine as isomorphism and does not impose any non-trivial closure at all on $h(\calC)$.
Indeed, as we show in \cref{prop:counterexampleStrongSemirings}, there are examples where the weakness of the closure condition dominates, that is, homomorphisms $h \colon \Semi \to \Semi'$ where preservation of query algorithms fails even under the strong closure condition on $(\calC,h)$.
In other cases, however, namely whenever $h$ has a right inverse, $\Semi$ and $\Semi'$ 
are sufficiently similar such that preservation of query algorithms under the strong closure holds irrespective of how algebraically rich $\Semi'$ is.
Our results are summarised in the table below.

\begin{center}
\setlength{\tabcolsep}{7pt}
\begin{NiceTabular}{>{\raggedright\arraybackslash}p{\dimexpr0.24\linewidth-2\tabcolsep}
                    >{\raggedright\arraybackslash}p{\dimexpr0.35\linewidth-2\tabcolsep}
                    >{\raggedright\arraybackslash}p{\dimexpr0.41\linewidth-2\tabcolsep}}%
  [cell-space-limits=6pt]
\CodeBefore
  \begin{tikzpicture}
    \tabtile{tabHead}{1-|1}{2-|2} \tabtile{tabHead}{1-|2}{2-|3} \tabtile{tabHead}{1-|3}{2-|4}
    \tabtile{tabFirst}{2-|1}{3-|2} \tabtile{tabFirst}{3-|1}{4-|2}
  \end{tikzpicture}
\Body
  \tabhead{Closure condition}{on $(\calC,h)$}
    & \tabhead{Preservation holds}{for $h\colon\Semi\to\Semi'$ if:}
    & \tabhead{Counterexamples}{to preservation} \\
  \tabrowhead{Weak closure}
    & $\Semi,\Semi'$ are both lattices
    & $h\colon\Nat[X]\to\Bool$ with $\ker(h)=0$ \\
  \tabrowhead{Strong closure}
    & \tabitem $\Semi'$ is a lattice, or
      \tabitem $h$ has a right inverse $g\colon\Semi'\to\Semi$
    & $\Semi'$ has the MPSP and $h$ no right inverse, e.g.\ $h\colon\bbZ[x]\to\bbZ[i]$ with $h(x)=i$ \\
\CodeAfter
  \begin{tikzpicture}
    \draw[tabRule, line width=0.4pt]
      ([xshift=\tabGap]2-|1) -- ([xshift=-\tabGap]2-|last)
      ([xshift=\tabGap]3-|1) -- ([xshift=-\tabGap]3-|last)
      ([yshift=-\tabGap]1-|2) -- ([yshift=\tabGap]last-|2)
      ([yshift=-\tabGap]1-|3) -- ([yshift=\tabGap]last-|3);
    \draw[tabFrame, line width=0.6pt, rounded corners=\tabArc] (1-|1) rectangle (last-|last);
  \end{tikzpicture}
\end{NiceTabular}
\end{center}

In the next section, we prove the preservation results from the middle column of the table. Afterwards, we provide the counterexamples mentioned in the right column.

\subsection{Proofs of Preservation Theorems}

As a first step towards our positive results, we observe that
it always holds without any closure assumptions that if $(\Ff, X)$ is a query algorithm for a class $\calC$, then all graphs in $h(\calC)$ are accepted by the algorithm $(\calF, h(X))$. The more difficult part in proving the preservation theorems is then to show that $(\calF, h(X))$ does not accept more graphs than that. 
\begin{lemma}
\label{lem:queryAlgoEasyDirection}
    Let $(\calF, X)$ be an $\Semi$-query algorithm defining a class $\calC$ of $\Semi$-graphs, $h \colon \Semi \to \Semi'$ be a semiring homomorphism, and let $\calC'$ be the class of $\Semi'$-graphs defined by $(\calF, h(X))$. Then $h (\calC) \subseteq \calC'$.
\end{lemma}
\begin{proof}
    Let $G \in h(\calC)$ be an $\Semi'$-graph. Then there must be an $\Semi$-graph $H \in \calC$ such that $h (H) = G$ (meaning that $V(G)=V(H)$ and $\pi_G=h \circ \pi_H$). Since $H \in \calC$, there must be some $\tup{t} \in X$ such that $\hom_{\Semi} (\calF, H) = \tup{t}$.
    We claim that $\hom_{\Semi'} (\calF, G) = h (\tup{t})$, which immediately implies that $G \in \calC'$. This is simply because homomorphism counts commute with semiring homomorphisms (\cref{prop:HomcountsCommuteWithHoms}):
    Let $\calF = (F_1, \dots, F_k)$ and fix some $i \in [k]$. Then $\hom_{\Semi'} (F_i, G) = h(\hom_\Semi(F_i, H)) = h(t_i).$
\end{proof}

\paragraph*{Preservation under right-invertible homomorphisms}
We begin with the easiest preservation result, which applies in case that the strong closure condition is satisfied and $h$ has a right inverse:

\begin{proposition}
\label{prop:preservationRIghtInverse}
\leanTwo{RightInversePreservation}
Let $h \colon \Semi \to \Semi'$ be a surjective semiring homomorphism. Assume that $h$ has a right inverse semiring homomorphism $g \colon \Semi' \to \Semi$, that is, $h \circ g = \id_{\Semi'}$.
Let $\calC$ be a class of $\Semi$-graphs such that $(\calC, h)$ satisfies the strong closure property. Then $h$ preserves every reduced $\Semi$-query algorithm that recognises $\calC$.
\end{proposition} 
\begin{proof}
Let $(\calF, X)$ be a reduced $\Semi$-query algorithm that recognises $\calC$.
Let $\calC'$ be the class of $\Semi'$-graphs recognised by $(\calF, h(X))$. We show that $\calC' = h(\calC)$. The direction $h(\calC) \subseteq \calC'$ follows from \cref{lem:queryAlgoEasyDirection}. To show $\calC' \subseteq h(\calC)$, let $B$ be an $\Semi'$-graph such that $\hom_{\Semi'}(\calF, B) = h(\bar t)$ for some $\bar t \in X$. That is, $B \in \calC'$.
By reducedness of $(\calF, X)$, there exists an $\Semi$-graph $A$ such that $\hom_{\Semi}(\calF, A) = \bar t$, so $A \in \calC$. By the strong closure property of $(\calC,h)$, also $g(h(A)) \in \calC$, see \cref{lem:propertiesOfStrongClosure} \ref{lem:propertiesOfStrongClosure:second}.
Because $g$ and $h$ are homomorphisms, they commute with sums and products, so 
\[
\hom_{\Semi}(\calF, g(h(A))) = g(\hom_{\Semi}(\calF, h(A))) = g(h(\hom_{\Semi}(\calF, A))) = g(h(\bar t)).
\]
So in total, $g(h(\bar t)) \in X$. From this it follows that $g(B) \in \calC$ because its $\Semi$-hom-count from $\calF$ is precisely $g(h(\bar t))$.
Because $g$ is a right inverse of $h$, $h(g(B)) = B$. We have already shown that $g(B) \in \calC$, so now we can conclude that $h(g(B)) = B \in h(\calC)$, which is what we had to prove.
\end{proof}

The existence of a right inverse to $h$ is intuitively more common between semirings of comparable algebraic power. For example, consider $h \colon \bbN[X] \to \bbN$ defined via a variable substitution $h(X) \coloneqq a$, for any $a \in \bbN$. A right inverse homomorphism is given by the identity map that just embeds $\bbN$ in $\bbN[X]$.
Hence, by this criterion, query algorithm preservation even holds in many cases where $\equiv^{\Semi'}$ is in fact just isomorphism. 

By contrast, if $\Semi$ is in some sense stronger than $\Semi'$, then a homomorphism in the backwards direction will often not exist.
For instance, consider $\Semi = \bbN$, $\Semi' = \Bool$. The unique surjective homomorphism $h \colon \bbN \to \Bool$ maps $0$ to $0$ and every other natural number to $1$. Of course, one can define a function $g$ that is a right inverse for $h$, but not in such a way that $g$ is also a semiring homomorphism because this would require both $g(1)=1$ and $g(1)=g(1 \vee 1) = g(1) + g(1)=2$, a contradiction.
The case where $\Semi'$ is weaker than $\Semi$ is therefore covered by the preservation theorem that we are going to show next.

\paragraph*{Preservation when $\Semi'$ is a lattice}
We turn to our main result of this section, which is the general query algorithm preservation theorem for any right-hand side lattice semiring under the strong closure assumption. The following auxiliary lemmas will be needed in its proof.

\begin{lemma}[{\cite[Proof of Theorem 5.2]{tenCateDalKolWu24}}] \label{lem:MainLemmaQueryTransfer}
\leanTwo{BoolenToNatTransfer}
   Let $\calF = (F_1, \dots, F_k)$ be a tuple of connected pattern graphs, and $G,H$ Boolean graphs such that $\hom_\Bool (\calF, G) = \hom_\Bool (\calF, H)$. Then there are (Boolean) graphs $G', H'$ such that $G' \homind{\Bool} G$, $H' \homind{\Bool} H$, and $\hom_\Nat (\calF, G') = \hom_\Nat (\calF, H')$.
\end{lemma}
\begin{proof}
If $\hom_\Bool (\calF, G) = \hom_\Bool (\calF, H) = \bar 0$, then $G' \coloneqq G, H' \coloneqq H$ fulfill the desired properties. Otherwise, let $\calF' \subseteq \calF$ be the tuple of pattern graphs that do admit a homomorphism into $G$ and $H$. Based on this, in the proof of \cite[Theorem 5.2]{tenCateDalKolWu24}, the authors construct a tuple $\calH = (F'_1, \dots, F'_r) \supseteq \calF'$ of pattern graphs such that each $F'_i$ maps homomorphically into $G$ and $H$ and such that the homomorphism counts from $\calH$ into $G$ and $H$ are sufficiently independent to serve as interpolation points as follows:
By \cite[Lemma 5.3]{tenCateDalKolWu24} applied to $\calH$, there exists a polynomial $p(x_1, \dots, x_r)$ with integer coefficients and constant term $0$, and a natural number $c\geq 1$ such that, for each $i \in [k]$, 
\[
p(\hom_{\bbN}(F_i, F'_1), \dots, \hom_{\bbN}(F_i, F'_r)) = c \cdot (\hom_{\bbN}(F_i, H) - \hom_{\bbN}(F_i, G)) \tag{$\star$}
\]
By sorting the positive and negative coefficients of $p$ into two different polynomials, one can write $p(\bar x) = p_A(\bar x)-p_B(\bar x)$ where both $p_A$ and $p_B$ only have positive coefficients. Sum and product have a graph-theoretic interpretation, where the sum of two graphs is their disjoint union, and their product the categorical graph product. In this sense, the polynomials $p_A$ and $p_B$ each define a pattern graph,
when every variable $x_j$ is interpreted as $F'_j \in \calH$, and sum and product are evaluated as said graph operations.  
Let $A,B$ be the respective pattern graphs defined by $p_A$ and $p_B$ in this way. Then $G'$ is defined as the disjoint union of $A$ and $c$ copies of $G$. Similarly, $H'$ is defined as the disjoint union of $B$ and $c$ copies of $H$. 
As shown in \cite[Lemma 5.5]{tenCateDalKolWu24}, it holds that $\hom_\Nat (\calF, G') = \hom_\Nat (\calF, H')$ and $G \equiv^{\Bool} G'$, $H \equiv^{\Bool} H'$, as desired. 
To summarise the argument: The assertion that $\hom_\Nat (\calF, G') = \hom_\Nat (\calF, H')$ follows from $(\star)$ and the fact that disjoint union and categorical product in the right hand side argument of $\hom_\Nat$ commute with sum and product of the homomorphism count itself (\cite[Proposition 2.1]{tenCateDalKolWu24}). The homomorphic equivalence of $G$ and $G'$ and $H$ and $H'$ follows from the fact that $G$ and $H$ are subgraphs of $G',H'$, respectively, that the $F'_i$ map homomorphically into $G$ and $H$, and that this property is preserved under disjoint unions and categorical graph products.  
\end{proof}

Based on the \emph{prime ideals} of a lattice semiring $\calL = (L, \sqcup ,\sqcap, 0, 1)$, we give a useful characterisation of homomorphism indistinguishability with respect to $\calL$.
A prime ideal is a non-empty proper subset $P \subsetneq L$ that is downward closed, closed under $\sqcup$, and satisfies $\ell_1 \in P$ or $\ell_2 \in P$ whenever $\ell_1 \sqcap \ell_2 \in P$. It is easy to verify that every prime ideal $P$ of $\calL$ induces a semiring homomorphism $h_P \colon \calL \to \Bool$, namely the unique map with $h_P^{-1}(0) = P$.

\begin{lemma}[Prime Ideal Theorem (see e.g. {\cite[Theorem 10.21]{DaveyPri02}})]
    For all $\ell_1, \ell_2 \in \calL$ such that $\ell_1\not\leq \ell_2$ there is a prime ideal $P$ such that $\ell_1 \not\in P$ and $\ell_2 \in P$.
\end{lemma}

\begin{lemma}\label{lem:HomCountEquivLattice}
Let $\mathcal{L}$ be a lattice semiring, let $G,H$ be $\mathcal{L}$-graphs, and let
$\mathcal{L}_\text{sub}$ be a sublattice of $\mathcal{L}$, such that
$\mathrm{img}(\pi_G)\cup\mathrm{img}(\pi_H) \cup \{0,1\} \subseteq\mathcal{L}_{\text{sub}}$. Then $G\equiv^{\mathcal{L}}H$
if, and only if, $f(G)\equiv^{\mathbb{B}}f(H)$ for all semiring homomorphisms
$f\colon\mathcal{L}_{\text{sub}}\to\mathbb{B}$.
\end{lemma}
\begin{proof}
Since $\mathcal{L}_{\text{sub}}$ contains $0,1$ and is closed under $\sqcup$ and $\sqcap$, it is a lattice
semiring, and we have $\mathrm{hom}_{\mathcal{L}}(F,G)=\mathrm{hom}_{\mathcal{L}_{\mathrm{sub}}}(F,G)\in\mathcal{L}_{\text{sub}}$ for
every pattern graph $F$; likewise for $H$. Hence, it suffices to show $G\equiv^{\mathcal{L}_{\text{sub}}}H$
if, and only if, $f(G)\equiv^{\mathbb{B}}f(H)$ for all semiring homomorphisms $f\colon\mathcal{L}_{\text{sub}}\to\mathbb{B}$.
    The implication from left to right follows immediately from the fact that homomorphism counts commute with semiring homomorphisms (\cref{prop:HomcountsCommuteWithHoms}). For the converse implication, consider the contraposition and suppose that $G \not\homind{\calL_{\text{sub}}} H$. Then there must be a pattern graph $F$ such that $\ell_1 \coloneqq \hom_{\calL_{\text{sub}}} (F, G) \neq \hom_{\calL_{\text{sub}}} (F, H) =: \ell_2$. By the prime ideal theorem, there is a prime ideal $P$ which contains either $\ell_1$ or $\ell_2$, but not both. Let $h_P \colon \calL_{\text{sub}} \to \Bool$ be the homomorphism induced by $P$ via $h_P^{-1} (0) = P$. Another application of compatibility with homomorphism counts and semiring homomorphisms yields $\hom_\Bool (F, h_P(G)) = h_P(\ell_1) \neq h_P(\ell_2) = \hom_\Bool (F, h_P(H))$ and hence $h_P(G) \not\homind\Bool h_P(H)$. 
\end{proof}

We are now ready to prove the preservation theorem.
\begin{theorem}
\label{thm:mainPreservationResult}
\leanTwo{LatticePreservation}
    Let $\Semi$ be an arbitrary semiring, $\calL$ be a lattice semiring, and $h \colon \Semi \to \calL$ a surjective semiring homomorphism. Let $\calC$ be an $\Semi$-class such that $(\calC,h)$ satisfies the strong closure property. Then any reduced $\Semi$-query algorithm that recognises $\calC$ is preserved by $h$.
\end{theorem}
\begin{proof}
    Let $(\calF, X)$ be a reduced $\Semi$-query algorithm that recognises $\calC$. We need to show that the $\calL$-class $\calC'$ that is recognised by $(\calF, h(X))$ is exactly $h(\calC)$. Again, the direction $h(\calC) \subseteq \calC'$ follows from \cref{lem:queryAlgoEasyDirection}. It remains to show $\calC' \subseteq h(\calC)$.
    So let $G$ be an $\calL$-graph such that $\hom_\calL (\calF, G) = h(\tup t)$ for some $\tup t \in X$. We need to show that $G \in h (\calC)$. Fix an arbitrary $\Semi$-graph $H$ such that $\hom_\Semi (\calF, H) = \tup t$. Such an $H$ must exist by reducedness of $(\calF, X)$. 
    Let $\calL_{\mathrm{fin}}$ be the sublattice of $\calL$ generated by $\mathrm{img}(\pi_G)\cup\mathrm{img}(\pi_{h(H)})\cup\{0,1\}$. As a finitely generated distributive lattice, $\calL_{\text{fin}}$ is finite. 
    For a semiring homomorphism $f \colon \calL_{\mathrm{fin}} \to \Bool$ consider the Boolean graphs $H_f \coloneqq (f \circ h) (H)$ and $G_f \coloneqq f(G)$.
    Note that, being an $\calL$-homomorphism count into $G$, every entry of $h(\tup t)$ must be in $\calL_{\text{fin}}$. Hence, $f(h(\tup t))$ is well-defined.
    Because $f$ is a homomorphism, we have $\hom_\Bool (\calF , H_f) = f(h(\tup t)) = \hom_\Bool (\calF , G_f)$ and can thus apply \cref{lem:MainLemmaQueryTransfer} to obtain Boolean graphs $H_f', G_f'$ such that 
    \begin{enumerate}[(1)]
        \item $H_f' \homind{\Bool} H_f$,
        \item $G_f' \homind{\Bool} G_f$, and
        \item $\hom_\Nat (\calF, H_f') =\hom_\Nat (\calF, G_f')$.
    \end{enumerate}
    To be precise, in $(3)$, we view $H_f',G_f'$ not as Boolean graphs but as $\Nat$-graphs with $\{0,1\}$-annotations. In the same way, we can view them as $\Semi$-graphs with $\{0^\Semi,1^\Semi\}$-annotations and evaluate the homomorphism counts in $\Semi$ (or any other semiring). Note that, by distributivity, $g \colon \Nat \to \Semi$ with $g(0)=0^\Semi$ and $g(n) \coloneqq n*1^\Semi$ for $n>0$ is a homomorphism, which means that $\img (g) = \{n* 1^\Semi\mid n \in \Nat \}$ is the universe of a subsemiring of $\Semi' \subseteq \Semi$ which is isomorphic to a quotient semiring of $\Nat$. Let $\approx$ be the congruence such that $\Semi' \cong \Nat_{/\approx}$. Due to (3) we have not just $\hom_\Nat (\calF, H_f') =\hom_\Nat (\calF, G_f')$, but, in particular, also $\hom_\Nat (\calF, H_f') \approx \hom_\Nat (\calF, G_f')$ and hence $\hom_{\Semi} (\calF, H_f') = \hom_{\Semi'} (\calF, H_f') = \hom_{\Semi'} (\calF, G_f') = \hom_\Semi (\calF, G_f')$.

    We define $\Semi$-graphs $G'$ and $H'$; these will consist of the subgraphs $G_f'$ and $H_f'$, for which we define a suitable annotations in $\Semi$.
    To this end, for each $f \in \Hom(\calL_{\mathrm{fin}}, \Bool)$, we let $\ell_f \coloneqq \bigsqcap f^{-1} (1)$ and fix some $s_f \in h^{-1} (\ell_f)$.
    Note that, due to the finiteness of $\calL_{\text{fin}}$, $\ell_f$ is the infimum over a \emph{finite} set of preimages of~$1$ under~$f$, which ensures $f(\ell_f)=1$. 
    Let $G'_f[1 \mapsto s_f]$ and $H'_f[1 \mapsto s_f]$ be the $\Semi$-graph that arises from $G'_f$ and $H_f'$, respectively, by annotating every edge with $s_f$, 
    and let $G' \coloneqq \dot{\bigcup}_{f \in \Hom(\calL_{\text{fin}}, \Bool)} G_f' [1 \mapsto s_f]$ and $H' \coloneqq \dot{\bigcup}_{f \in \Hom(\calL_{\text{fin}}, \Bool)} H_f' [1 \mapsto s_f]$ be the disjoint unions of these graphs. Note that $G'$ and $H'$ are finite because $\calL_{\text{fin}}$ is.
    We make three claims: 
    \begin{enumerate}[(a)]
        \item $h (H') \homind{\calL} h (H)$,
        \item $h(G') \homind{\calL} G$, and 
        \item $\hom_\Semi (\calF, H') = \hom_\Semi (\calF, G')$.
    \end{enumerate}
    Altogether, this will imply $G \in h(\calC)$ as desired, by the following reasoning: We know that $H \in \calC$ (because $\hom_\Semi (\calF, H)= \tup t\in X$ by assumption), and hence also $H' \in \calC$ by (a) and $\sim$-closedness of $\calC$. Therefore, $\hom_\Semi (\calF, H') \in X$. 
    With (c) it follows that $\hom_\Semi (\calF, G') = \hom_\Semi (\calF, H') \in X$ and thus also $G' \in \calC$. Finally, let $G''$ with $G = h(G'')$ be an arbitrary $h$-preimage of $G$, which exists by surjectivity of $h$. By (b), we have $G' \sim G''$ and with $\sim$-closedness of~$\calC$ it follows that $G'' \in \calC$ and hence $G=h(G'') \in h(\calC)$.
    
    So it remains to verify (a)--(c). Regarding (a), note that $h(H')$ consists of graphs $H_f'[1 \mapsto \ell_f]$ for all $f \in \Hom(\calL_{\mathrm{fin}},\Bool)$. In particular, all annotations of $h(H')$ and $h(H)$ are in $\calL_{\mathrm{fin}}$. By \cref{lem:HomCountEquivLattice}, it suffices to show that $H_f=(f\circ h)(H) \homind{\Bool} (f\circ h)(H')$ holds for any $f \in \Hom(\calL_{\mathrm{fin}},\Bool)$.
    So fix one such homomorphism $f$.
    By (1), $H_f$ maps homomorphically into $H_f'$, and because $f(h(s_f))=f(\ell_f)=1$, the latter is equal to $(f \circ h )(H_f'[1 \mapsto s_f])$ and thus contained in $(f \circ h )(H')$. So, in particular, $H_f$ maps homomorphically into $(f \circ h )(H')$. Conversely, fix some $H_g' [1 \mapsto s_g]$ contained in $H'$. We need to show that $(f \circ h)(H_g' [1 \mapsto s_g])$ maps homomorphically into $H_f$. We distinguish two cases. 
    If $f(\ell_g) = 0$, then $(f \circ h)(H_g' [1 \mapsto s_g])$ is edgeless and nothing remains to be shown. 
    Otherwise, $f(\ell_g) = 1$ and $(f \circ h)(H_g'[1 \mapsto s_g]) =H_g'$, which, by $(1)$, maps homomorphically into $H_g$. By definition of $\ell_g$, we know that any $\ell \in \calL_{\text{fin}}$ such that $g(\ell) = 1$ satisfies $\ell_g \leq \ell$. Because $f$ is a homomorphism, it follows that $f(\ell) = 1$.
    Overall, this means that applying $g$ to $h(H)$ can only remove more edges compared to $f$, and $H_g$ embeds into $H_f$. So, in particular, $H_g'$ maps homomorphically into $H_f$, and overall (a) follows. 
    Assertion (b) can be proved in just the same way, so it remains to verify (c). 
    To this end, we fix a homomorphism $f \colon \calL_{\mathrm{fin}} \to \Bool$ and argue that $\hom_\Semi (\calF, H'_f[1 \mapsto s_f]) = \hom_\Semi (\calF, G'_f[1 \mapsto s_f])$. This implies
    \begin{align*}
        \hom_\Semi (F, H') &= \sum_{f \in \text{Hom}(\calL_{\mathrm{fin}}, \Bool)} \hom_\Semi (F, H'_f[1 \mapsto s_f]) \\ &= \sum_{f \in \text{Hom}(\calL_{\mathrm{fin}}, \Bool)} \hom_\Semi (F, G'_f[1 \mapsto s_f]) = \hom_\Semi (F, G')
    \end{align*}
    as desired. 
    We already know that $\hom_\Semi (F, H_f') = \hom_\Semi (F, G_f')$. In $H_f'[1 \mapsto s_f]$ and $G_f'[1\mapsto s_f]$, every edge has an annotation of $s_f$ instead of $1^\Semi$, which means that any homomorphism mapping a pattern $F\in \calF$ into $H_f'[1 \mapsto s_f]$ or $G_f'[1 \mapsto s_f]$ has the same evaluation $s_f^{|E(F)|}$. By distributivity $(*)$, this implies
    \[
        \hom_\Semi (F, H_f'[1 \mapsto s_f]) \overset{*}= s_f^{|E(F)|} \cdot \hom_\Semi (F, H_f') = s_f^{|E(F)|} \cdot \hom_\Semi (F, G_f') \overset{*}= \hom_\Semi (F, G_f'[1 \mapsto s_f]).
    \]
\end{proof}

\paragraph*{Preservation under the weak closure condition} In the case where the left-hand side semiring is a lattice as well, we can strengthen \cref{thm:mainPreservationResult} and establish in \cref{thm:queryAlgoLattices} that, in fact, the weak closure condition suffices. Recall that, by \cref{exp:WeakClosureLatticesIrredundant}, even in the context of lattices, the weak closure is indispensable and does not follow immediately from the fact that $\calC$ is definable by a query algorithm. Unlike in the previous proof, the central lattice-theoretic concept we will make use of is not that of prime ideals, but of \emph{linear extensions}, which are linear orders that extend the lattice order in the usual set-theoretic sense.

\begin{lemma} \label{lem:LinExtensionWithMax}
    Let $\calL$ be a finite lattice semiring. For any $s \in \calL$, there is a \emph{linear extension} $\preceq$ of the lattice order $\leq$, such that $t \preceq s$ for all $t \not\geq s$.
\end{lemma}

\begin{proof}
Fix $s \in \calL$ and partition $\calL$ into the sets
\[
  D \coloneqq \{\, t \in \calL : t \not\geq s \,\}
  \qquad\text{and}\qquad
  U \coloneqq \{\, t \in \calL : t \geq s \,\}.
\]

Note that $U$ is upward-closed.

\begin{claim} \label{claim:LinExtension}
    Every finite partial order $(P,\leq)$ has a linear extension.
\end{claim}
\begin{claimproof}
    We proceed by induction on $|P|$. For $P = \emptyset$ there is nothing to show.
    Otherwise, since $P$ is finite, it has a maximal element $m$.
    By the induction hypothesis, the restriction of $\leq$ to $P \setminus \{m\}$ has a linear extension $\preceq'$.
    Define $\preceq$ on $P$ by extending $\preceq'$ with $x \preceq m$ for all $x \in P$, that is, by placing $m$ on top.
    This is a linear order, so it remains to show that it extends $\leq$. To this end, let $x \leq y$. If $y = m$, then $x \preceq m$ by definition. If $x = m$, then $y = m$ by maximality of $m$. Otherwise, $x,y \in P \setminus \{m\}$, and $x \preceq' y$.
\end{claimproof}

By \cref{claim:LinExtension}, there are linear extensions $\preceq_D$ and $\preceq_U$ of the restrictions of $\leq$ to $D$ and $U$, respectively.
Let $\preceq$ be their ordinal sum, which places all of $D$ below all of $U$:
\[
  a \preceq b
  \quad:\Longleftrightarrow\quad
  \begin{cases}
    a,b \in D \text{ and } a \preceq_D b, \text{ or}\\
    a,b \in U \text{ and } a \preceq_U b, \text{ or}\\
    a \in D \text{ and } b \in U.
  \end{cases}
\]
As an ordinal sum of two linear orders on disjoint sets, $\preceq$ is a linear order on $\calL = D \cup U$.
It extends $\leq$: let $a \leq b$. If $a,b \in D$ or $a,b \in U$, then $a \preceq b$ because $\preceq_D$ and $\preceq_U$ extend $\leq$. If $a \in D$ and $b \in U$, then $a \preceq b$ by definition. The case $a \in U$ and $b \in D$ cannot occur since $U$ is upward-closed.

Finally, note that $s \in U$ because $s \geq s$. So every $t \not\geq s$ lies in $D$ and satisfies $t \preceq s$ by the definition of $\preceq$.
\end{proof}

We conclude the preparations for the proof of \cref{thm:queryAlgoLattices} with the following two lemmas, both of which exploit the lattice order.

\begin{lemma} \label{lem:Monotonicty}
    Let $\calL$ be a lattice semiring, and $G,H$ be $\calL$-graphs, along with a bijection $f \colon V(G) \to V(H)$ such that $\pi_G(u,v) \leq \pi_H(f(u),f(v))$ for all $u,v \in V(G)$. Then, for any pattern graph $F$, it holds that $\hom_{\calL} (F, G) \leq \hom_{\calL} (F, H)$.
\end{lemma}

\begin{proof}
    This follows readily from the fact that both $\sqcap$ and $\sqcup$ are monotone with respect to the lattice order.
\end{proof}

\begin{lemma} \label{lem:DependenciesInbetweenPatterns}
    Let $\calL$ be a lattice semiring, and $F, F'$ be pattern graphs. If $F$ maps homomorphically into $F'$, then $\hom_\calL (F,G) \geq \hom_\calL (F',G)$ for all $\calL$-graphs $G$ with respect to the lattice order. In particular, if $((F_1, \dots, F_k), X)$ is a reduced $\calL$-query algorithm and $F_i$ maps homomorphically into $F_j$, then $t_i \geq t_j$.
\end{lemma}

\begin{proof}
    We need to show that 
    \begin{align*}
        \hom_\calL (F, G) &= \sum_{f \colon V(F) \to V(G)} \prod_{uv \in E(F)} \pi_G(f(u)f(v)) \\ 
        &\overset{!}\geq \sum_{f \colon V(F') \to V(G)} \prod_{uv \in E(F')} \pi_G(f(u)f(v))= \hom_\calL (F', G).
    \end{align*}
    In lattice semirings, addition is the same as taking the supremum. Hence, it suffices to argue that for any mapping $f' \colon V(F') \to V(G)$ there is a mapping $f \colon V(F) \to V(G)$ such that
    \begin{align}
        \prod_{uv \in E(F)} \pi_G(f(u)f(v))
        \geq \prod_{uv \in E(F')} \pi_G(f'(u)f'(v)).  \tag{$*$}    
    \end{align}
    To this end, let $g \colon F \to F'$ be a homomorphism (which exists by assumption). We claim that for any $f' \colon V(F') \to V(G)$, we can choose $f$ as $f' \circ g$. Clearly, this is a mapping from $V(F)$ into $V(G)$. Because $g$ is a homomorphism, we have $\{ f (u)f (v) \mid uv \in E(F) \} \subseteq \{ f' (u)f' (v) \mid uv \in E(F') \}$, and because multiplication (i.e. taking the infimum) is decreasing in lattice semirings, the above inequality ($*$) follows.
\end{proof}

\begin{theorem} \label{thm:queryAlgoLattices}
    \leanTwo{LatticeWeakPreservation}
    Let $\calL, \calL'$ be lattice semirings, $h \colon \calL \to \calL'$ be a surjective homomorphism, and $\calC$ be an $\calL$-class such that $(\calC,h)$ satisfies the weak closure property. Then any reduced $\calL$-query algorithm that recognises $\calC$ is preserved by $h$.
\end{theorem}

\begin{proof}
    Let $\calL$ and $\calL'$ be lattice semirings and $h \colon \calL \to \calL'$ be a semiring homomorphism. Let further $\calC$ be a class of $\calL$-graphs such that $h(\calC)$ is $\homind{\calL'}$-closed, let $(\calF, X)$ be a reduced $\calL$-query algorithm for $\calC$, and $\calC'$ be the class of $\calL'$-graphs defined by the $\calL'$-query algorithm $(\calF, h(X))$. 
    Because $\calL$ is a lattice semiring, so, in particular, both addition and multiplication are idempotent in $\calL$, we can assume without loss of generality that every pattern in $\calF$ contains at least one edge but no multiedges: Removing empty graphs from $\calF$ and projecting $X$ accordingly, and identifying all parallel edges in patterns of $\calF$ will not change the recognised $\calL$-graph class.
    We need to show that $\calC' = h(\calC)$. Due to \cref{lem:queryAlgoEasyDirection}, it suffices to argue that $\calC' \subseteq h (\calC)$. Hence, fix some $G \in \calC'$, and let $\tup t \in X$ be such that $\hom_{\calL'} (\calF, G) = h (\tup{t})$. We construct an $\calL$-graph $G'$ such that (1) $\hom_{\calL}(\calF, G') = \tup t$ and (2) $h(G') \homind{\calL'} G$. This is sufficient to infer $G \in h (\calC)$ because (1) implies $G' \in \calC$, i.e. $h (G') \in h(\calC)$, which yields $G \in h (\calC)$ by (2) and $\homind{\calL'}$-closedness of $h (\calC)$. 
    To this end, fix some mapping $h^* \colon \calL' \to \calL$ such that $h \circ h^* =\id_{\calL'}$,
    and let $\calL'_{G}$ be the sublattice of $\calL'$ that is generated by $\img (\pi_G) \cup \{0,1\}$. Because $G$ is finite, so is $\calL_G'$ due to distributivity of $\calL'$. In order to define $G'$, we make use of the linear extensions of $\calL_G'$.
    For any such linear extension $\preceq$, we consider the map $g_\preceq \colon \calL_G' \to \calL_G', s \mapsto \bigsqcap \{t \in \calL_G' \mid s \preceq t\}$. The infimum in this definition refers to the partial order $\leq$ that induces $\calL_G'$ and not the linear extension $\preceq$, which is why we will always have $g_\preceq (s) \leq s$, but not necessarily $g_\preceq (s) = s$. Now $G'$ is the disjoint union of several copies of the graphs in $\calF$ and of $G$, in which we only modify the annotations (recall that the patterns in $\calF$ are unannotated and $G$ is an $\calL'$-graph). Firstly, for each $i \in [k]$, it contains a copy $F_i[t_i]$ 
    of $F_i$ in which every edge is annotated by $t_i$. Secondly, for each linear extension $\preceq$ of $\calL_G'$, we include a copy $G[\preceq]$ of $G$, where every $s$-annotation is replaced with $\bigsqcap \{t \in h^*(\img(\pi_G)) \cup \tup t \mid h(t) \geq g_\preceq (s) \}$.

    We first verify that $\hom_{\calL}(\calF, G') = \tup t$. To this end, let $i \in [k]$. 
    There is a copy of $F_i$ in $G'$, and the mapping assigning every vertex of $F_i$ its copy inside $G'$ must evaluate to $t_i^{e_i} = t_i$ where $e_i \coloneqq |E(F_i)|$. Hence, $\hom_{\calL} (F_i, G') \geq t_i$. 
    To conversely establish $\hom_{\calL} (F_i, G') \leq t_i$, note that,
    by \cref{lem:DependenciesInbetweenPatterns}, all homomorphisms into a copy of some $F_j[t_j]$ evaluate to at most $t_i$. 
    It remains to show that this is also true for homomorphisms into the subgraphs $G[\preceq]$ (recall that addition is the same as the supremum).
    So fix a linear extension $\preceq$ and a homomorphism $f \colon F_i \to G[\preceq]$. Let $f' \colon F_i \to G$ be the corresponding homomorphism into $G$. 
    We know that $\hom_{\calL'} (F_i, G) = h (t_i)$ and hence $\bigsqcap \{ \pi_G (f'(u),f'(v)) \mid uv \in E(F_i)\} \leq h(t_i)$ $(*)$. Now fix $uv \in E(F_i)$ such that $\pi_G (f'(u),f'(v)) \preceq \pi_G (f'(u'),f'(v'))$ for all $u'v' \in E(F_i)$. We have 
    $$g_\preceq (\pi_G (f'(u),f'(v))) \overset{\text{def}}= \bigsqcap \underbrace{\{ s \in \calL_G' \mid \pi_G (f'(u),f'(v)) \preceq s\}}_{\supseteq \{ \pi_G (f'(u),f'(v)) \mid uv \in E(F_i)\}} \overset{*}\leq h(t_i).$$ By definition of the annotations in $G[\preceq]$, the above inequality yields $$\pi_{G[\preceq]} (f(u)f(v)) \overset{\text{def}}= \bigsqcap \underbrace{\{t \in h^*(\img(\pi_G)) \cup \tup t \mid h(t) \geq g_\preceq (\pi_G (f'(u),f'(v)))\}}_{\ni t_i} \leq t_i.$$
    Overall, we can conclude that $f$ evaluates to at most $t_i$ as desired.
    Having verified $\hom_{\calL}(\calF, G') = \tup t$, it remains to show that $h(G') \homind{\calL'} G$. 
    To this end, we first note that annotations can only decrease when constructing $h(G[\preceq])$, for any linear extension $\preceq$, from $G$ (we denote this fact by $h(G[\preceq]) \leq G$):

    By definition, an $s$-edge in $G$ corresponds to an $\bigsqcap T$-annotation in $G[\preceq]$ where $T \coloneqq \{ t \in h^*(\img(\pi_G)) \cup \tup t \mid h(t) \geq g_{\preceq} (s) \}$. Being finite, $T$ commutes with $h$. Because $g_{\preceq} (s) \leq s$, we have $h^*(s) \in T$ and thus $s \in h(T)$. Hence, the annotation of the corresponding edge in $h(G[\preceq])$ is $h(\bigsqcap T) = \bigsqcap h(T) \leq s$ as claimed.
    Fix some arbitrary pattern graph $F$. By \cref{lem:connectedPatternsSuffice}, we may assume that $F$ is connected. We need to show that $\hom_{\calL'} (F, h (G')) = \hom_{\calL'} (F, G)$. We first argue that $\hom_{\calL'} (F, h (G')) \leq \hom_{\calL'} (F, G)$.  Monotonicity (\cref{lem:Monotonicty}), together with $h(G[\preceq]) \leq G$, implies that no homomorphism into some $h(G[\preceq])$ can exceed the evaluation of the corresponding homomorphism into $G$. It may be that $F$ admits a homomorphism $g$ into some $F_i$, and hence a homomorphism into $F_i[h(t_i)]$ evaluating to $h(t_i)$. But in that case, we know by \cref{lem:DependenciesInbetweenPatterns} that $\hom_{\calL'} (F, G) \geq \hom_{\calL'} (F_i, G) = h(t_i)$,
    and overall we can conclude that $\hom_{\calL'} (F, h (G')) \leq \hom_{\calL'} (F, G)$. It remains to argue that $\hom_{\calL'} (F, h (G')) \geq \hom_{\calL'} (F, G)$ holds as well. Let $f$ be a homomorphism from $F$ into $G$ that evaluates to $s \in \calL'$. We construct a linear extension $\preceq$ such that the corresponding homomorphism $f'$ into $h(G[\preceq])$ evaluates at least to $s$. Let $\preceq$ be a linear extension, in which $t \preceq s$ for all $t \not\geq s$, which exists by \cref{lem:LinExtensionWithMax}. In this case, we know that $g_{\preceq} (s) = s$. For $uv \in E (F)$ it holds that $\pi_G (f(u)f(v)) \geq s$, implying $g_\preceq (\pi_G (f(u)f(v))) \geq g_{\preceq}(s) = s$.
    Therefore, we know that $\pi_{h(G[\preceq])} (f'(u)f'(v))$ has the form $h(\bigsqcap T)$ for some finite set $T$ such that $h(t) \geq g_{\preceq} (\pi_G (f(u)f(v))) \geq s$ for all $t \in T$. Hence, also $h(\bigsqcap T) = \bigsqcap h(T) \geq s$ and overall we obtain $\bigsqcap_{uv \in E(F)} \pi_{h(G[\preceq])} (f'(u)f'(v)) \geq s$ and thus $\hom_{\calL'}(F, h(G')) \geq \hom_{\calL'}(F, G)$.

\end{proof}

\subsection{Counterexamples}

Having established our positive results, we now turn to the counterexamples illustrating that query algorithms are not preserved under arbitrary homomorphisms.

\paragraph*{When the weak closure is not enough} We begin by showing that our main result \cref{thm:mainPreservationResult} generally breaks if we assume just the weak instead of strong closure condition.

\begin{proposition}
\label{prop:counterexampleWeakClosure}
\leanTwo{WeakClosureCounterexample}
Let $Y = \{Y_i \mid i \in \bbN\}$ be a countably infinite set of variables. 
Let $h \colon \bbN[Y] \to \Bool$ be the semiring homomorphism with $\ker(h) = \{0\}$. 
There exists an $\bbN[Y]$-class $\calC$ such that $(\calC, h)$ satisfies the weak closure condition but there is a reduced query algorithm for $\calC$ which is not preserved by $h$.
\end{proposition}
\begin{proof}
We do not explicitly construct $\calC$, but rather specify $h(\calC)$. We want $h(\calC)$ to be the class of all loop-free and triangle-free Boolean graphs that contain a $5$-cycle. Denote this class as $\Gg_{C_5}$.
To verify the weak closure condition, we have to check that this class is closed under $\equiv^{\Bool}$, that is, homomorphic equivalence: Let $G \in \Gg_{C_5}$ and let $H$ be such that $G \equiv^{\Bool} H$. Then $H$ does not have a loop because $G$ is loop-free and $H$ maps homomorphically to $G$. Also, $H$ does not contain a triangle because triangles can only be mapped to loops or triangles under a homomorphism, and $G$ contains neither. Then, because $G$ maps homomorphically to $H$, $H$ must contain a $5$-cycle because $G$ contains one and a $5$-cycle can only be mapped to a loop, a triangle or a $5$-cycle, and $H$ does not contain the first two. Thus, $H \in \Gg_{C_5}$, which is what we had to show.

Next, we define an $\bbN[Y]$-query algorithm $(\calF, X)$ in such a way that for the class $\calC$ recognised by it, we have $h(\calC) = \Gg_{C_5}$, but $(\calF, h(X))$ accepts the Boolean triangle graph, even though it is not in $h(\calC) = \Gg_{C_5}$. Let $\calF = (F_1, C_5)$ where $F_1$ consists of a single vertex with a loop and $C_5$ is the $5$-cycle. Every tuple in $X$ will be $0$ in the first component, so as to forbid loops. To define the set of accepted values in the second component, let $P \subseteq \bbN[Y]$ be the set consisting of all non-zero $\bbN$-linear combinations of degree-$5$ homogeneous multilinear polynomials in which every monomial has coefficient $10$.
That is, a polynomial is in $P$ if, and only if, each of its monomials is a product of exactly $5$ different variables from $Y$ and its coefficient is a multiple of $10$.
Let $X \coloneqq \{0\} \times P$. 
From this definition, we can infer the following 
\begin{claim}
Let $G$ be any $\bbN[Y]$-graph. Then $\hom_{\bbN[Y]}(\calF, G) \in X$ implies that $h(G) \in \Gg_{C_5}$. If $G$ additionally satisfies that every edge annotation is a single variable from $Y$, and no two edges share the same variable, then $h(G) \in \Gg_{C_5}$ implies $\hom_{\bbN[Y]}(\calF, G) \in X$.
\end{claim}
\begin{claimproof} 
Assume that $\hom_{\bbN[Y]}(\calF, G) \in X$.
 As already said, the existence of a loop in $G$ is ruled out by the first component of $X$. Moreover, if $G$ contains a triangle, then the polynomial $\hom_{\bbN[Y]}(C_5, G)$ contains at least one monomial in which a variable has exponent greater than $1$, or whose degree is $0$; this monomial is generated by a homomorphism that folds the $5$-cycle onto the triangle (if all edges in the triangle are annotated with a constant polynomial, then the degree of the generated monomial is $0$, otherwise, there appears a variable with exponent $>1$).
 However, such a polynomial is not in $P$ by definition. It remains to show that $G$ contains a $5$-cycle. But this is clear because $\hom_{\bbN[Y]}(C_5, G) \in P$ and $0 \notin P$. Thus, there must be a homomorphism from $C_5$ into $G$, and since $G$ does not contain a loop or a triangle, this means that $G$ contains a $5$-cycle. Hence, $h(G) \in \Gg_{C_5}$ (noting that $\ker(h) = \{0\}$, so $h(G)$ has all the non-zero edges of $G$).
 Conversely, assume now that $h(G) \in \Gg_{C_5}$ and in $G$, every edge is annotated with a different variable.
 Since $G$ is loop-free, it remains to verify that $\hom_{\bbN[Y]}(C_5, G) \in P$. Here we use that every edge of $G$ is labelled with a different variable so that the polynomial $\hom_{\bbN[Y]}(C_5, G)$ contains one multilinear monomial of degree $5$ for every $5$-cycle in $G$. The coefficient $10$ is generated because $|\Aut(C_5)| = 10$, so the number of homomorphisms from $C_5$ onto each $5$-cycle is always a multiple of $10$.
\end{claimproof}
From the claim it follows that if $\calC$ is defined as the class recognised by $(\calF, X)$, then indeed, $h(\calC) = \Gg_{C_5}$. However, $(\calF, h(X))$ also accepts the triangle because $h(X) = \{(0,1)\}$, and the triangle admits a homomorphism from the $5$-cycle. Therefore, $(\calF, h(X))$ does not recognise the class $h(\calC)$, so $h$ does not preserve the query algorithm~$(\calF, X)$. Finally, note that the algorithm $(\calF, X)$ is also reduced because every $p \in P$ can be realised as the $\bbN[Y]$-homomorphism count from $C_5$ -- simply take for $G$ a disjoint union of copies of $C_5$ with appropriate edge annotations.
\end{proof}

\paragraph*{Failure of preservation when $\Semi'$ is not a lattice}

Finally, we show that \cref{thm:mainPreservationResult} indeed depends on $\Semi'$ being a lattice, that is, can fail for stronger right hand side semirings. As already discussed, because of \cref{prop:preservationRIghtInverse}, in order to obtain a counterexample $h \colon \Semi \to \Semi'$ to the preservation theorem, we have to set it up so that $h$ does not have a right inverse homomorphism. We use $\Semi' = \bbZ[i]$ for this, the ring of formal integer polynomials in $i$, where $i^2 = -1$. Since $\Semi'$ has the MPSP, we can exploit our previous result \cref{thm:mainLovaszSection}, stating that $\equiv^{\Semi'}$ is as fine as isomorphism.

\begin{proposition}
\label{prop:counterexampleStrongSemirings}
\leanTwo{StrongSemiringCounterexample}
Let $h \colon \bbZ[x] \to \bbZ[i]$ be the ring homomorphism that maps $x$ to $i$, i.e., $h(\sum a_j \cdot x^j) = \sum a_j \cdot i^j$ for all polynomials $\sum a_j \cdot x^j \in \bbZ[x]$.
There exists a reduced query algorithm $(\calF,X)$ that recognises a class $\calC$ of $\bbZ[x]$-graphs such that $(\calC,h)$ satisfies the strong closure property but $(\calF,h(X))$ does not recognise $h(\calC)$.
\end{proposition}
\begin{proof}
First note that $\bbZ[i]$ embeds into $\bbQ[i] = \{ a+ bi \mid a,b \in \bbQ \}$, which is a field of characteristic $0$. Therefore, by \cref{lem:characterisationsOfEmbeddability} and \cref{thm:mainLovaszSection}, the relation $\homind{\bbZ[i]}$ is isomorphism. 
Hence, a pair $(\calC,h)$ satisfies the strong closure condition if $\calC$ is closed under the relation $\sim$ defined by $G \sim H \iff h(G) \cong h(H)$. 
Let $\calF = (F)$, where $F$ is the graph with one vertex and a double loop. We now define the set of accepted homomorphism values $X$ via an inductive process that will ensure that the class recognised by $(\calF, X)$ is $\sim$-closed. 
Let $X_0 \coloneqq \{0\}$ and let $\calC_0$ be the class of $\bbZ[x]$-graphs that is recognised by the query algorithm $(\calF, X_0)$. 
The inductive step of the definition of the algorithm is 
\[
X_{k+1} \coloneqq \{ p(x) \in \bbZ[x] \mid \text{ there exist graphs } G \sim H \text{ s.t.\ } H \in \calC_k, p(x) = \hom_{\bbZ[x]}(F,G) \}.
\]
These are precisely the homomorphism counts from $F$ into the graphs in the $\sim$-closure of $\calC_k$. Then $\calC_{k+1}$ is defined as the class of $\bbZ[x]$-graphs that is recognised by the query algorithm $(\calF, X_{k+1})$.
Finally, let $X \coloneqq \bigcup_{k \in \bbN} X_k$, and let $\calC$ be the class recognised by $(\calF, X)$. 
We now analyse the structure of the sets $X_{k+1}$ defined as above.
\begin{claim}
\label{claim:description_of_X}
For each $k \geq 0$,
\begin{align*}
X_{k+1} \subseteq \Big\{ p(x) \in \bbZ[x] \mid &\text{ there exists } m \in \bbN, t_1, \dots, t_m \in \ker(h), s_1, \dots, s_m \in \bbZ[x] \text{ s.t.\ } \\
&p(x) = \sum_{j \in [m]} (s_j + t_j)^2 \text{ and } \Big( \sum_{j \in [m]} s_j^2 \Big) \in X_k  \Big\}.
\end{align*}
\end{claim}
\begin{claimproof}
    Fix a $k \geq 0$. Let $G \sim H$ such that $H \in \calC_k$. Let $m \coloneqq |V(H)| = |V(G)|$ and let $s_1, \dots, s_m$ be the annotations of the loops of the vertices of $H$. Because $h(G) \cong h(H)$, the annotations $s'_1, \dots, s'_m$ of the corresponding loops in $G$ satisfy $h(s'_j) = h(s_j)$ for each $j \in [m]$. 
    This means that $t_j \coloneqq (s'_j - s_j) \in \ker(h)$ for each $j \in [m]$. 
    Then $\hom_{\bbZ[x]}(F,G) = \sum_{j \in [m]} (s_j+t_j)^2$ and $\hom_{\bbZ[x]}(F,H) = \sum_{j \in [m]} s_j^2$. The latter homomorphism count is in $X_k$ because $H \in \calC_k$, which is the class that is recognised by $(\calF, X_k)$.
\end{claimproof}

We can use this to prove an invariant that the polynomials in $X$ satisfy.
First of all, note that the polynomials in $\ker(h)$ are precisely those that have $i$ as a root. These are exactly the polynomials in $\bbZ[x]$ that are divisible by $(x^2+1)$, so this criterion characterises the kernel of $h$.
\begin{claim}
\label{claim:invariant_for_X}
For every $p(x) \in X$, it holds that
\[
p(x) \equiv 2q(x) \cdot (x^2+1) \mod (x^2 +1)^2
\]
for some $q(x) \in \bbZ[x]$.
\end{claim}
\begin{claimproof}
The claim is proved for all $X_k$ by induction on $k \in \bbN$. For $X_0 = \{0\}$, the claim is obviously true with $q(x) \coloneqq 0$.
Assume the claim holds for $X_k$. Let $p(x) \in X_{k+1}$ be arbitrary. By Claim \ref{claim:description_of_X}, $p(x) = \sum_{j \in [m]} (s_j + t_j)^2$ for some polynomials $s_1, \dots, s_m \in \bbZ[x], t_1, \dots, t_m \in \ker(h)$ such that $\Big( \sum_{j \in [m]} s_j^2 \Big) \in X_k$. Considering this modulo $(x^2 +1)^2$, we get
\begin{align*}
\sum_{j \in [m]} (s_j + t_j)^2 &= \sum_{j \in [m]} (s_j^2 + 2s_jt_j+ t_j^2)\\
&\equiv 2q(x) \cdot (x^2+1) + \sum_{j \in [m]} (2s_jt_j+ t_j^2) \mod (x^2 +1)^2 \\
&\equiv 2q(x) \cdot (x^2+1) + \sum_{j \in [m]} 2s_jt_j \mod (x^2 +1)^2
\end{align*}
The first congruence modulo $(x^2 +1)^2$ is the induction hypothesis applied to $\Big( \sum_{j \in [m]} s_j^2 \Big) \in X_k$, and $q(x)$ is the polynomial obtained from it. The second congruence is due to the fact that every polynomial in $\ker(h)$ is divisible by $(x^2+1)$ and hence $t_j^2$ vanishes modulo $(x^2 +1)^2$. 
Now the expression $2s_jt_j$ is divisible by $2(x^2+1)$, again because $t_j \in \ker(h)$. Thus, there is a polynomial $q'(x)$ such that 
\[
2q(x) \cdot (x^2+1) + \sum_{j \in [m]} 2s_jt_j \mod (x^2 +1)^2 \equiv 2q'(x) \cdot (x^2+1) \mod (x^2 +1)^2.
\]
This shows the invariant for $X_{k+1}$.
\end{claimproof}
Now with this we can prove that the query algorithm $(\calF, h(X))$ accepts a graph that is not in $h(\calC)$.
Let $B$ be the $\bbZ[i]$-graph that has two vertices, each with a loop, one of which is annotated with $i$, and the other with $1$.
Then $\hom_{\bbZ[i]}(F,B) = i^2 +1 = 0$. By construction of $X$, we have $0 \in X$, so $h(0) = 0 \in h(X)$, and thus, the query algorithm $(\calF, h(X))$ accepts $B$. However, we can argue that there is no graph $A \in \calC$ such that $h(A) = B$, so $B \notin h(\calC)$: Indeed, if $h(A) = B$, then $A$ has two vertices, and the annotations of the (potentially existing) loops of these vertices are of the form $x+k(x)$ and $1+k'(x)$ for polynomials $k(x), k'(x) \in \ker(h)$. 
Then $\hom_{\bbZ[x]}(F,A) = (x+k(x))^2+(1+k'(x))^2$. However, it can be checked that no polynomial of this form satisfies the invariant from Claim \ref{claim:invariant_for_X}:
Since every polynomial in $\ker(h)$ is divisible by $(x^2+1)$, we have:
\begin{align*}
(x+k(x))^2+(1+k'(x))^2 &= x^2 +2k(x)x + k(x)^2+1+2k'(x)+k'(x)^2 \\
&\equiv x^2+1 + 2(k(x)x+k'(x)) \mod (x^2 +1)^2
\end{align*}
Again, $k(x)$ and $k'(x)$ are both divisible by $(x^2+1)$. Thus, there are two cases: If $k(x)x+k'(x)$ is also divisible by $(x^2+1)^2$, then the expression is equal to $x^2+1 \mod (x^2+1)^2$. Else, if $k(x)x+k'(x)$ is not divisible by $(x^2+1)^2$, then the expression can be written as $x^2+1 + 2q(x) \cdot (x^2+1)  \mod (x^2+1)^2$, for some polynomial $q(x)$. In either case, the remainder modulo $(x^2+1)^2$ is not of the form $2q(x) \cdot (x^2+1)$, as required by the invariant from the claim.
Hence, for each $A \in h^{-1}(B)$, $\hom_{\bbZ[x]}(F,A) \notin X$ and $A \notin \calC$.
\end{proof}

\section{Conclusion}

Our semiring perspective on homomorphism counting and logic introduces a general framework that allows us to interpolate between classical first-order logic and counting logic in a syntactically uniform way. 
We have used this in order to fully classify the relationship between $\Semi$-homomorphism indistinguishability and the expressive power of different fragments of FO with $\Semi$-semantics, as well as to answer the question in which semirings $\Semi$ it is possible to identify graphs up to isomorphism in this way. 
Our findings lead to the general conclusion that the power of different logical atoms and connectives can be modelled very precisely by algebraic properties of $\Semi$. For example, $\Semi$ being cancellative and torsion-free is equivalent to the collapse of $\Semi$-FO to its existential positive fragment. 

Some fine-grained aspects of this picture remain as interesting questions for future research: For example, \cref{thm:mainResultDvorakSection} \ref{thm:mainResultDvorakSection:third} shows that cancellativity of $\Semi$ is sufficient for the translation of existential positive formulas with $\neq$-atoms into $\Semi$-homomorphism counts. We do not know if this algebraic property is also necessary for this, but we suspect the answer is yes.

Another question concerns the power of negation in front of relational atoms. Throughout the paper, we have disallowed such negated atoms (except negated equalities). We justified this choice with \cref{lem:countingLogicEquivalentToNLogic}, which effectively says that standard counting logic does not distinguish more graphs than positive counting logic. However, note that for FO \emph{without counting}, allowing negation does increase its distinguishing power.
We believe that this difference should again have a natural explanation in terms of the algebraic properties of $\bbN$ and $\Bool$. Indeed, $\bbN$ has the MPSP, so \cref{thm:main1Informal} \ref{thm:main1Informal:first} and \ref{thm:main1Informal:fourth} together imply that all non-isomorphic graphs can already be distinguished in \emph{existential positive} FO over $\bbN$. We ask whether the MPSP is also necessary for this collapse to the positive fragment. It may well be that there is another natural semiring property in between the MPSP and being torsion-free and cancellative, which is already sufficient for the simulation of negated relational atoms by positive formulas. 
Generally, it is an interesting question whether our classification extends to other  intermediate classes of semirings between the ones that embed into rings, $\bbQ$-algebras and fields of characteristic $0$. For example, how would the picture change if we studied semirings that map homomorphically (as opposed to embed) into these algebraic structures? Do such semirings also exhibit interesting behaviour with respect to logic and homomorphism counts?

Finally, on the topic of class axiomatisations in different semirings, there are also many more questions to be studied. We have only investigated the natural but somewhat restricted model of homomorphism query algorithms, not general (potentially infinite) first-order axiom systems. Secondly, while we did obtain a fairly general understanding of when collapses between ``strong'' and ``weak'' semirings occur, a complete characterisation remains open. Especially interesting is the related question of whether a result in the style of classical homomorphism preservation theorems can be established for fragments of counting logic: Might it be the case that counting-logic axiomatisations of homomorphism-closed classes can always be replaced by first-order sentences without counting? This is related to the question of $\bbN$ versus $\Bool$ in query algorithms, but harder to attack because it is not clear that it suffices to consider a fixed finite set of pattern graphs in this scenario.

\printbibliography

\newpage

\begin{appendix}

\section{Semiring Properties and Embeddability} \label{app:embeddability}

\TorsionAndCancCounterexPropToPowers*

    \begin{proof}
        \begin{enumerate}[(1)]
            \item Suppose that $n*s=n*t$. We prove the stronger statement that for all $m,k,m',k'\in \Nat$ with $m+k=m'+k'$, it holds that $n * (s^mt^k) = n* (s^{m'} t^{k'})$.
            To this end, note that for $m,k \in \Nat$, we have
            \[
            n * (s^{m+1}t^k) = s^m t^k \underbrace{(s+ \dots +s)}_{n * s} = s^m t^k \underbrace{(t+ \dots +t)}_{n * t} = n * (s^{m}t^{k+1}).
            \]
            This implies the claim inductively as we can shift exponents from $s$ to $t$ (or vice versa) one after another.

        \item By induction on $k$, we first prove the following auxiliary claim.
        \begin{claim} \label{claim:CancelPowers}
            It holds that $(t+u)^{k+1} = t^{k+1} + u \sum_{0 \leq i \leq k} t^i(t+u)^{k-i}$ for all $k \in \bbN$.
        \end{claim}
        \begin{claimproof}
             For $k=0$, the right-hand side is $t^{1}+u\,t^0(t+u)^0=t+u$, which equals the left-hand side.
            Now let $k\in\bbN$ and assume the claim holds for $k$. Then
            \begin{align*}
            (t+u)^{k+2}
            &= t\,(t+u)^{k+1} + u\,(t+u)^{k+1}\\
            &\overset{\text{(IH)}}= t\Bigl(t^{k+1} + u\sum_{0\leq i\leq k} t^i(t+u)^{k-i}\Bigr) + u\,(t+u)^{k+1}\\
            &= t^{k+2} + u\sum_{0\leq i\leq k} t^{i+1}(t+u)^{k-i} + u\,t^0(t+u)^{(k+1)-0}\\
            &= t^{k+2} + u\Bigl(\sum_{1\leq j\leq k+1} t^{j}(t+u)^{(k+1)-j} + t^0(t+u)^{(k+1)-0}\Bigr)\\
            &= t^{k+2} + u\sum_{0\leq j\leq k+1} t^{j}(t+u)^{(k+1)-j}. \qedhere
            \end{align*}
        \end{claimproof}
        We use this claim to prove the statement in (2). Let $s,t,u\in\Semi$. Again, we prove the claim by induction on~$k$. The case $k=0$ is trivial, so fix some $k \in \Nat$ and suppose the claim is true for all $i \leq k$. We have
    \begin{align*}
        s^{k+1} + (t+u)^{k+1} \; &\overset{\substack{\text{Claim} \\\ref{claim:CancelPowers} }}= s^{k+1} + t^{k+1} + u \sum_{0 \leq i \leq k} t^i(t+u)^{k-i} \\
        &= t^{k+1} + s^{k+1} + u ( (t+u)^k +  \sum_{1 \leq i \leq k} t^i(t+u)^{k-i}) =: X.
    \end{align*}
    Now note that for each $i \in [k]$, we have 
    \begin{align*}
        (t+u)^k + t^i(t+u)^{k-i} &= (t+u)^{k-i} ((t+u)^i + t^i) \\
        &\overset{\text{(IH)}}= (t+u)^{k-i} ((t+u)^i + s^i) = (t+u)^{k} +  (t+u)^{k-i} s^i,
    \end{align*}
    implying 
    \begin{align*}
        X &= t^{k+1} + s^{k+1} + u ( (t+u)^k +  \sum_{1 \leq i \leq k} s^i(t+u)^{k-i}) \\
        &\overset{*}= t^{k+1} + s^{k+1} + u ( (s+u)^k +  \sum_{1 \leq i \leq k} s^i(s+u)^{k-i}) \\
        &= t^{k+1} + s^{k+1} + u (\sum_{0 \leq i \leq k} s^i(s+u)^{k-i}) \\
        &\overset{\substack{\text{Claim} \\\ref{claim:CancelPowers} }}= t^{k+1} + (s+u)^{k+1} \overset{*}= t^{k+1} + (t+u)^{k+1}.
    \end{align*}
    where $(*)$ is by the assumption that $s+u=t+u$.
        \end{enumerate}
    \end{proof}

\embeddability*

\begin{proof}

\begin{enumerate}[(1)]
    \item ($\Leftarrow$) Let $f\colon\Semi\to R$ be an embedding into a ring. If $a+c=b+c$, then $f(a)+f(c)=f(b)+f(c)$; subtracting $f(c)$ in $R$ gives $f(a)=f(b)$, and injectivity gives $a=b$.

($\Rightarrow$) Let $\Semi$ be cancellative. We construct the \emph{Grothendieck ring} $K$ of $\Semi$.
Equip $\Semi\times\Semi$ with componentwise addition and with the multiplication
\[
  (a,b)\cdot(c,d) = (ac+bd,\; ad+bc).
\]
Being isomorphic to the monoid semiring $\Semi[C_2]$ of the cyclic group $C_2$ over $\Semi$ (every pair $(a,b)$ can be written as a formal sum $a+b\varepsilon$ with $\varepsilon^2=1$), this is a commutative semiring with identities $(0,0)$ and $(1,0)$.
Now define
\[
  (a,b)\sim(a',b') \quad:\Longleftrightarrow\quad a+b'=a'+b .
\]
This is an equivalence relation; reflexivity and symmetry follow right from the definition. Further, $\sim$ is transitive: if $a+b'=a'+b$ and $a'+b''=a''+b'$, then $(a+b'')+(a'+b')=(a''+b)+(a'+b')$, and cancellation gives $a+b''=a''+b$.
To argue that $\sim$ is a congruence, let $(a,b)\sim(a',b')$ and $(c,d)\in\Semi\times\Semi$. For addition, $a+b'=a'+b$ yields $(a+c)+(b'+d)=(a'+c)+(b+d)$, i.e. $(a,b)+(c,d) \sim (a',b') + (c,d)$. For multiplication, multiplying $a+b'=a'+b$ by $c$, multiplying $a'+b=a+b'$ by $d$, and adding gives
\[
  (ac+bd)+(a'd+b'c) = (a'c+b'd)+(ad+bc),
\]
that is, $(a,b)(c,d)\sim(a',b')(c,d)$. By commutativity this suffices to establish that $\sim$ is a congruence and hence that the quotient $K:=(\Semi\times\Semi)/{\sim}$ is also a commutative semiring. It remains to show that $K$ is a ring. To this end, write $a-b$ for the congruence class of $(a,b)$ and note that $(b-a)$ is additively inverse to $(a-b)$ as $(a-b)+(b-a) = (a+b)- (a+b)=0-0= 0^K$.

Let $\iota\colon\Semi\to K$, $\iota(a)=a-0$. It preserves $0$, $1$ and $+$, and it preserves multiplication because $(a-0)(b-0)=(ab+0\cdot 0)-(a\cdot 0+0\cdot b)=ab-0$.
It is injective, since $a-0=b-0$ means $a+0=b+0$.
So $\iota$ is an embedding. Note also that every element of $K$ has the form $\iota(a)-\iota(b)$.

\item ($\Leftarrow$) Let $f\colon\Semi\to A$ be an embedding into a $\bbQ$-algebra $A$, with structure homomorphism $q\colon\bbQ\to A$.
By \ref{lem:characterisationsOfEmbeddability:first}, $\Semi$ is cancellative.
Let $n\geq 1$ and $n*a=n*b$. Then $q(n)f(a)=n*f(a)=n*f(b)=q(n)f(b)$. Since $q(n)$ is invertible with inverse $q(1/n)$, we get $f(a)=f(b)$, and hence $a=b$.

($\Rightarrow$) Let $\Semi$ be cancellative and torsion-free, and let $\iota\colon\Semi\to K$ be the embedding from \ref{lem:characterisationsOfEmbeddability:first}.
First, $K$ is torsion-free: let $n\geq1$ and $x=\iota(a)-\iota(b)\in K$ with $n*x=0$. Then $\iota(n*a)=n*\iota(a)=n*\iota(b)=\iota(n*b)$, so $n*a=n*b$ by injectivity, hence $a=b$ and $x=0$.
Let $T=\{n*1_K : n\geq1\}$. This is a multiplicative subset of $K$, and it contains neither $0$ nor any zero divisor: since $1_K \neq 0$, torsion-freeness gives $n*1_K \neq 0$, and $(n*1_K)\,x = n*x = 0$ implies $x = 0$.
Let $T^{-1}K$ be the ring of quotients of $K$ with respect to $T$~\cite[Theorem~III.4.3]{Hungerford74}, with canonical ring homomorphism $\lambda\colon K\to T^{-1}K$.
By~\cite[Theorem~III.4.4]{Hungerford74}, $\lambda$ is injective and maps every element of $T$ to a unit.
Hence every $n*1$ with $n\geq 1$, and therefore also $-(n*1)$, is a unit in $T^{-1}K$, so the unique ring homomorphism $\mathbb{Z}\to T^{-1}K$ maps every nonzero integer to a unit.
Since $\bbQ$ is the field of fractions of $\mathbb{Z}$, the universal property~\cite[Theorem~III.4.5]{Hungerford74} yields a ring homomorphism $\bbQ\to T^{-1}K$.
So $T^{-1}K$ is a $\bbQ$-algebra, and $\lambda\circ\iota\colon\Semi\to T^{-1}K$ is an embedding.

\item ($\Leftarrow$)
Let $f\colon\Semi\to F$ be an embedding into a field $F$ of characteristic~$0$.
Let $M, N$ be finite multisets of elements of $\Semi$, and suppose that no $k\geq0$ distinguishes them. In particular, $M$ and $N$ have the same number of elements, because else, the exponent $k = 0$ would distinguish them. So let $n \coloneqq |M| = |N|$. We show that $M=N$. 
Since $f$ preserves sums and products, $\sum_{a\in M}f(a)^k=\sum_{b\in N}f(b)^k$ for all $k\geq0$.
Let $f(M) \coloneqq \lms u_1,\dots,u_n \rms$ and $f(N) \coloneqq \lms v_1,\dots,v_n \rms$.
Write $p_k$ for power sums and $e_k$ for elementary symmetric polynomials, with $e_0=1$.
Newton's identities
\[
  k\, e_k = \sum_{i=1}^{k}(-1)^{i-1}e_{k-i}\,p_i \qquad (1\leq k\leq n) 
\]
are identities in $\mathbb{Z}[x_1,\dots,x_n]$ and so hold in every commutative ring.
Since $p_i(u_1, \dots, u_n)=p_i(v_1, \dots, v_n)$ for all $i\geq1$ and $k*1_F$ is invertible in $F$ (recall that $F$ is of characteristic~$0$), induction on $k$ gives $e_k(u_1, \dots, u_n)=e_k(v_1, \dots, v_n)$ for $0\leq k\leq n$. Therefore
\[
  \prod_{i=1}^{n}(t-u_i) = \sum_{k=0}^{n}(-1)^k e_k(u_1, \dots, u_n)\,t^{n-k}
  = \sum_{k=0}^{n}(-1)^k e_k(v_1, \dots, v_n)\,t^{n-k} = \prod_{i=1}^{n}(t-v_i)
\]
in $F[t]$.
We show by induction on $n$ that this enforces $\lms u_1,\dots,u_n\rms =\lms v_1,\dots,v_n\rms$. The case $n=0$ is trivial. For $n\geq1$, substituting $t=u_1$ gives $\prod_i(u_1-v_i)=0$, so $u_1=v_j$ for some $j$, since $F$ has no zero divisors.
Hence, the factor $(t-u_1)$ appears on both sides of the equation $\prod_{i=1}^{n}(t-u_i) = \prod_{i=1}^{n}(t-v_i)$ and we can cancel it, since we are working in the integral domain $F[t]$.
This leaves us with $n-1$ elements on each side, and the induction hypothesis gives us that $\{\{u_2, \dots, u_n \}\} = \{\{v_1, \dots, v_n\}\} \setminus \{v_j\}$.
This induction shows that $f(M) = f(N)$. Since $f$ is injective, we conclude that also $M=N$, which is what we had to show.
\end{enumerate}

($\Rightarrow$)
Let $\Semi$ have the multiset power sum property. By \cref{lem:distinguishingImpliesCancellativityAndUnqiueInverses}, $\Semi$ must in particular be cancellative and can hence be embedded into its Grothendieck ring $K$. For simplicity, we identify $\Semi$ with its image under this embedding. In order to show that $K$, in turn, embeds into a field, namely its field of fractions, we need to verify that $K$ is an integral domain, i.e., that $K$ does not have zero divisors~\cite[Theorem~III.4.4]{Hungerford74}. To this end, we first establish multiplicative cancellativity.

\textbf{Multiplicative cancellativity.}
We show that if $ac=ad$ in $\Semi$, then $a=0$ or $c=d$.
Put $y=c-d\in K$, so that $ay=0$.
For $j\geq1$ we have $c^j-d^j=y\,q_j$ with $q_j=\sum_{r=0}^{j-1}c^rd^{j-1-r}$. Hence, for $i,j\geq1$, $a^i(c^j-d^j)=a^{i-1}(ay)q_j=0$.
By the binomial theorem in $K$, for $k\geq1$,
\[
  (a+c)^k-(a+d)^k=\sum_{i=0}^{k}\binom{k}{i}a^i\bigl(c^{k-i}-d^{k-i}\bigr)=c^k-d^k,
\]
since the summand for $i=k$ vanishes and so do those for $1\leq i\leq k-1$.
So $(a+c)^k+d^k=(a+d)^k+c^k$ in $K$, hence in $\Semi$, for all $k\geq1$, and thus $\{a+c,d\}=\{a+d,c\}$ by the MPSP.
Either $a+c=a+d$, which gives $c=d$ by cancellativity, or $a+c=c=0+c$, which gives $a=0$ by cancellativity. \\

\textbf{No zero divisors.}
Let $x=a-b$ and $y=c-d$ in $K$, with $a,b,c,d\in\Semi$, satisfy $xy=0$.
For $k\geq1$ we have $a^k-b^k=x\,p_k$ and $c^k-d^k=y\,q_k$ for suitable $p_k,q_k\in K$, so
\[
  (ac)^k+(bd)^k-(ad)^k-(bc)^k=(a^k-b^k)(c^k-d^k)=xy\,p_kq_k=0 .
\]
Hence $\{ac,bd\}=\{ad,bc\}$ by the MPSP, and there are two cases.

\emph{Case 1 ($ac=ad$ and $bd=bc$).} If $a\neq0$, multiplicative cancellativity gives $c=d$. If $a=0$, then either $b\neq0$, and multiplicative cancellativity applied to $bd=bc$ gives $c=d$, or $b=0=a$.

\emph{Case 2 ($ac=bc$ and $bd=ad$).} If $c\neq0$, multiplicative cancellativity applied to $ca=cb$ gives $a=b$. If $c=0$, then either $d\neq0$, and multiplicative cancellativity applied to $da=db$ gives $a=b$, or $d=0=c$.

In all cases $x=0$ or $y=0$. Together with $1\neq0$ in $K$, this shows that $K$ is an integral domain.

Altogether, $K$ can be embedded into the field $F$ of fractions of $K$. The composite $\Semi\to K\to F$ embeds $\Semi$ into $F$. To finally establish that $F$ is of characteristic~$0$, note that this is inherited from torsion-freeness of $\Semi$: since $1 \neq 0$, we have $n \cdot 1 \neq n \cdot 0 = 0$ for all $n \geq 1$.
\end{proof}

\section{Expressing Semiring Homomorphism Counts as Primitive Positive Formulas}

\label{sec:appendixComputeHomCounts}

\expressingHomCountsAsExistentialQuerys*
\begin{proof}
Let $T$ be a \emph{nice} rooted tree decomposition of $F$. That is, $T$ is a tree with a designated root whose nodes $u \in V(T)$ are associated with bags $\beta(u) \subseteq V(F)$ such that $|\beta(u)| \leq k+1$ for all $u \in V(T)$. The decomposition being \emph{nice} means that every internal node $u \in V(T)$ has one out of three types. It is either an \emph{introduce} node, a \emph{forget} node, or a \emph{join} node. A join node $u$ has exactly two children whose bags are equal to $\beta(u)$. An introduce node $u$ has a unique child $t$, and it holds $|\beta(u) \setminus \beta(t)| = 1$. A forget node $u$ has a unique child $t$ and it holds $|\beta(t) \setminus \beta(u)| = 1$. We can assume that leaf bags are not empty. A nice tree decomposition of $F$ with width $k$ exists, see \cite{DiazST02}. We assume w.l.o.g.\ that its root bag is empty. 
In a nice tree decomposition of $F$, we may associate with each multiedge $e \in E(F)$ a designated node $u(e) \in V(T)$, say, the lowest forget node at which an endpoint of $e$ is forgotten.  

By induction over the structure of $T$, we define for each $u \in V(T)$ a formula $\phi_u(x_1, \dots, x_\ell)$, with $\ell \leq k+1$ being the size of the bag $\beta(u)$, such that for every $\Semi$-graph $G$ and every tuple $b_1, \dots, b_\ell \in V(G)$, 
$\pi_G\llb \phi_u(\bar{b}) \rrb = \hom_{\Semi}(F_u[\bar{a}], G[\bar{b}])$. Here, $F_u$ and $\bar{a}$ are determined by $T$ as follows. Let $T_u$ denote the subtree of $T$ rooted at $u$.
The graph $F_u$ is the labelled subgraph of $F$ with $V(F_u) \coloneqq \bigcup_{s \in T_u} \beta(s)$, and $E(F_u)$ consists of all multiedges $e \in E(F)$ whose associated node $u(e)$ is in $V(T_u)$.
The labels $a_1, \dots, a_\ell$ in $F_u$ sit exactly on the vertices in $\beta(u)$.
We go through all cases of the induction.
\begin{description}
\item[Base case: $u \in V(T)$ is a leaf.] Let $\bar a = a_1, \dots, a_\ell$ be the vertices in $\beta(u) \neq \emptyset$. A leaf is not a forget node, so $E(F_u[\bar a]) = \emptyset$. 
Thus for any $\Semi$-graph $G$ and any $\bar b \subseteq V(G)^\ell$, we have 
\[
\hom_{\Semi}(F_u[\bar{a}], G[\bar{b}]) = 1.
\]
Hence, we just set
\[
\phi_u(x_1, \dots, x_\ell) \coloneqq x_1 = x_1, 
\]
which evaluates to $1 \in \Semi$ for any assignment to the variables.
\item[Inductive case: $u$ is a forget node.] Let $t$ be the unique child of $u$. We have $\beta(u) = \beta(t) \setminus \{v\}$ where $v \in \beta(t)$ is a labelled vertex. W.l.o.g.\ we can assume that its label is $\ell+1$. Let $E_u$ be the multiset of edges $e \in E(F)$ with $u(e) = u$. By definition of $u(e)$, every edge in $E_u$ is incident to $v$, the vertex that is being forgotten at $u$.
Then we let 
\[
\phi_u(x_1, \dots, x_\ell) \coloneqq \exists x_{\ell+1} \Big( \phi_t(x_1, \dots, x_{\ell+1}) \land \bigwedge_{a_ia_{\ell+1} \in E_u} Ex_ix_{\ell+1} \Big).
\]
This has the desired semantics in any $\Semi$-graph $G$. Let $\bar{a} \in V(F_t)^{\ell+1}$ be an enumeration of $\beta(t)$ and let $\bar{b} \in V(G)^{\ell}$. Then we have
\begin{align*}
\pi_G \llb \phi_u(\bar{b}) \rrb &= \sum_{b_{\ell+1} \in V(G)} \pi_G \llb \phi_t(\bar{b} b_{\ell+1}) \land \bigwedge_{a_ia_{\ell+1} \in E_u} Eb_ib_{\ell+1}  \rrb \\
&= \hom_{\Semi}(F_u[\bar a_{\setminus(\ell+1)}], G[\bar b]).
\end{align*}
The last equality holds because $F_u[\bar a_{\setminus(\ell+1)}]$ arises from $F_t[\bar a]$ by adding the edges in $E_u$ and then removing the label $a_{\ell+1}$.
\item[Inductive step: $u$ is an introduce node.] Let $t$ be the child of $u$. Let $v \in V(F)$ be the unique vertex in $\beta(u) \setminus \beta(t)$, and let its label be $a_{\ell+1}$. Let $\bar a = a_1, \dots, a_{\ell+1}$. 
The graph $F_u[\bar a]$ is the disjoint union of $F_{t}[\bar a_{\setminus (\ell+1)}]$ with the isolated labelled vertex $v$. 
Hence, the correct formula that expresses $\hom_{\Semi}(F_u[\bar a], -)$ is:
\[
\phi_u(x_1, \dots, x_{\ell+1}) \coloneqq \phi_t(x_1, \dots, x_{\ell}).
\]
\item[Inductive step: $u$ is a join node.] Let the two children of $u$ be $t_1, t_2$ with $\beta(u) = \beta(t_1) = \beta(t_2)$. Thus, the graphs $F_{u}, F_{t_1}, F_{t_2}$ all have the same labels $a_1, \dots a_\ell$. In this case we let
\[
\phi_u(x_1, \dots, x_\ell) \coloneqq \phi_{t_1}(x_1, \dots x_\ell) \land \phi_{t_2}(x_1, \dots, x_\ell).
\]
Then
\begin{align*}
\pi_G \llb \phi_u(\bar{b}) \rrb &= \pi_G \llb \phi_{t_1}(\bar{b}) \rrb \cdot \pi_G \llb \phi_{t_2}(\bar{b}) \rrb  = \hom_{\Semi}(F_{t_1}[\bar{a}],G[\bar{b}]) \cdot \hom_{\Semi}(F_{t_2}[\bar{a}],G[\bar{b}])\\
&= \hom(F_{u}[\bar{a}],G[\bar{b}]).
\end{align*}
The last equality is due to \cref{lem:graphProducts} and the fact that in a join-node, it holds that $F_u[\bar{a}] = F_{t_1}[\bar{a}] \cdot F_{t_2}[\bar{a}]$.
\end{description}
\end{proof}

\expressingHomCountsAsExistentialQuerysTreedepth*
\begin{proof}
Assume that $F$ is connected and let $T$ be an elimination tree of $F$ that witnesses $\td(F) = q$. 
That is, $T$ is a rooted tree of depth $q$ with $V(T) = V(F)$ that has the property that for every $uv \in E(F)$, $u$ and $v$ are in ancestor-descendant relation in $T$ (either $u$ is an ancestor of $v$ or vice versa). If $F$ is disconnected, we can use an elimination forest of $F$, treat every tree in it as in the following proof, and in the end take the conjunction of the resulting formulas for each tree.

We construct the FO-formula expressing the $\Semi$-homomorphism count of $F$ by induction on $T$.  
For every $u \in V(T)$, let $P(u) \subseteq V(T) = V(F)$ denote the vertices appearing in the unique path from the root of $T$ to $u$ excluding~$u$, and let $uE(T) \subseteq V(T)$ denote the set of children of $u$ in $T$. 
For each $u \in V(T)$, let $T_u$ be the subtree of $T$ rooted at $u$. Let $F_u[\bar a]$ be the $|P(u)|$-labelled subgraph of $F$ on vertex set $P(u) \cup V(T_u)$ that contains all edges of $F$ with at least one endpoint in $V(T_u)$.
The labels $\bar a$ sit on the vertices in $P(u)$.
By induction, we construct for each $u \in V(T)$ a formula $\phi_u$ that realises the homomorphism count of $F_u[\bar a]$.
\begin{description}
\item[Base case: $u$ is a leaf of $T$.] Let $\ell \coloneqq |P(u)|$, let $\bar a=a_1, \dots, a_{\ell}$ be the labels of $F_u[\bar a]$, and set for the following formula $a_{\ell+1} \coloneqq u \in V(F_u[\bar a])$. Then
\[
\phi_u(x_1, \dots, x_\ell) \coloneqq \exists x_{\ell+1} \bigwedge_{a_ia_j \in E(F_u[\bar a])}  E x_ix_j.
\]
Then for any $\bar b \in V(G)^{\ell}$, $\pi_G \llb \phi_u(\bar b) \rrb = \hom_{\Semi}(F_u[\bar a],G[\bar b])$.
\item[Inductive case: $u$ is an internal node.] Again, let $\ell \coloneqq |P(u)|$. Assume w.l.o.g.\ that for every $v \in uE(T)$, the label $a_{(\ell+1)}$ in $F_v[\bar a a_{\ell+1}]$ is sitting on $u$. 
Let $E(u) \subseteq F_u$ denote the set of edges and loops between $u$ and $P(u) \cup \{u\}$. Set
\[
\phi_u(x_1, \dots, x_\ell) \coloneqq \exists x_{\ell+1} \Big( \bigwedge_{v \in uE(T)} \phi_v(x_1, \dots, x_\ell, x_{\ell+1}) \land \bigwedge_{a_{\ell+1}a_i \in E(u)}  E x_{\ell+1}x_i \Big).
\]
With this definition, we have, for every $\bar b \in V(G)^{\ell}$:
\begin{align*}
\pi_G \llb \phi_u(\bar b) \rrb &= \sum_{b_{\ell+1} \in V(G)} \prod_{v \in uE(T)} \pi_G \llb \phi_v(\bar b b_{\ell+1}) \rrb \cdot \prod{a_{\ell+1}a_i \in E(u)}  \pi_G \llb E b_{\ell+1}b_i \rrb\\
&= \sum_{b_{\ell+1} \in V(G)} \hom_{\Semi}(F_u[\bar a a_{\ell+1}], G[\bar b b_{\ell+1}]) = \hom_{\Semi}(F_u[\bar a], G[\bar b]).
\end{align*}
The second equality is due to \cref{lem:graphProducts} and the fact that $F_u[\bar a a_{\ell+1}] = \prod_{v \in uE(T)}F_v[\bar a a_{\ell+1}] \cdot \prod_{a_{\ell+1}a_i \in E(u)}  E[a_{\ell+1},a_i]$, where $E[a_{\ell+1},a_i]$ denotes the graph that is a single edge with endpoints labelled $a_{\ell+1}, a_i$, respectively, and $F_u[\bar a a_{\ell+1}]$ denotes $F_u[\bar a]$ with the additional label $a_{\ell+1}$ sitting on vertex $u$.
\end{description}
\end{proof}

\section{Translating Universal Quantifiers into Homomorphism Counts via Möbius Inversion}
\label{sec:appendixMöbius}
Let $L$ be a finite poset and $R$ be a ring.
Define the \emph{Möbius function} $\mu \colon L \times L \to R$ of $L$ recursively via
\begin{align*}
		\mu(s,s) &= 1 && \text{for all } s \in L, \\
		\mu(s,u) &= - \sum_{s \leq t < u} \mu(s, t) && \text{for all } s < u \text{ in } L.
\end{align*}
	
	\begin{lemma}[{\cite[Proposition~3.7.2]{Stanley1997EC1}, \cite[Lemma A.1]{DawarPagSep25}}]\label{lem:moebius} 
		Let $L$ be a finite poset, $R$ a ring, and $M$ an $R$-module.
		Let $f, g \colon L \to M$. Then
		\[
		g(s) = \sum_{t \geq s} f(t) \text{ for all } s\in L
		\iff
		f(s) = \sum_{t \geq s} g(t) \mu(s,t) \text{ for all } s \in L.
		\]
	\end{lemma}

	\Cref{lem:moebius} is applied to the lattice $\Pi(A)$ of partitions of some finite set $A$.
	The Möbius function of the partition lattice is given by 
	the Frucht--Rota--Schützenberger formula \cite[(A.2)]{Lovasz12}. 
	For a partition $\pi \in \Pi(A)$,
	\begin{equation}\label{eq:frs}
		\mu_{\pi} \coloneqq (-1)^{|A| - |A/\pi|} \prod_{ P \in A/\pi} (|P|-1)!.
	\end{equation}

	\begin{lemma}[{\cite[Lemma A.2]{DawarPagSep25}}] \label{lem:moebius-polynomial}
		Let $A$ and $I$ be finite sets, $R$ a ring, and $M$ an $R$-module. 
		For every map $h \colon A \to I$, let $p_h \in M$.
		Then, the following hold:
		\begin{align*}
			\sum_{h \colon A \to I} p_h &= \sum_{\pi \in \Pi(A)} \sum_{h \colon A/\pi \hookrightarrow I} p_{h \circ \pi}, \\
			\sum_{h \colon A \hookrightarrow I} p_h &= \sum_{\pi \in \Pi(A)} \mu_\pi \sum_{h \colon A/\pi \to I} p_{h \circ \pi}.
		\end{align*}
	\end{lemma}

    Let $F[\bar{a}]$ be a graph with $\ell$ labels. For $i \in [\ell]$, let $(\Sigma_i F) \coloneqq F[\bar a_{\setminus i}]$ denote the graph $F$ with the $i$-th label removed. 

    We define the following operator that takes a label index $i \in [\ell]$, $n$ $\ell$-labelled graphs, and a partition $\pi$ of $[n]$, and glues them together according to the partition, while removing the $i$-th label.  

    \begin{Definition}
    \label{def:partitionGraphProducts}
    Let $\ell, n \in \bbN$.
    Let $F^1[\bar a], \dots, F^n[\bar a]$ be $\ell$-labelled graphs. Let $\pi$ be a partition of $[n]$. For every $i \in [\ell]$, we define the following operator $\Pi^{\pi}_i$ that is applied to $F^1[\bar a], \dots, F^n[\bar a]$ and yields an $(\ell-1)$-labelled graph where the $i$-th label has been removed.
    \[
	\Pi_i^\pi(F^1[\bar a], \dots, F^n[\bar a]) \coloneqq \prod_{P \in [n]/\pi} \Sigma_i\Big(\prod_{v \in P} F^v[\bar a]\Big).
    \]
    \end{Definition}

    Note that if $F^1[\bar a], \dots, F^n[\bar a] \in \calT^k_q$, then $\Pi_i^\pi(F^1[\bar a], \dots, F^n[\bar a]) \in \calT^k_{q+1}$. This can be seen from \cref{def:kqConstructionTree}: the operator $\Pi_i^\pi$ increases the elimination depth of the $k$-construction tree by one.

\productLemmaTreewidth*
\begin{proof}
The following summarises the proof of \cite[Theorem 4.13]{DawarPagSep25} in the language of this paper.
Assume w.l.o.g.\ that $V(G) = [n]$. 
The group $\Sym_n$ acts on functions $H \colon V(G) \to \calF$ by composition. This action partitions the set of functions into orbits, where each orbit is fully characterised by how many elements of $V(G)$ are mapped to the same element of $\calF$, or more formally: 
Let $\Lambda$ be the set of all functions $\lambda \colon \calF \to \{0, \dots, n\}$ such that $\sum_{F \in \calF}\lambda(F) = n$.
For any $\lambda \in \Lambda$, let $O_\lambda$ be the $\Sym_n$-orbit of functions $H \colon V(G) \to \calF$ with $|H^{-1}(F)| = \lambda(F)$ for all $F \in \calF$. In $\prod_{b_{\ell+1} \in V(G)} \Big(\sum_{F \in \calF} \alpha_{F} \cdot \iota(\hom_{\Semi}(F[\bar{a}a_{\ell+1}], G[\bar{b}b_{\ell+1}])) \Big)$, we now exchange product and sum, and group the sum into orbits, yielding:
\begin{align*}
        \prod_{b_{\ell+1} \in V(G)} & \Big(\sum_{F \in \calF} \alpha_{F} \cdot \iota(\hom_{\Semi}(F[\bar{a}a_{\ell+1}], G[\bar{b}b_{\ell+1}])) \Big)\\
        &= \sum_{H \colon V(G) \to \calF} \prod_{b_{\ell+1} \in V(G)} \alpha_{H(b_{\ell+1})} \cdot \iota(\hom_{\Semi}(H(b_{\ell+1})[\bar{a}a_{\ell+1}], G[\bar{b}b_{\ell+1}]))\\
        &= \sum_{\lambda \in \Lambda} \alpha_\lambda  \sum_{H \in O_\lambda} \prod_{b_{\ell+1} \in V(G)} \iota(\hom_{\Semi}(H(b_{\ell+1})[\bar{a}a_{\ell+1}], G[\bar{b}b_{\ell+1}])),
\end{align*}
where $\alpha_\lambda \coloneqq \prod_{F \in \calF} \alpha_F^{\lambda(F)} \in \bbQ$. In the following, each orbit $O_\lambda$ is treated separately.

For each $H \in O_\lambda$, and each $h \in \Sym_n$, there is precisely one function $g \colon V(G) \to \calF$ such that $g \circ h = H$. Therefore, for each $H$ there exist $n!$ such pairs $(g,h)$ with $g \circ h = H$ (in \cite[Fact 4.16]{DawarPagSep25}, this number is left unspecified and denoted $\beta_\lambda$). Now, as shown in the proof of \cite[Theorem 4.13]{DawarPagSep25}, for every orbit $O_{\lambda}$, we have the following.
\begin{align*}
&\sum_{H \in O_\lambda} \prod_{b_{\ell+1} \in V(G)} \iota(\hom_{\Semi}(H(b_{\ell+1})[\bar{a}a_{\ell+1}], G[\bar{b}b_{\ell+1}]))\\	
        = \frac{1}{n!} \cdot &\sum_{H \in O_\lambda} \sum_{h \colon [n] \hookrightarrow [n]} \prod_{b_{\ell+1} \in V(G)} \iota(\hom_{\Semi}((H \circ h)(b_{\ell+1})[\bar{a}a_{\ell+1}], G[\bar{b}b_{\ell+1}]))\\
         = \frac{1}{n!} \cdot &\sum_{H \in O_\lambda} \sum_{h \colon [n] \hookrightarrow [n]} \prod_{b_{\ell+1} \in V(G)} \iota(\hom_{\Semi}(H(b_{\ell+1})[\bar{a}a_{\ell+1}], G[\bar{b}h(b_{\ell+1})]))\\
       = \frac{1}{n!} \cdot &\sum_{H \in O_\lambda} \sum_{\pi \vdash n} \mu_\pi \cdot \sum_{h \colon [n]/\pi \to [n]} \prod_{b_{\ell+1} \in V(G)} \iota(\hom_{\Semi}(H(b_{\ell+1})[\bar{a}a_{\ell+1}], G[\bar{b}h(b_{\ell+1})]))  \\
       = \frac{1}{n!} \cdot &\sum_{H \in O_\lambda} \sum_{\pi \vdash n} \mu_\pi \cdot \iota(\hom_{\Semi}(\Pi^\pi_{(\ell+1)}(H(1), \dots, H(n))[\bar a],G[\bar{b}]))&
\end{align*}
The first equality is true because the sum over all injections $h \colon [n] \hookrightarrow [n]$ is just different notation for summing over all $h \in \Sym_n$, which, as explained above, introduces an additional factor of $n!$ into the sum. The second equality follows by letting the product range over $h(b_{\ell+1})$ and replacing the sum over $h$ by the sum over $h^{-1}$. The third equality is the application of Möbius inversion to $\sum_{h \colon [n] \hookrightarrow [n]}$, as given by \cref{lem:moebius-polynomial}; in that lemma, the role of the $R$-module is played by the $\bbQ$-algebra $\calA(\Semi)$ that we are working in here. The final equality is stated in \cite[Lemma 4.14]{DawarPagSep25} and we refer there for the detailed proof. The equality follows relatively straightforwardly from \cref{def:partitionGraphProducts}, the correspondence between gluing products and products of homomorphism counts (\cref{lem:graphProducts}), and by suitably rearranging sums and products. 

Plugging this into the expression above yields:
\begin{align*}
    \prod_{b_{\ell+1} \in V(G)} & \Big(\sum_{F \in \calF} \alpha_{F} \cdot \iota(\hom_{\Semi}(F[\bar{a}a_{\ell+1}], G[\bar{b}b_{\ell+1}])) \Big)\\\\
    &= \sum_{\lambda \in \Lambda} \frac{\alpha_\lambda}{n!}  \sum_{H \in O_\lambda} \sum_{\pi \vdash n} \mu_\pi \cdot \iota(\hom_{\Semi}(\Pi^\pi_{(\ell+1)}(H(1), \dots, H(n))[\bar{a}],G[\bar{b}])).
\end{align*}
The pattern graphs in the linear combination on the right hand side of the equation are all in $\calT_{q+1}^k$ by the remark after \cref{def:partitionGraphProducts}. 
\end{proof}

\section{Logical Equivalence and Isomorphism on Annotated Relational Structures} \label{sec:IsoVersusEqui}

As a consequence of our main result, \cref{thm:main1Informal}, we established in \cref{cor:isomorphismVsEquivalence} that, among cancellative and torsion-free semirings, $\FO$-equivalence and isomorphism coincide precisely for those with the multiset power sum property. The question of when first-order equivalence is as fine as isomorphism was previously studied in \cite{GraedelMrk21}, albeit in a slightly different setting in which negative relational literals are permitted and interpreted via additional annotated negative relations. In this section, we show that our arguments, and hence \cref{cor:isomorphismVsEquivalence}, carry over to this more general setting, that is, to full $\realFO$.

To this end, let $\tau$ be a finite relational vocabulary, where we assume all relation symbols to be of positive arity, and let $A$ be a finite set.
We write $\Lit_A(\tau)$ for the set of literals over $A$, i.e.\ all facts $R\bar a$ and all negated facts $\neg R\bar a$, where $R \in \tau$ is a relation symbol of arity $k$ and $\bar a \in A^k$.
\begin{Definition}
Let $\Semi$ be a semiring.
An \emph{$\Semi$-interpretation} (of vocabulary $\tau$ and universe $A$) is a map $\pi \colon \Lit_A(\tau) \to \Semi$.
It is \emph{model-defining} if, for every pair of complementary literals $L, \neg L \in \Lit_A(\tau)$, exactly one of the values $\pi(L)$ and $\pi(\neg L)$ is~$0$.
\end{Definition}

With the additional base case $\pi \llb \lnot L\rrb \coloneqq \pi ( \lnot L)$ for negative literals $\lnot L$, every $\Semi$-interpretation extends inductively to an evaluation of arbitrary $\realFO(\tau)$-formulas, as in \cref{def:SemSem}. We write $\pi_1 \equiv_{\realFO(\tau)} \pi_2$ if $\pi_1 \llb \phi \rrb = \pi_2 \llb \phi \rrb$ for all $\realFO$-formulas $\phi$, including those containing negative literals. Isomorphisms between $\Semi$-interpretations are defined in the straightforward way and must preserve the annotation of both positive and negative literals. The generalisation of \cref{cor:isomorphismVsEquivalence} to $\Semi$-interpretations and full $\realFO$ mainly relies on the insight that, in the presence of cancellativity and torsion-freeness, the failure of the MPSP is witnessed by multisets, each of which contains precisely two non-zero elements, as stated by the following lemma.

\begin{lemma}
\label{lem:twoElementWitness}
Let $\Semi$ be a cancellative and torsion-free semiring that does not have the multiset power sum property.
Then there are two distinct multisets $\lms x_1, x_2\rms$ and $\lms y_1, y_2\rms$ of elements of $\Semi \setminus \{0\}$ such that
\[
  x_1^k + x_2^k = y_1^k + y_2^k \qquad \text{for all } k \geq 1 .
\]
\end{lemma}

\begin{proof}
Let $K$ be the Grothendieck ring of $\Semi$ from the proof of \cref{lem:characterisationsOfEmbeddability}.
We identify $\Semi$ with its image in $K$; in particular, every element of $K$ has the form $a - b$ with $a,b \in \Semi$.
Because $\Semi$ is torsion-free, so is $K$: Let $n \geq 1$ and $z = a - b \in K$ with $n * z = 0$.
Then $n * a = n * b$ in $K$, hence in $\Semi$, and torsion-freeness of $\Semi$ gives $a = b$, i.e.\ $z = 0$.
In particular, $n * 1 \neq 0$ in $K$ for all $n \geq 1$.

We claim that $K$ has zero divisors.
Towards a contradiction, suppose that $K$ were an integral domain, and let $F$ be its field of fractions.
Because $K$ is torsion-free, $F$ has characteristic~$0$.
Then $\Semi \to K \to F$ is an embedding of $\Semi$ into a field of characteristic~$0$, and by \cref{lem:characterisationsOfEmbeddability}(3), $\Semi$ would have the multiset power sum property, contrary to our assumption.
Hence $K$ is not an integral domain. As $K$ is commutative with $1 \neq 0$, it has zero divisors, and since every element of $K$ is a difference of elements of $\Semi$, there are $a,b,c,d \in \Semi$ with
\[
  a \neq b, \qquad c \neq d, \qquad (a - b)(c - d) = 0 .
\]
For $t \in \bbN$, let
\[
  a_t \coloneqq a + t * 1, \qquad
  b_t \coloneqq b + t * 1, \qquad
  c_t \coloneqq c + t * 1, \qquad
  d_t \coloneqq d + t * 1 .
\]
These are elements of $\Semi$, and the shift cancels in their differences: We have $a_t - b_t = a - b$ and $c_t - d_t = c - d$.
In every commutative ring, and in particular in $K$, we have for all $x,y$ and $k \geq 1$
\[
  x^k - y^k = (x - y) \sum_{i=0}^{k-1} x^{k-1-i} y^{i},
\]
because in the product on the right-hand side all terms except $x^k$ and $-y^k$ cancel in pairs.
Applying this to $a_t, b_t$ and to $c_t, d_t$, we obtain $q, r \in K$ with
\[
  a_t^k - b_t^k = (a_t - b_t)\,q=  (a - b)\, q
  \qquad\text{and}\qquad
  c_t^k - d_t^k = (c_t - d_t)\, r =(c - d)\, r .
\]
Hence, using $(a-b)(c-d)=0$, for all $k \geq 1$,
\[
  (a_t c_t)^k + (b_t d_t)^k - (a_t d_t)^k - (b_t c_t)^k
  = (a_t^k - b_t^k)(c_t^k - d_t^k)
  = (a - b)(c - d)\, q\, r
  = 0 .
\]
So $(a_t c_t)^k + (b_t d_t)^k = (a_t d_t)^k + (b_t c_t)^k$ holds in $K$, and hence in $\Semi$, for every $t \in \bbN$ and every $k \geq 1$. It remains to verify that for some $t \in \Nat$, the multisets $\lms a_tc_t, b_td_t \rms$ and $\lms a_td_t, b_tc_t \rms$ are distinct and do not contain $0$. To this end, we prove the following claim.

\begin{claim}
    Let $\alpha, \beta, \gamma, z \in K$.
    \begin{enumerate}[label=(\roman*)]
    \item If $z \neq 0$, then $\gamma + t * z = 0$ holds for at most one $t \in \bbN$.
  \item $t^2 * 1 + t * \alpha + \beta = 0$ holds for at most two $t \in \bbN$.
\end{enumerate}
\end{claim}

\begin{claimproof}
    For (i), suppose that $\gamma + t_1 * z = 0 = \gamma + t_2 * z$ with $t_1 > t_2$. Subtracting the two equations gives $(t_1 - t_2) * z = 0$. Since $t_1 - t_2 \geq 1$, torsion-freeness of $K$ yields $z = 0$.
    
    For~(ii), let $p(t) \coloneqq t^2 * 1 + t * \alpha + \beta$, and let $s > t$ be natural numbers with $p(s) = p(t) = 0$.
Subtracting the two equations, the constant $\beta$ cancels, and using $s^2 - t^2 = (s - t)(s + t)$, we obtain
\[
  0 = p(s) - p(t)
    = (s^2 - t^2) * 1 + (s - t) * \alpha
    = (s - t) * \bigl( (s + t) * 1 + \alpha \bigr).
\]
Torsion-freeness of $K$ yields $\alpha = -\bigl((s + t) * 1\bigr)$.
Now suppose that $p$ vanished at three natural numbers $t_1 > t_2 > t_3$.
Applying the above to the pairs $(t_1,t_2)$ and $(t_1,t_3)$ gives
$(t_1 + t_2) * 1 = -\alpha = (t_1 + t_3) * 1$, and hence $(t_2 - t_3) * 1 = 0$.
This is a contradiction to torsion-freeness as $t_2 - t_3 \geq 1$ and $1 \neq 0$.
\end{claimproof}

To finally choose $t$ such that $a_t c_t, a_td_t, b_tc_t, b_td_t$ have the desired properties, note that
each of the four products is of the form considered in~(ii); for instance,
\[
  a_t c_t = (a + t * 1)(c + t * 1) = t^2 * 1 + t * (a + c) + ac ,
\]
and analogously for $b_t d_t$, $a_t d_t$ and $b_t c_t$.
By~(ii), each of them is $0$ for at most two values of $t$.

Moreover, the multisets $\lms a_t c_t, b_t d_t\rms$ and $\lms a_t d_t, b_t c_t\rms$ are equal only if $a_t c_t = a_t d_t$ or $a_t c_t = b_t c_t$, that is, only if
\[
  a_t (c - d) = a(c - d) + t * (c - d) = 0
  \qquad\text{or}\qquad
  (a - b)\, c_t = (a - b)c + t * (a - b) = 0 .
\]
Since $c - d \neq 0$ and $a - b \neq 0$, by~(i) each of these equations holds for at most one value of $t$.

Altogether, at most $4 \cdot 2 + 2 = 10$ values of $t$ are excluded, so some $t \in \{0, \dots, 10\}$ is excluded by none of these conditions.
For this $t$, let
\[
  x_1 \coloneqq a_t c_t, \qquad
  x_2 \coloneqq b_t d_t, \qquad
  y_1 \coloneqq a_t d_t, \qquad
  y_2 \coloneqq b_t c_t .
\]
These are nonzero elements of $\Semi$, the multisets $\lms x_1, x_2\rms$ and $\lms y_1, y_2\rms$ are distinct, and we have $x_1^k + x_2^k = y_1^k + y_2^k$ for all $k \geq 1$.
\end{proof}

\begin{theorem}
\leanOne{InterpretationsIsomorphism}
    Let $\Semi$ be cancellative and torsion-free and let $\tau$ be a non-empty finite relational vocabulary. Then the following are equivalent.
    \begin{enumerate}[(1)]
        \item $\Semi$ has the multiset power sum property.
        \item For all finite model-defining $\Semi$-interpretations $\pi_1,\pi_2$ of vocabulary $\tau$, it holds that $\pi_1 \equiv_{\realFO(\tau)} \pi_2$ if, and only if, $\pi_1$ and $\pi_2$ are isomorphic.
    \end{enumerate}
\end{theorem}

\begin{proof}
    To establish $(1) \Rightarrow (2)$, we reuse the proof of \cref{thm:mainLovaszSection}: In the construction of the sentences $\psi_{e,b}$ we only have to make $\alpha_1, \dots, \alpha_k$ enumerate all relational $\tau$-literals, positive and negative, and not just atoms of the form $E x_i x_j$. The remaining reasoning remains valid if $\Semi$-graphs are replaced with $\Semi$-interpretations: Suppose that $\pi_A, \pi_B$ are $\Semi$-interpretations of universe $A$ and $B$, respectively. If $\pi_A \equiv_{\realFO(\tau)} \pi_B$, then, in particular, $\pi_A \llb \exists x_1 \dots x_k (\bigwedge_{1 \leq i <j \leq k} x_i \neq x_j) \rrb =  \pi_B \llb \exists x_1 \dots x_k (\bigwedge_{1 \leq i <j \leq k} x_i \neq x_j) \rrb$ for all $k \in \bbN$, implying $|A|=|B|$, and $\pi_A \llb \psi_{e,b} \rrb =  \pi_B \llb \psi_{e,b} \rrb$ for all $e,b \in \Nat$. As in the proof of \cref{thm:mainLovaszSection}, this yields a bijection $g \colon \operatorname{Enum}(A) \to \operatorname{Enum}(B)$ such that, for infinitely many $b \in \Nat$, $\pi_A \llb \theta_b (\bar v) \rrb = \pi_B \llb \theta_b (g(\bar v)) \rrb$ holds for all $\bar v \in \operatorname{Enum}(A)$. Fixing such $g$, and an arbitrary $\bar v \in \operatorname{Enum}(A)$ yields a bijection $\bar v_i \mapsto g(\bar v)_i$ from $A$ to $B$ satisfying $\pi_A \llb \alpha_i (\bar v) \rrb = \pi_B \llb \alpha_i (g(\bar v)) \rrb$, that is, an isomorphism from $\pi_A$ to $\pi_B$.

    For the converse implication $(2) \Rightarrow (1)$, we suppose that the multiset power sum property is violated and fix two-element distinct multisets $\lms x_1, x_2 \rms$, $\lms y_1, y_2 \rms \subseteq \Semi \setminus \{0\}$ that witness this; these must exist by \cref{lem:twoElementWitness}. We need to construct $\Semi$-interpretations $\pi_A \not\cong \pi_B$ such that $\pi_A \equiv_{\realFO(\tau)} \pi_B$. To this end, we fix one relation symbol $R \in \tau$ and extend the counterexample from \cref{lem:LovaszRequiresDistinguishing} as follows. The universes of $\pi_A$ and $\pi_B$ contain two elements each; the two atoms of the form $R a \dots a$ are annotated with $x_1$ and $x_2$, respectively, in $\pi_A$, and with $y_1$ and $y_2$ in $\pi_B$. All remaining atoms are set to~$0$ in both $\pi_A$ and $\pi_B$ and the negative literals are annotated with either~$0$ or~$1$ to ensure model-definingness. In the special case where $\tau=\{E\}$, where $E$ is binary, $\pi_A$ and $\pi_B$ look as follows:
    
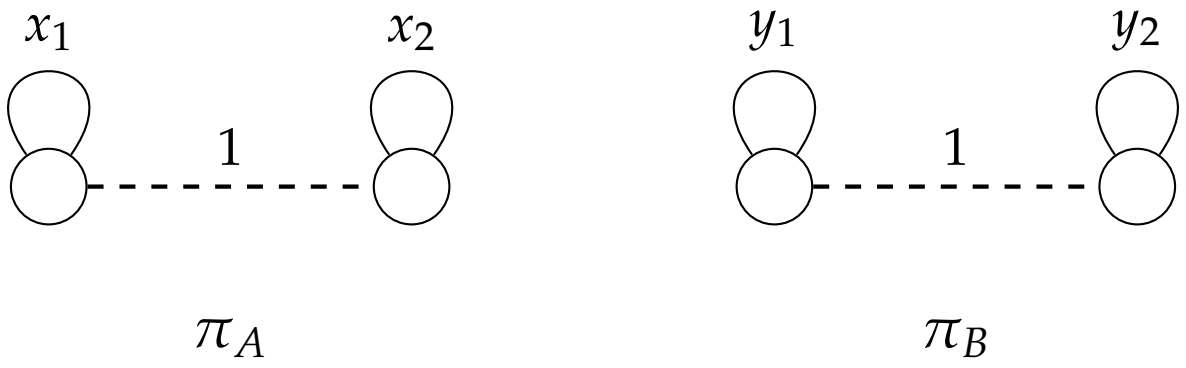
\begin{center}
    \begin{tikzpicture}[
    vertex/.style={circle, draw, fill=white, minimum size=5mm, inner sep=0pt},
    every loop/.style={min distance=9mm, looseness=6, out=125, in=55},
    weight/.style={font=\small},
    rel2/.style={dashed, thick}
  ]
  \begin{scope}
    \node[vertex] (a0) at (0,0)   {};
    \node[vertex] (a1) at (2.4,0) {};
    \path (a0) edge[loop] node[weight, above] {$x_1$} (a0);
    \path (a1) edge[loop] node[weight, above] {$x_2$} (a1);
    \draw[rel2] (a0) -- node[weight, above] {$1$} (a1);
    \node at (1.2,-1.0) {$\pi_A$};
  \end{scope}

  \begin{scope}[xshift=4.8cm]
    \node[vertex] (b0) at (0,0)   {};
    \node[vertex] (b1) at (2.4,0) {};
    \path (b0) edge[loop] node[weight, above] {$y_1$} (b0);
    \path (b1) edge[loop] node[weight, above] {$y_2$} (b1);
    \draw[rel2] (b0) -- node[weight, above] {$1$} (b1);
    \node at (1.2,-1.0) {$\pi_B$};
  \end{scope}
\end{tikzpicture}
\end{center}
    Here, solid lines refer to positive literals $Exy$ and dashed lines to negative literals $\lnot Exy$; $0$-annotations are omitted. 

    Let $r \geq 1$ be the arity of $R$, and let $G_A$ and $G_B$ be the two-element $\Semi$-graphs on the universes of $\pi_A$ and $\pi_B$ in which $\pi_{G_A}(a,a) := \pi_A(R a \dots a)$ and $\pi_{G_B}(b,b) := \pi_B(R b \dots b)$, all other annotations being $0$; that is, their loops are labelled $x_1, x_2$ and $y_1, y_2$, respectively.
    For a $\realFO(\tau)$-formula $\phi$, let $\phi^*$ be the $\FO(\{E\})$-formula obtained from $\phi$ by replacing
    \begin{itemize}
        \item every atom $R z_1 \dots z_r$ by $E z_1 z_1 \wedge \bigwedge_{1 < i \leq r} z_1 = z_i$,
        \item every negative literal $\lnot R z_1 \dots z_r$ by $\bigvee_{1 < j \leq r} \bigl( z_1 \neq z_j \wedge \bigwedge_{1 < i < j} z_1 = z_i \bigr)$ if $r \geq 2$, and by $z_1 \neq z_1$ if $r = 1$,
        \item for every $R' \in \tau \setminus \{R\}$, every atom $R' \bar z$ by $\exists y\, (y \neq y)$ and every negative literal $\lnot R' \bar z$ by $\forall y\, (y = y)$.
    \end{itemize}
    A simple induction shows that $\pi_A \llb \phi(\bar c) \rrb = \pi_{G_A} \llb \phi^*(\bar c) \rrb$ for every assignment $\bar c$, and likewise for $\pi_B$ and $G_B$. 
    Hence, if some sentence $\phi \in \realFO(\tau)$ satisfies $\pi_A \llb \phi \rrb \neq \pi_B \llb \phi \rrb$, then $\phi^*$ separates $G_A$ and $G_B$ in $\FO$.
    Using torsion-freeness and cancellativity, \cref{thm:mainResultDvorakSection}\ref{thm:mainResultDvorakSection:fourth} implies that they are distinguishable by an $\Semi$-homomorphism count. But by the proof of \cref{lem:LovaszRequiresDistinguishing}, they are not. Hence, it must indeed hold that $\pi_A \equiv_{\realFO(\tau)} \pi_B$. 
\end{proof}

\end{appendix}

\end{document}